%% file: soru-paper.tex
\pdfoutput=1
\PassOptionsToPackage{table}{xcolor}
\documentclass[sigconf,10pt,nonacm,screen,balance=false]{acmart}
\usepackage{cuted}
\usepackage{xspace}
\usepackage{siunitx}
\usepackage{xltabular}
\usepackage{tikz}
\usepackage{cleveref}

\crefname{section}{\S}{\S\S}
\crefname{figure}{Fig.}{Figs.}
\crefname{table}{Table}{Tables}
\crefname{equation}{Eq.}{Eqs.}

\def\etal{\textit{et al.\@}}

\newcommand{\ttf}[1]{\textbf{\textit{#1}}}

\newcommand{\name}{\textsf{SORU}\xspace}
\newcommand{\siderix}{\textsf{Siderix}\xspace}

\title[\name{}: An Open-Source 5G O-RU Compiled with Siderix]
  {\name{}: An Open-Source 5G O-RU\texorpdfstring{\\}{ }Compiled with Siderix}
\author{Wuqiong Zhao}
\affiliation{%
  \institution{University of California San Diego}
  \city{La Jolla}
  \state{California}
  \country{USA}
}
\email{wqzhao@ucsd.edu}
\author{Xinyu Zhang}
\affiliation{%
  \institution{University of California San Diego}
  \city{La Jolla}
  \state{California}
  \country{USA}
}
\email{xyzhang@ucsd.edu}

\begin{abstract}
\input{sections/abstract}
\end{abstract}

\begin{document}
\maketitle

\section{Introduction}
\input{sections/introduction}

\section{\name{} Overview}
\input{sections/overview}

\section{\name{} Design}
\label{sec:design}
\input{sections/design}

\section{Implementation and Setup}
\label{sec:implementation}
\input{sections/implementaiton}

\section{Evaluation}
\input{sections/evaluation}

\section{Discussions and Future Work}
\input{sections/discussions}

\section{Related Work}
\input{sections/related}

\section{Conclusion}
\input{sections/conclusion}

\section*{Acknowledgment}
\input{sections/acknowledgment}

\bibliographystyle{ACM-Reference-Format}
\bibliography{IEEEabrv,ref}

\switchonecolumn
\vspace*{0pt plus 1filll}
\appendix
\input{sections/appendix}

\end{document}

%% file: sections/abstract.tex
We present \name{} (\siderix{} O-RU), an open-source 5G Open RAN (O-RAN) split~7.2x radio unit implemented on a single RFSoC board. \name{} is built by \siderix{}, 
an automated software-to-hardware compilation and verification framework. 
Starting from high-level specification, translated into standard Rust code via a coding agent, 
\siderix{} compiles and verifies the entire \name{}, including the real-time control, user, management, and synchronization planes alongside low-PHY datapath, without hand-written RTL. 
\name{} passes the applicable non-FDD O-RAN conformance suite across the M-, UC-, and S-planes on a LitePoint IQFR1-RU tester, with a single bitstream configurable across \qty{20}{}, \qty{40}{}, and \qty{100}{MHz} carriers via the standard M-plane. Paired with a custom sub-\qty{6}{GHz} RF frontend and OCUDU, it serves a commercial 5G phone over the air, achieving up to \qty{670.7}{Mb/s} TCP (\qty{687.3}{Mb/s} UDP) downlink throughput under \qty{100}{MHz} 2T2R MIMO with \qtyrange{14.8}{20.3}{ms} core RTT, while sustaining 4K \qty{60}{fps} video streaming with zero dropped frames.
\name{} demonstrates how \siderix{} (\url{https://siderix.io}) enables rapid, standards-compliant wireless hardware development from software, with the complete open-source O-RU artifact released at \url{https://github.com/siderix/soru}.

%% file: sections/introduction.tex
Open Radio Access Network (O-RAN) architectures~\cite{polese2023understanding} disaggregate the 5G base station into a central unit (O-CU), distributed unit (O-DU), and radio unit (O-RU) over open interfaces.
While open-source O-CU and O-DU stacks such as OCUDU~\cite{online:ocudu} and OpenAirInterface~\cite{online:openairinterface} have matured rapidly, the O-RU remains largely proprietary.
Under O-RAN Open Fronthaul split~7.2x~\cite{std:split_7.2x}, the O-RU terminates high-speed eCPRI Ethernet links, executes real-time low-PHY processing (OFDM, PRACH, and block floating-point IQ compression), maintains tight fronthaul synchronization, serves NETCONF/YANG management models, and drives over-the-air RF chains.
Consequently, most O-RAN testbeds still rely on closed commercial radios or software-only prototypes without a full hardware-accelerated fronthaul and radio stack.

Building an O-RU demands tight hardware--software co-design under strict real-time deadlines.
Every per-slot control-plane and per-symbol user-plane stage, from Ethernet framing, eCPRI parsing, and grant pacing through low-PHY transforms to data converters, requires deterministic hardware timing free of OS jitter.
Non-real-time tasks, including NETCONF/YANG management, carrier configuration, telemetry, and IEEE~1588 Precision Time Protocol (PTP)~\cite{std:ieee1588-2019} clock steering, fit naturally in Linux software, requiring nanosecond- and microsecond-accurate coordination across hardware timestamps, radio time, and external TDD RF switches.

RFSoC platforms suit this split by integrating a Linux processor, FPGA fabric, high-speed Ethernet transceivers, and multi-GS/s RF data converters on one chip.
However, programming the FPGA fabric in hand-written RTL remains the main barrier to open, maintainable O-RUs.
Conventional high-level synthesis (HLS)~\cite{online:vitis_hls,kastner2018parallel,zhao2024flexible} eases individual kernel design but still leaves substantial manual effort to enforce system-level deadlines, match sample rates, allocate on-chip memories, and integrate vendor Ethernet, DMA, and converter IP cores.
\siderix{}~\cite{online:siderix} (\cref{app:sec:prelim_siderix}) overcomes these barriers as a full-system hardware compilation and verification framework that compiles executable software specifications (such as Rust, C/C++, Python, TypeScript, and Zig) annotated with device profiles, resource budgets, and explicit interface timing contracts directly into timing-closed RTL and complete FPGA board integrations.
Rather than requiring manual pragma tuning or cycle-by-cycle RTL plumbing, \siderix{} automatically synthesizes pipelined dataflow schedules, maps buffers across physical storage tiers (registers, LUTRAM, BRAM, and URAM), explores fixed-point precisions, co-schedules third-party IP (such as vendor FFT cores) registered as characterized compiler operators, and integrates the compiled core with board-level Ethernet, filter, DMA, and converter IP.
Notably, \siderix{} treats the executable software specification as a golden reference across four built-in verification levels (native software, bit-exact kernel IR, cycle-accurate schedule deadline checks, and RTL co-simulation), giving developers and coding agents rapid, deterministic feedback before committing to slow bitstream builds.

In this paper, we present \name{} (\siderix{} O-RU), an open-source, standards-compliant 5G O-RAN split~7.2x Category~A (Cat-A) radio unit on a single RFSoC board, serving as a demanding real-world showcase of \siderix{} (\cref{tab:osoru-summary}).
Compiled directly from Rust, its full-duplex \qty{20}{}/\qty{40}{}/\qty{100}{MHz} 2T2R radio core fits in roughly one-third (33.9\%) of the RFSoC's LUTs (47.7--48.8\% for the complete board bitstream including vendor Ethernet, RFDC, and DMA IP).
Our key contributions are:

\begin{table}[t]
  \centering
  \caption{Summary of \name{} capabilities, platform generality, and verified performance.}
  \label{tab:osoru-summary}
  \footnotesize
  \setlength{\tabcolsep}{4pt}
  \renewcommand{\arraystretch}{1.15}
  \begin{tabularx}{\columnwidth}{@{}l>{\raggedright\arraybackslash}X@{}}
    \toprule
    \textbf{Feature} & \textbf{Specification / Verified Performance} \\
    \midrule
    \textbf{Platforms} & Portable across Gen-3 RFSoC platforms (verified on AMD ZCU208, ZCU216, and RealDigital RFSoC~4x2) \\
    \textbf{Fronthaul} & O-RAN split~7.2x Category~A (Cat-A), \qty{25}{GbE} eCPRI, 2T2R \\
    \textbf{Bandwidth} & Single-bitstream runtime-selectable \qty{20}{}/\qty{40}{}/\qty{100}{MHz} NR (\qty{30}{kHz} SCS, up to 273 PRBs) \\
    \textbf{Plane split} & Real-time U-plane, C-plane (ST0/1/3), and low-PHY in PL; M-plane \& S-plane (PTP/SyncE or GPSDO) in PS Linux \\
    \textbf{IQ codecs} & UNC16, BFP14, BFP9 (static/dynamic; partial-PRB zero-fill \& absent-symbol late-DL handling) \\
    \textbf{PL C-plane} & \qty{2.23}{\us} (ST1 DL), \qty{2.25}{\us} (ST1 UL), \qty{2.67}{\us} (ST3 PRACH), \qty{1.06}{\us} D1 release (Xsim) \\
    \textbf{Conformance} & All applicable non-FDD O-RAN WG4 tests passed across 20/40/100\,MHz, bare and with RFE (\cref{app:sec:comformance_results}) \\
    \textbf{RF \& Sync} & 1024-QAM DL EVM 1.00--1.13\%; RFE \qty{\sim 9}{dB} TX / \qty{\sim 12}{dB} RX gain, \qtyrange{+13}{+15}{dB} UL sens.; S-plane \qtyrange{0.13}{0.23}{ppb} \\
    \textbf{OTA 5G} & Commercial 5G phone + OCUDU + RFE: up to \qty{670.7}{Mb/s} TCP (\qty{687.3}{Mb/s} UDP) DL at \qty{100}{MHz} 2T2R; 4K \qty{60}{fps} (\num{16256} frames, 0 drops) \\
    \textbf{Footprint} & O-RU core: 33.9\% LUTs, 21.1\% FFs, 27.8\% BRAM, 45.0\% URAM, 4.3\% DSP (full board incl.\ shell: 47.7--48.8\% LUTs) \\
    \textbf{Design flow} & High-level Rust-to-RTL (\siderix{}) + open-source Linux stack \\
    \bottomrule
  \end{tabularx}
\end{table}

\ttf{(1)}
\textbf{Clean hardware--software partitioning.}
Real-time C-plane, U-plane, low-PHY, timed playout/capture, and TDD switch control run in PL, while PS Linux handles the kernel driver, telemetry daemon, NETCONF/YANG server, and PTP/SyncE clock disciplining over \qty{25}{GbE} (or GPSDO PTP server mode on boards without a ClockMatrix).

\ttf{(2)}
\textbf{Rapid \siderix{}-enabled radio compilation and verification.}
The entire real-time radio core is compiled from executable Rust to timing-closed RTL and integrated with vendor FFT, Ethernet, RFDC, filter, and DMA IP by \siderix{}, whose four-level verification flow guides iterative hardware--software co-development under strict simulation and staged hardware gates.

\ttf{(3)}
\textbf{Modular sub-\qty{6}{GHz} RF frontend.}
A low-cost wideband RF frontend PCB driven directly by the fabric TDD schedule adapts across sub-\qty{6}{GHz} bands by swapping external bandpass filters and antennas.

\ttf{(4)}
\textbf{Full conformance and over-the-air 5G validation.}
A single timing-closed bitstream per board supports runtime \qty{20}{}/\qty{40}{}/\qty{100}{MHz} carriers across ZCU208, ZCU216, and RFSoC~4x2; evaluated on ZCU208, \name{} passes all applicable non-FDD O-RAN WG4 M-, UC-, and S-plane conformance tests on a LitePoint IQFR1-RU both bare and with our RF frontend (\cref{app:sec:comformance_results}), and serves a commercial 5G phone over the air with OCUDU at up to \qty{670.7}{Mb/s} TCP (\qty{687.3}{Mb/s} UDP) downlink under \qty{100}{MHz} 2T2R MIMO, \qtyrange{14.8}{20.3}{ms} core RTT, and zero-drop 4K \qty{60}{fps} video streaming.

The open-source release covering ZCU208, ZCU216, and RFSoC~4x2 (RTL, Xsim testbenches, Vivado flows, and Linux software stack) is available at \url{https://github.com/siderix/soru} (\cref{app:sec:artifact}), with further details on \siderix{} at \url{https://siderix.io}.

%% file: sections/overview.tex
\name{} implements an O-RAN split~7.2x Category~A (Cat-A) radio unit on a single RFSoC board without requiring external timing hardware beyond the Ethernet fronthaul link to the O-DU.
Over this \qty{25}{GbE} link, the O-DU performs MIMO precoding and exchanges control-plane grants and frequency-domain IQ samples with \name{} via eCPRI, while \name{} executes real-time control-plane termination and the low-PHY pipeline (OFDM modulation and demodulation, PRACH reception, and IQ compression) locally on the board.
The RFSoC's integrated RF data converters connect to the antenna array through a custom sub-\qty{6}{GHz} RF frontend (\cref{sec:rf-frontend}).

\begin{figure*}[t]
  \centering
  \includegraphics{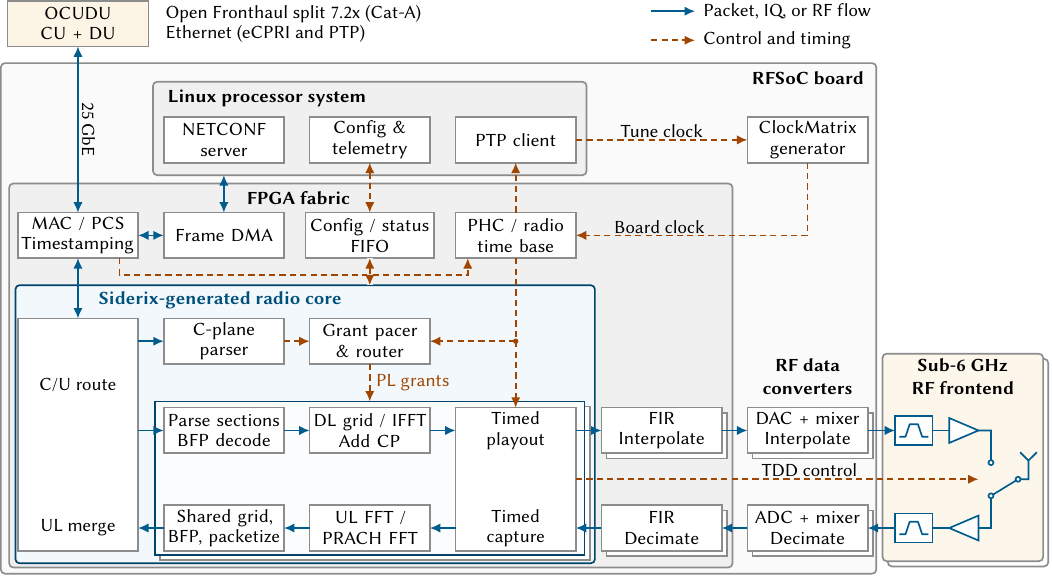}
  \caption{\name{} architecture.}
  \Description{The OCUDU CU and DU connect to the RFSoC board via 25\,GbE using Open Fronthaul split 7.2x Category A.
    Inside the Siderix-generated radio core on the FPGA fabric, a shared C/U router steers incoming control-plane frames to an on-fabric C-plane parser and a time-driven grant pacer and router, which dispatches real-time PL grants directly to the replicated per-antenna pipelines.
    Downlink user-plane packets traverse section parsing and BFP decoding, the downlink resource grid and IFFT with cyclic-prefix insertion, timed playout, fabric interpolation, and the DAC.
    In reverse, the ADC and fabric decimator feed timed capture, dedicated uplink and PRACH FFT front-ends, a shared per-antenna uplink and PRACH grid, BFP compression, and packetization back-end, and the uplink Ethernet merge.
    The transmit and receive paths each contain a bandpass filter and an amplifier.
    An FPGA-controlled single-pole double-throw switch connects each antenna to its transmit or receive path.
    Frame DMA exchanges non-real-time Ethernet traffic with Linux, which runs a NETCONF server, a configuration and telemetry daemon communicating with the fabric over a configuration and status FIFO, and a PTP client that reads hardware timestamps and steers the ClockMatrix board clock.}
  \label{fig:overview}
\end{figure*}

As illustrated in \cref{fig:overview}, \name{} divides its functionality cleanly across the FPGA fabric and the embedded processor system.
The FPGA fabric handles the entire real-time control- and user-plane datapath from the Ethernet interface through C-plane parsing and grant pacing, resource grids, and low-PHY blocks to the data converters, with its core radio logic compiled from Rust by \siderix{}~\cite{online:siderix}.
Meanwhile, the processor system runs Linux to host the NETCONF management plane, configure carriers at runtime (selecting \qty{20}{}, \qty{40}{}, or \qty{100}{MHz} over one single bitstream), and collect hardware status and counter telemetry (\cref{sec:partitioning}).
A custom Linux kernel driver bridges the fabric's Ethernet datapath and hardware clock to userspace.
To keep the radio synchronized with the O-DU, a PTP client uses hardware timestamps from the fronthaul MAC to align the radio time base and steer the board's ClockMatrix clock generator (\cref{sec:synchronization}).
Together, these components allow \name{} to interoperate directly with an unmodified OCUDU O-DU and O-CU and serve a commercial 5G phone over the air (\cref{sec:phone-service}).

%% file: sections/design.tex
\subsection{Hardware--Software Partitioning}
\label{sec:partitioning}

\begin{figure}[t]
  \centering
  \includegraphics{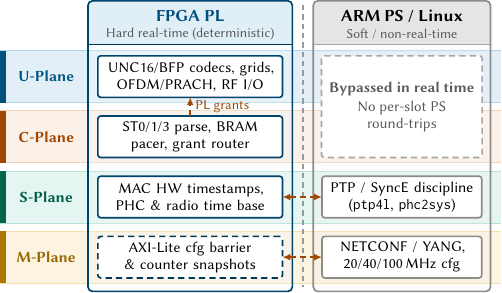}
  \caption{Hardware--software partitioning of the four O-RU fronthaul planes between FPGA PL and ARM PS.}
  \label{fig:plane-partitioning}
  \Description{A two-column partitioning diagram comparing FPGA PL (hard real-time, deterministic) and ARM PS / Linux (non-real-time) over four full-width horizontal background ribbons corresponding to the four O-RU fronthaul planes. Both the U-Plane (UNC16/BFP codecs, resource grids, OFDM/PRACH, and RF I/O) and the C-Plane (Section Types 0, 1, and 3 parsing, BRAM grant pacer, and grant router) execute entirely on the FPGA PL with direct PL grants from C-Plane to U-Plane, bypassing Linux with no per-slot PS round-trips. The S-Plane spans the boundary between MAC hardware timestamps and the PHC radio time base on PL and PTP/SyncE discipline (ptp4l, phc2sys) on Linux. The M-Plane runs NETCONF/YANG and runtime 20/40/100 MHz carrier configuration on Linux, communicating across a thin AXI-Lite configuration barrier and counter snapshot interface into PL.}
\end{figure}

\name{} targets O-RAN split~7.2x Category~A (Cat-A) operation, where MIMO precoding resides at the O-DU and the O-RU terminates per-antenna control, user, and low-PHY processing across Section Types~0, 1 (downlink/uplink), and~3 (PRACH) with uncompressed 16-bit (UNC16), 14-bit BFP (BFP14), and 9-bit BFP (BFP9) IQ formats.
As summarized in \cref{fig:plane-partitioning}, \name{} places both real-time control-plane and user-plane processing entirely in the FPGA fabric to eliminate per-slot processor-to-fabric software round-trips and keep OS jitter off the real-time deadline path: Ethernet framing, C-plane parsing and grant pacing, U-plane parsing, IQ compression and decompression, downlink and uplink resource grids, OFDM modulation and demodulation, PRACH reception, and converter interfacing.

The ARM Cortex-A53 Linux processor system handles soft and non-real-time functions without requiring dedicated real-time microcontroller (RPU) cores: the NETCONF/YANG management plane, runtime carrier and endpoint configuration (including switching among \qty{20}{}, \qty{40}{}, and \qty{100}{MHz} profiles over a single bitstream), S-plane PTP clock discipline (scheduled under Linux \texttt{SCHED\_FIFO} priority), and periodic telemetry readout.
Remaining Ethernet frames not consumed by the fabric, such as PTP, ARP, and management traffic, pass directly via DMA to Linux.

\subsection{Real-Time Fronthaul and Low-PHY Pipeline}
\label{sec:lowphy-pipeline}

\textbf{On-fabric C-plane termination and grant pacing.}
The receive front end (\texttt{uplane\_rx}) demultiplexes incoming 256-bit Ethernet beats and routes eCPRI real-time control frames (\texttt{msg\_type} \texttt{0x02}) straight to an on-fabric parser (\texttt{cplane\_\allowbreak parse}).
The parser validates Section Types~0, 1, and~3, resolves air time across the 256-frame wrap period, classifies early, on-time, and late reception windows, tracks per-endpoint sequence gaps, and derives per-symbol grants using runtime-configured carrier geometry, window bounds, and phase-compensation tables.
A hardware grant pacer (\texttt{cplane\_\allowbreak pacer}) parks early downlink grants in a 128-slot single-bank BRAM table and releases each symbol within its configured lookahead lead window while passing uplink and PRACH grants straight through with $O(1)$ epoch rollback on disarm or reconfiguration.
A direct grant router (\texttt{pl\_grant\_router}) dispatches grants straight to the downlink, uplink, and PRACH pipelines without Linux or telemetry round-trips, while preserving uniform configuration barriers across all stages.

\textbf{Downlink grid, timed playout, and TX safety gating.}
Downlink user-plane packets decompress UNC16, BFP14, or BFP9 IQ samples into grant-keyed per-antenna resource grids; under partial U-plane resource-block coverage within a full-carrier grant, unwritten resource elements are zero-filled, whereas genuinely absent symbols trigger a late-symbol fault.
Each released symbol traverses a 4096-point IFFT, cyclic-prefix insertion, and per-symbol phase compensation before timed playout emits samples at the exact air time carried in its grant.
For hardware transmit safety, a single registered TDD transmit window drives both the external RF switch control pin (asserted ahead of each downlink burst by a calibrated lead time) and post-FIFO DAC zero-masking, automatically muting transmission and reverting to receive mode whenever the radio is disarmed, faulted, or reset.

\textbf{Uplink, PRACH, and post-FFT resource sharing.}
On receive, \name{} preserves dedicated per-antenna continuous RF capture, receive buffering, and separate UL OFDM (\texttt{ul\_engine}) and PRACH (\texttt{prach\_transform}) FFT front-ends, leaving all 44 top-level radio-core ports unchanged.
Downstream of the transforms, however, \name{} unifies the UL and PRACH back-ends from four lanes (two UL and two PRACH) into two shared per-antenna lanes: a unified grant service (\texttt{uplink\_grant\_service}, managing 84 flat grant slots split evenly between UL and PRACH with $O(1)$ epoch clear, two-chain configuration barriers, fair round-robin symbol intake, and alternating per-chain air-order issue), a shared retained-BRAM grid store (\texttt{ul\_grid\_store}) fed by the full-bandwidth UL stream and a compact 288-sample PRACH element FIFO (two retained grids of 144 subcarriers), and shared PRB gathering, BFP compression, payload framing, packetization, and telemetry reporting, eliminating 20 processes and 38 streams.
Splitting at the post-FFT boundary hits an advantageous latency--resource Pareto point: duplicating full-width back-ends solely for sparse, at-most-12-PRB (144-subcarrier) PRACH occasions wastes roughly \num{21}k LUTs plus substantial flip-flops and Block RAM across two antennas (compared with 273 PRBs at \qty{100}{MHz} UL), whereas time-sharing the UL and PRACH FFT front-end would require multiplexing distinct numerologies and transform lengths (\qty{1.25}{}, \qty{15}{}, and \qty{30}{kHz} spacings, separate cyclic-prefix extraction, and overlapping capture cadences), complicating sample buffering and tightening timing closure.
Sharing only the back-end cuts radio-core logic LUTs by \qty{18.9}{\percent}, total radio-core LUTs by \qty{15.5}{\percent}, flip-flops by \qty{18.5}{\percent}, and Block RAM by \qty{9.9}{\percent}, while preserving \qty{84.4}{\percent} uplink $T_{a3}$ headroom under simultaneous back-to-back UL and PRACH TDD bursts (\cref{sec:fpga-util}).

\textbf{Runtime multi-bandwidth reconfiguration.}
A single FPGA bitstream supports runtime-selectable \qty{20}{}, \qty{40}{}, and \qty{100}{MHz} carriers (51, 106, or 273 PRBs at \qty{30}{kHz} subcarrier spacing) without recompilation.
Each antenna chain runs a unified 4096-point transform at \qty{122.88}{MS/s} centered about DC, parameterized by a single carrier, endpoint, delay-window, and phase-compensation configuration contract pushed from Linux over AXI-Lite with runtime-selectable UNC16, BFP14, and BFP9 IQ compression formats.
Every configuration update propagates behind uniform atomic barriers across all pipeline stages with $O(1)$ epoch rollback in the grant stores, enabling seamless carrier switching without OS reboots or bitstream reloads.
Across all bandwidths, the datapath operates over standard \qty{1500}{B} Ethernet frames (configured via M-plane \texttt{l2-mtu}): while a \qty{20}{MHz} BFP9 symbol (51~PRBs) fits in a single frame, wider \qty{40}{} and \qty{100}{MHz} carriers (106 and 273~PRBs) are supported directly in hardware through downlink fragment reassembly and uplink MTU-bounded PRB segmentation.

\subsection{Time and Frequency Synchronization}
\label{sec:synchronization}

\textbf{Time synchronization.}
\name{} exchanges IEEE~1588 PTP~\cite{std:ieee1588-2019} packets with the O-DU over the fronthaul link.
The fabric timestamps PTP frames at the Ethernet MAC, and the processor's PTP client uses those timestamps to align the fabric's hardware clock with the O-DU reference, establishing the radio time base and OFDM symbol boundaries.

\begin{figure}[t]
  \centering
  \includegraphics{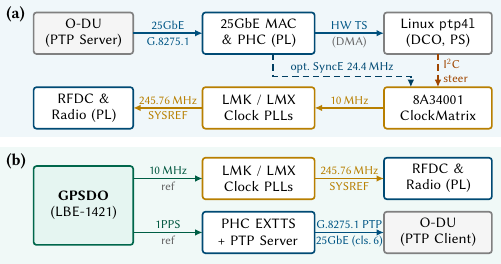}
  \caption{Dual synchronization modes: (a)~ClockMatrix-based PTP client and (b)~GPSDO-based PTP server.}
  \label{fig:sync-modes}
  \Description{A two-band block diagram illustrating SORU's dual synchronization modes. Band (a), shaded light blue, shows the ClockMatrix-based PTP client mode: the O-DU PTP server sends 25GbE G.8275.1 PTP frames to the 25GbE MAC and PHC in PL, which sends hardware timestamps via DMA to Linux ptp4l on PS; ptp4l steers an 8A34001 ClockMatrix over I2C (optionally assisted by a 24.4 MHz SyncE clock), which feeds 10 MHz into the LMK/LMX clock PLLs generating 245.76 MHz and SYSREF for the RFDC and radio fabric. Band (b), shaded light green, shows the GPSDO-based PTP server mode: a GPSDO such as LBE-1421 feeds 10 MHz via J14 into the LMK/LMX clock PLLs for 245.76 MHz and SYSREF on the top branch, while feeding 1PPS via J7 and AJ13 into the PHC external timestamp unit and PTP server on the bottom branch, transmitting 25GbE G.8275.1 clockClass 6 PTP frames to synchronize the O-DU as a PTP client.}
\end{figure}

\textbf{Frequency synchronization and dual sync modes.}
From the same timestamps, the PTP client estimates frequency error and steers the on-board oscillator driving the radio clock.
As illustrated in \cref{fig:sync-modes}, \name{} supports two hardware synchronization modes across our target RFSoC boards (\cref{app:sec:multiboard,app:sec:wiring}): (1)~a \emph{ClockMatrix-based PTP client} mode (native on AMD ZCU208/ZCU216 and supported on RealDigital RFSoC~4x2 via an external 8A34001-EVK~\cite{device:8a34001_evk}), in which \texttt{ptp4l} steers the Renesas ClockMatrix via I\textsuperscript{2}C (optionally assisted by a recovered SyncE clock) to lock the LMK/LMX PLLs to an external O-DU PTP server; and (2)~a \emph{GPSDO-based PTP server} mode (default on RFSoC~4x2 using a \qty{10}{MHz} and 1PPS GPSDO such as Leo Bodnar LBE-1421), in which \qty{10}{MHz} locks the RFSoC's LMK/LMX radio PLLs directly while 1PPS is hardware-timestamped by the fabric PHC (\texttt{EXTTS}), allowing \texttt{ptp4l} on \name{} to serve as an ITU-T G.8275.1 \texttt{clockClass~6} primary time source over \qty{25}{GbE} so the O-DU synchronizes its NIC PHC and host clock (\texttt{ptp4l}/\texttt{phc2sys}) as a PTP client without an external ClockMatrix.
While we use the 8A34001-EVK on RFSoC~4x2 for direct register compatibility with ZCU208 and ZCU216, cheaper I\textsuperscript{2}C-steered DCO/PTP clock-synthesizer alternatives (or the GPSDO mode above) can fulfill the same external synchronization role.

\subsection{RF Data Path}

\textbf{RF data converters.}
In our hardware-qualified \qty{20}{MHz} prototype, the FPGA fabric processes baseband IQ samples at \qty{30.72}{MS/s} per antenna chain, using an $8\times$ fabric FIR filter chain to reach \qty{245.76}{MS/s}; in our runtime-selectable \qty{20}{}, \qty{40}{}, and \qty{100}{MHz} single-bitstream architecture, each antenna chain runs a unified 4096-point transform at \qty{122.88}{MS/s} with a $2\times$ fabric FIR filter chain.
In both cases, the RF data converters apply a further $16\times$ interpolation or decimation to reach the \qty[group-digits=none]{3.93216}{GS/s} converter rate.
Carrier up-conversion and down-conversion are performed by the converters' built-in digital mixers operating in the second Nyquist zone, keeping all fabric logic strictly at baseband.
All converter ports share a unified sample grid in the fabric, and the converter tiles are synchronized to a common SYSREF pulse so that multiple antenna chains remain tightly aligned in time.

\textbf{RF frontend.}
The external RF frontend filters, amplifies, and switches each antenna between transmit and receive paths under the FPGA's hardware TDD safety window (\cref{sec:lowphy-pipeline}).
Its wideband PCB implementation is detailed in \cref{sec:rf-frontend}.

\subsection{Control and Management}

Downlink and uplink scheduling arrives as O-DU control-plane messages, which the FPGA fabric terminates and paces into timed per-symbol grants as described in \cref{sec:lowphy-pipeline}.
\name{} advertises its reception and transmission delay windows to the O-DU and uses hardware receive timestamps to classify every incoming control- and user-plane packet as early, on time, or late, aggregating counter events from the receive front end, C-plane parser, and grant pacer into hardware telemetry snapshots.

The management plane is implemented as a NETCONF server supporting standard O-RAN YANG models.
Through NETCONF, the O-DU configures carriers (including active bandwidth selection on the single-bitstream image), user-plane endpoints, and compression settings, and monitors radio capabilities, delay parameters, synchronization status, active alarms, and receive-window counters.
A single management application owns this lifecycle: it loads configuration, launches the PTP client during platform bring-up, and starts the configuration and telemetry daemon once the first carrier is activated.

%% file: sections/implementaiton.tex
\subsection{Rapid Implementation Using \siderix{}}
Rather than relying on hand-written Verilog or unconstrained generic coding agents generating raw RTL, \name{} is built directly with \siderix{}~\cite{online:siderix}, which compiles the executable Rust radio specification into timing-closed FPGA hardware, automates board-level IP assembly, and supplies a deterministic four-level verification harness.
Operating inside \siderix{}'s structured compilation and verification loop, coding agents co-authored the Rust radio specification alongside the supporting Linux kernel driver, configuration and telemetry daemon, management application, packaging scripts, and test suites.
As system architects, we defined the engineering specification, assembled the laboratory testbed and custom RF frontend, and retained explicit control over every hardware deployment.

\begin{figure}[t]
  \centering
  \includegraphics{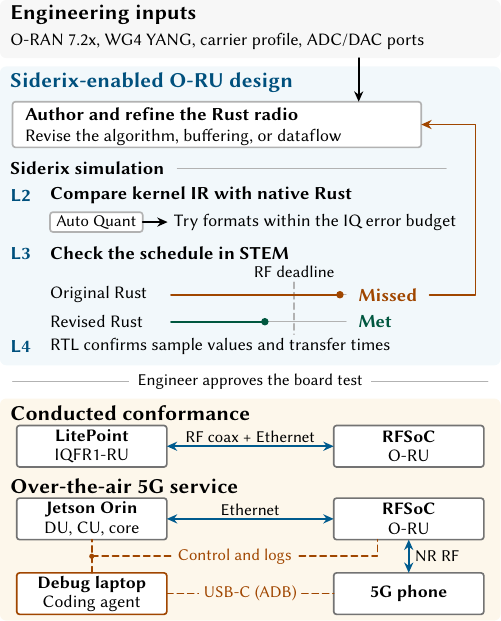}
  \caption{\siderix{}-enabled design, verification, and hardware testing workflow for \name{}.}
  \Description{The O-RAN interfaces, carrier profile and converter ports define the inputs. The design loop implements the radio in Rust using Siderix. At L2, Siderix compares kernel IR with native Rust. Auto Quant can evaluate numeric formats against an IQ error budget. At L3, the STEM timing diagram illustrates an original implementation missing its RF deadline and a revised implementation meeting it. The missed deadline feeds back to the Rust implementation. RTL confirms sample values and transfer times. For conducted RF tests, the LitePoint and RFSoC O-RU connect by RF coax and Ethernet. For over-the-air service, the Jetson Orin connects to the RFSoC O-RU by Ethernet, and the radio serves a 5G phone. A debug laptop running the bench workflow connects to the Orin and RFSoC O-RU for control and logs, and to the phone by USB-C using Android Debug Bridge.}
  \label{fig:agentic-workflow}
\end{figure}

\subsubsection{Specification and System Constraints}
We anchored the \siderix{} development loop with a four-part engineering specification.
First, we defined the external functional requirements: split~7.2x Category~A fronthaul interoperability~\cite{std:split_7.2x} with an unmodified OCUDU O-DU and O-CU~\cite{online:ocudu}, PTP-based time and frequency synchronization over that link, end-to-end attachment and data service for a commercial 5G smartphone, and conformance test cases on an O-RAN tester.
A declarative carrier profile (\texttt{ru\_config.json}) defines the radio parameters, O-RAN WG4 YANG modules specify the management interface (including \texttt{o-ran-\allowbreak uplane-\allowbreak conf} for endpoint configuration and \texttt{o-ran-sync} for synchronization), and a per-board descriptor maps the logical 2T2R radio chains onto the target RFSoC's physical DAC/ADC tiles, transceiver lanes, and TDD control pins (\cref{app:sec:multiboard}).
Second, we provided a target reference architecture reflecting the hardware--software partitioning in \cref{sec:partitioning}, 
giving a concrete structural blueprint against which remaining implementation gaps could be tracked.
Third, we specified quantitative acceptance gates for every bring-up stage.
For example, the initial timing stage passes only if PTP remains locked for \qty{600}{s} with a time error within \qty{100}{ns} RMS and \qty{1000}{ns} peak, and if the radio time base becomes valid within \qty{120}{s} and stays valid for \qty{900}{s}.
Fourth, we enforced strict operational guardrails on hardware interaction: no manual register poking is permitted, clocks and data converters may be configured only by the packaged deployment runner, acceptance gates and thresholds cannot be bypassed or relaxed, any failed check aborts the run while preserving full logs, and every procedure must complete without power cycling, physical resets, recabling, or manual intervention at the board.

\subsubsection{\siderix{} Compilation and Multi-Level Verification}
Given the carrier profile in \cref{fig:agentic-workflow} (bandwidth, subcarrier spacing, and FFT size), the entire real-time radio core is authored in Rust and compiled to synthesizable RTL by \siderix{}~\cite{online:siderix}, covering eCPRI receive routing, real-time C-plane parsing, BRAM grant pacing, direct grant routing, counter aggregation (\texttt{event\_join}), downlink parsing and resource grids, dedicated UL and PRACH FFT front-ends, the unified per-antenna UL/PRACH back-end (shared grant service, retained-BRAM grid store, BFP compression, and Ethernet packetization), UNC16, BFP14, and BFP9 codecs, receive buffering, and timed converter interfacing.
Third-party and vendor IP blocks (such as AMD's \texttt{xfft:9.1} core~\cite{online:amd_ip_xfft} for OFDM transforms) are registered with \siderix{} as characterized compiler operators carrying explicit port timing, resource profiles, and a bit-accurate reference model, allowing the compiler to co-schedule them directly alongside the surrounding Rust datapath and emit their instantiations automatically.
Three general \siderix{} compiler optimizations keep the compiled radio core compact without altering the Rust specification: accurate per-bit storage pricing distinguishing two-entry register FIFOs from RAM read-latency bypass multiplexers so wide streaming merge queues stay in distributed LUTRAM rather than spilling onto flip-flops (saving over \num{5}k logic LUTs and \num{10}k flip-flops in Ethernet transmit merging alone); stream-capture home coalescing with LUT-aware single-tier write multiplexing to minimize telemetry-join register overhead; and unconditional-transition idle functional-unit masking.

Before any FPGA synthesis run, \siderix{} verifies the Rust specification across four tightly coupled levels (L1--L4).
First, identical inputs execute through native Rust (L1) and the bit-accurate \siderix{} kernel intermediate representation (L2) to confirm IQ equivalence; for kernels with an accuracy budget, Auto Quant explores fixed-point formats against the reference.
Next, \siderix{}'s Spatial-Temporal Equivalence Mapping (STEM) schedule model (L3) checks whether the compiled pipeline meets real-time radio deadlines.
For example, an early uplink design matched native Rust values but fed the FFT too slowly for consecutive PRACH windows; guided directly by STEM feedback, the Rust pipeline was revised to decouple ADC capture from buffer reads and batch sample transfers, delivering every requested PRACH window across both antennas.
Finally, automated RTL co-simulation (L4) verifies bit-exact outputs and cycle-accurate transfer timing.
Every radio-core function is co-simulated against its Rust source, followed by full-core simulation on O-DU fronthaul traffic (Ethernet-fed downlink bursts, PRACH slots, and uplink captures) checked against reference outputs.

\subsubsection{RFSoC Integration and Clock Distribution}
We target Gen-3 AMD Zynq UltraScale+ RFSoC platforms (\texttt{XCZU48DR} and \texttt{XCZU49DR}) for 2T2R sub-\qty{6}{GHz} TDD operation at \qty{30}{kHz} subcarrier spacing, supporting ZCU208~\cite{device:zcu208}, ZCU216~\cite{device:zcu216}, and RealDigital RFSoC~4x2~\cite{device:rfsoc4x2} from the same \siderix{}-compiled radio core (\cref{app:sec:multiboard}).
Using \siderix{}'s board integration flow, the compiled radio core is stitched with existing vendor IP cores providing the \qty{25}{Gb/s} Ethernet PCS and MAC, PTP hardware clock, RF data converter interfaces, transmit and receive FIR filters, DMA engine, and processor interconnects.
The single-bitstream PL C-plane build supports runtime-selectable \qty{20}{}, \qty{40}{}, and \qty{100}{MHz} carriers (51, 106, or 273~PRBs) over a unified 4096-point transform at \qty{122.88}{MS/s}, eliminating per-slot processor-to-fabric C-plane round-trips.
In this architecture, the processor exchanges only non-real-time Ethernet traffic (PTP, ARP, and management) via DMA and writes carrier, endpoint, window, and phase-compensation configuration records while reading telemetry snapshots over a dedicated AXI-Lite FIFO.
All carrier and platform parameters live in declarative configuration contracts, isolating board-specific converter tile maps, \qty{25}{GbE} GTY lanes, clock profiles, and TDD pinouts from the core RTL (\cref{app:sec:multiboard,app:sec:wiring}).
Our shipped bitstreams size the external Ethernet and DMA framing wrappers outside the radio core for standard \qty{1500}{B} MTU. Because the compiled O-RU core itself already provisions \qty{9}{KiB} packet buffers and runtime-configurable uplink payload limits, extending to \qty{9000}{B} jumbo frames for one-packet-per-symbol transport is a straightforward board-wrapper and configuration extension (widening \texttt{FRAME\_BEATS} on the framing wrappers and updating link and M-plane MTU settings) without modifying the O-RU core.

For radio clock distribution, each board locks its RFSoC sample-clock PLLs (LMK/LMX) and Ethernet reference to either a PTP-steered clock synthesizer (such as the Renesas ClockMatrix 8A34001~\cite{device:8a34001}, on-board on ZCU208/ZCU216 or external on RFSoC~4x2) or a \qty{10}{MHz}/1PPS GPSDO in PTP server mode (\cref{sec:synchronization,app:sec:wiring}).

\subsubsection{Hardware-in-the-Loop Bring-Up}
To keep hardware testing under human control, the development environment has no direct board access.
Each build produces a self-contained package containing the bitstream, hardware description, driver, daemon, management software, and bring-up runner, along with a hash manifest verified by the runner before execution.
The runner steps through gated bring-up stages: clock and converter initialization, fronthaul bring-up with PTP lock and radio time validity, carrier activation with the O-DU, and phone attachment.
Each stage archives logs, PTP offsets, and FPGA counters and fault records.

A supervised bench workflow on the laboratory host runs the package and returns the archive, while LitePoint conformance tests~\cite{device:litepoint} follow the same flow via plain-text sheets specifying instrument settings and readings.
Because the \siderix{}-compiled fabric counts every dropped, early, or late frame, section, and symbol, a single run isolates failures to a specific stage and cause, letting iteration converge despite slow bitstream builds.
Hardware-only faults, such as reference frequency offsets or delayed control messages, thus surface cleanly as counters and logs.
Any failure seen on the bench or tester is first reproduced and fixed in directed \siderix{} L4 simulation before rebuilding the bitstream.

\subsection{Driver Implementation}
A custom Linux kernel driver exposes the fabric's Ethernet datapath as a standard network interface and registers the fabric's hardware clock as a Linux PTP hardware clock (PHC) supporting hardware transmit and receive timestamping.
In ClockMatrix PTP-client mode, when \texttt{ptp4l} requests frequency adjustments, the driver writes directly to the ClockMatrix digitally controlled oscillator (DCO) over I\textsuperscript{2}C (initialized by a boot-time start-up utility before the FPGA bitstream loads, after which the kernel driver retains exclusive DCO ownership).
In GPSDO PTP-server mode, the driver exposes hardware external-timestamping of the 1PPS reference input so \texttt{ptp4l} disciplines and serves PTP over \qty{25}{GbE}.

\subsection{Connecting to the O-DU and O-CU}
We run the unmodified OCUDU O-DU and O-CU stack~\cite{online:ocudu} on an NVIDIA Jetson AGX Orin~\cite{karumbunathan2022jetson} equipped with an Intel E810 network adapter~\cite{device:intel_e810}.
In PTP-client mode, the Orin serves as the laboratory fronthaul PTP server, using \texttt{phc2sys} from \texttt{linuxptp}~\cite{online:linuxptp} to lock the E810's PHC to the host system clock; in GPSDO mode, the O-RU serves PTP and the Orin locks as a client.
The O-DU and \name{} exchange control-plane and user-plane traffic over a dedicated VLAN using 9-bit BFP compression for IQ samples, while the NETCONF management plane shares the same optical fiber.

\subsection{Sub-\qty{6}{GHz} RF Frontend}
\label{sec:rf-frontend}

\textbf{Bandpass filters.}
External bandpass filters provide image rejection and suppress out-of-band noise and interference for the chosen operating band.
For our band~n48/n78 prototype, we use \qtyrange{3550}{3700}{MHz} bandpass filters~\cite{device:gpio_bpf_n48}, placed inline on separate transmit and receive paths for bare RFDC testing or directly at each antenna port in front of the antennas after the TDD RF frontend when transmit power stays within the filter's rating (\cref{fig:demo,app:sec:wiring}).

\begin{figure}
  \input{fig/sub6_rfe_pcb}
  \caption{Sub-\qty{6}{GHz} RF frontend: (a)~PCB photo and (b)~key specifications.}
  \label{fig:sub6_rfe_pcb}
  \Description{Photograph and key specification table of the custom single-antenna sub-6 GHz RF frontend PCB integrating a transmit power amplifier, receive low-noise amplifier, and SPDT TDD switch.}
\end{figure}

\textbf{Amplifiers and switches.}
\Cref{fig:sub6_rfe_pcb} shows our custom single-antenna RF frontend PCB and its specifications.
Fabricated on 4-layer RO4350B substrate at approximately \$100 per unit (in a 20-board batch), the board was hand-routed without AI assistance.
On the transmit chain, a Mini-Circuits PHA-1H+~\cite{device:pha-1+} amplifies the DAC output; on the receive chain, a Mini-Circuits PSA2-6+~\cite{device:psa2-6+} amplifies the incoming antenna signal ahead of the ADC.
Both amplifiers are biased at \qty{5}{V} through RF chokes, and an HMC536LP2E~\cite{device:hmc536lp2} single-pole double-throw (SPDT) switch routes the shared antenna port between transmit and receive paths.
Across band n48, the assembled frontend achieves measured end-to-end gains of approximately \qty{9}{dB} on transmit and \qty{12}{dB} on receive, inclusive of SMA connector and SPDT T/R switch insertion losses.
The board generates the switch's two complementary control signals from a single select input using a buffer and two cascaded inverters, with a pull-down resistor ensuring that the frontend defaults safely to receive mode whenever undriven.
This select line accepts \qtyrange{2.5}{5}{V} logic, so RFSoC boards with \qty{1.8}{V} TDD outputs (such as ZCU208 and ZCU216) interface through an active push-pull level shifter, whereas boards with \qty{3.3}{V} outputs (such as RFSoC~4x2) drive the select line directly (weak pull-up translators can droop against the fail-safe pull-down; \cref{app:sec:wiring}).
Two unpopulated bypass connector footprints tap the transmit amplifier output and receive amplifier input directly, allowing either chain to be operated independently of the switch.
Power is supplied at \qty{5}{V} via either a USB Type-C port or a standard two-pin header (drawing approximately \qty{0.21}{A} per board), then boosted to \qty{5.7}{V} and stepped back down to \qty{5}{V} through a low-noise linear regulator to provide a clean rail for the amplifiers and switching logic.
This frontend PCB was developed as part of the Houdini SDR platform~\cite{online:houdini} under the NSF PAWR initiative, and its PCB design will be open-sourced at 
\url{https://github.com/Houdini-SDR}.

\textbf{Antennas.}
We connect wideband sub-\qty{6}{GHz} monopole antennas~\cite{device:ant-5gwws4-sma} to form the 2T2R array.
Because the amplifier and switch stages are wideband, the same frontend PCB can be reused across other sub-\qty{6}{GHz} bands simply by swapping the bandpass filters and antennas.

%% file: fig/sub6_rfe_pcb.tex
\sffamily%
\begin{tikzpicture}[
  , thick
  , subfig cap/.style = {
    , font = \footnotesize\rmfamily\bfseries
    , inner sep = 1pt
    , outer sep = 0
    , anchor = south west
  }
  , photo/.style = {
    , inner sep = 0
    , outer sep = 0
    , anchor = south west
  }
  , spec value/.style = {
    , font = \fontsize{6.5}{7.5}\selectfont
    , text height = 4.6pt
    , text depth = 1.5pt
    , inner xsep = 2.5pt
    , inner ysep = 0
    , outer sep = 0
    , anchor = west
  }
  , spec item/.style = {
    , spec value
    , font = \fontsize{6.5}{7.5}\selectfont\bfseries
  }
  , spec title/.style = {
    , spec item
    , inner xsep = 1pt
    , anchor = base east
  }
  , x = .1\linewidth
  , y = .1\linewidth
]
  \def\specL{5.2}
  \def\specM{6.9}
  \def\specB{.44}
  \def\specT{5.98}
  \def\specN{13}
  \pgfmathsetmacro\specH{(\specT - \specB) / \specN}
  \coordinate (spec east) at (\linewidth, 0);
  \useasboundingbox (0, 0) rectangle (spec east |- 0, \specT);

  \node [photo] at (0, 0) {\includegraphics[width=.5\linewidth]{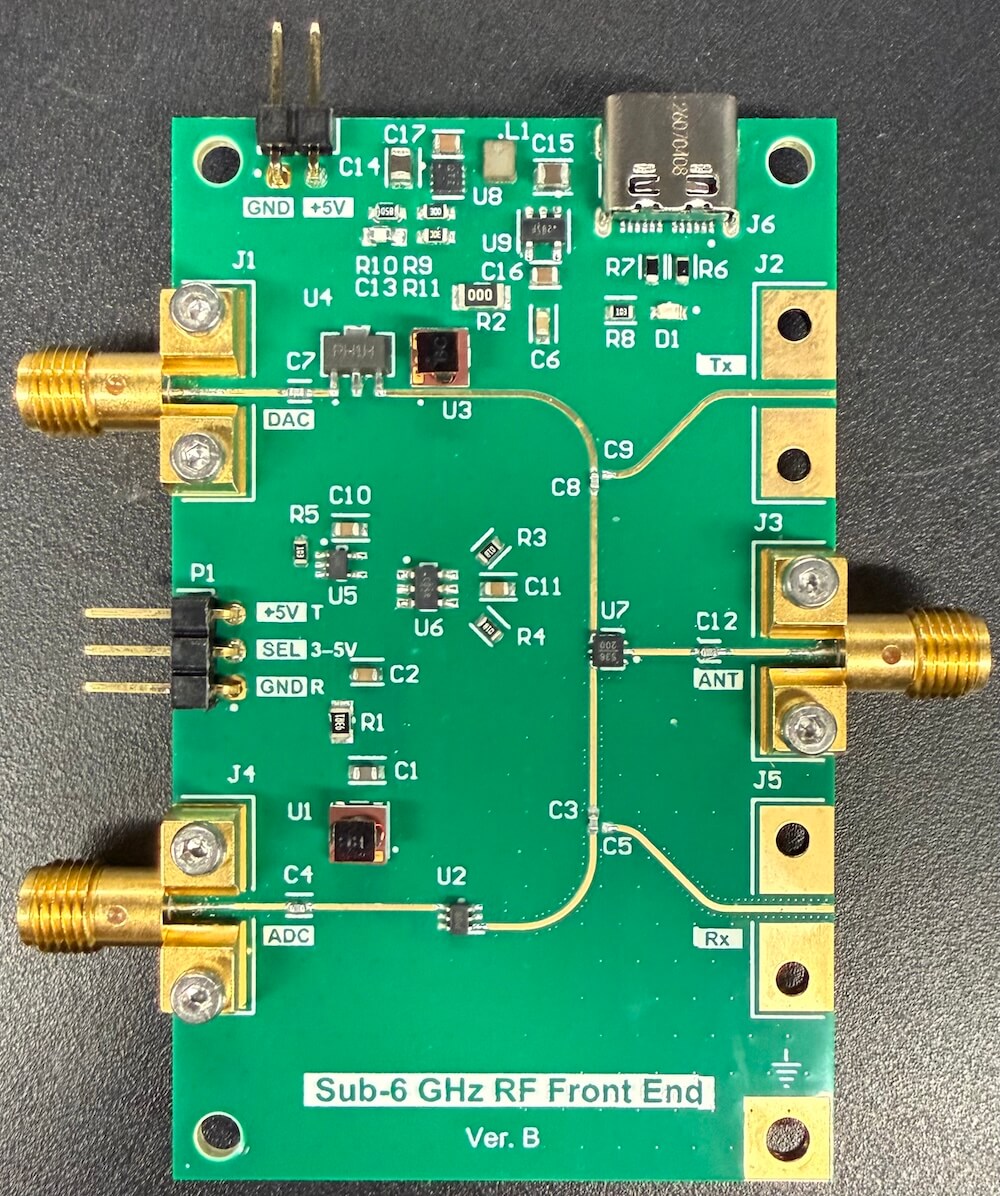}};

  \foreach \specitem/\specvalue [count = \i] in {
      {Frequency}/{\qtyrange{0.05}{6}{GHz}}
    , {Tx amplifier}/{PHA-1H+~\cite{device:pha-1+}}
    , {Tx gain}/{\qty{9}{dB} typ.\ @ \qty{3.6}{GHz}}
    , {Rx amplifier}/{PSA2-6+~\cite{device:psa2-6+}}
    , {Rx gain}/{\qty{12}{dB} typ.\ @ \qty{3.6}{GHz}}
    , {T/R switch}/{HMC536LP2E~\cite{device:hmc536lp2}}
    , {T/R control}/{1 line, \qtyrange{2.5}{5}{V} logic}
    , {Idle state}/{receive}
    , {T/R bypass}/{Tx/Rx ports, not placed}
    , {Supply}/{USB-C or 2-pin, \qty{5}{V}}
    , {Current}/{\qty{\sim 0.21}{A}}
    , {PCB}/{4-layer RO4350B}
    , {Board size}/{\qtyproduct[product-units = single]{45 x 72.7}{mm}}
  } {
    \pgfmathsetmacro\specy{\specT - (\i - .5) * \specH}
    \ifodd\i\else
      \fill [black!8] (\specL, {\specy - .5 * \specH}) rectangle (spec east |- 0, {\specy + .5 * \specH});
    \fi
    \node [spec item] at (\specL, \specy) {\specitem};
    \node [spec value] at (\specM, \specy) {\specvalue};
  }
  \draw [line cap = butt, yshift = -.5\pgflinewidth] (\specL, \specT) -- (spec east |- 0, \specT);
  \draw [line cap = butt] (\specL, \specB) -- (spec east |- 0, \specB);

  \node [subfig cap, fill = black, text = white, fill opacity = .5, text opacity = 1] at (0, 0) {(a)};
  \node [subfig cap] (cap b) at (\specL, 0) {(b)};
  \node [spec title] at (spec east |- cap b.base) {Sub-\qty{6}{GHz} RF frontend, Ver.~B};
\end{tikzpicture}%

%% file: sections/evaluation.tex
\subsection{FPGA Resource Usage and Timing Verification}
\label{sec:fpga-util}
\Cref{tab:fpga-util} reports post-route Vivado 2025.2~\cite{online:vivado} resource utilization across all three supported Gen-3 RFSoC platforms: AMD ZCU208 (\texttt{XCZU48DR}), AMD ZCU216 (\texttt{XCZU49DR}), and RealDigital RFSoC~4x2 (\texttt{XCZU48DR}).
All three boards share the same programmable-logic die (\num{425280} LUTs, \num{850560} FFs, \num{1080} BRAMs, 80 URAMs, \num{4272} DSPs) and instantiate the single-bitstream 2T2R \name{} core with real-time PL C-plane termination (\cref{sec:lowphy-pipeline}), supporting runtime-selectable \qty{20}{}, \qty{40}{}, and \qty{100}{MHz} carriers.
On ZCU208, the compiled radio core consumes \num{144101} LUTs (\qty{33.9}{\percent}: \num{118943} logic and \num{25158} memory), \num{179832} FFs (\qty{21.1}{\percent}), 300.0 BRAMs (\qty{27.8}{\percent}), 36 URAMs (\qty{45.0}{\percent}), and 184 DSPs (\qty{4.3}{\percent}).
Combining the shared UL/PRACH back-end with \siderix{}'s bit-width, storage-pricing, and UltraRAM packing optimizations reduces radio-core LUTs by \qty{15.5}{\percent} (logic LUTs by \qty{18.9}{\percent}), FFs by \qty{18.5}{\percent}, and BRAM by \qty{9.9}{\percent} relative to dedicated UL and PRACH lanes (\qty{-11.7}{\percent} whole-board LUTs and \qty{-13.3}{\percent} FFs).
All three routed builds close timing across the \qty{245.76}{MHz} radio, \qty{390.625}{MHz} Ethernet, and \qty{100}{MHz} PS clock domains with zero failing endpoints, DRC errors, or unsafe clock-domain crossings, leaving over half of the LUT and Block RAM fabric free for higher antenna counts or on-fabric Category~B extensions.

\begin{table}[t]
  \centering
  \caption{Post-route FPGA utilization.}
  \label{tab:fpga-util}
  \scriptsize
  \setlength{\tabcolsep}{0pt}
  \renewcommand{\arraystretch}{1.12}
  \begin{tabular*}{\columnwidth}{@{\extracolsep{\fill}}lrrrr@{}}
    \toprule
    \textbf{Res.} & \textbf{O-RU Core} & \textbf{ZCU208} & \textbf{ZCU216} & \textbf{RFSoC 4x2} \\
    \midrule
    LUTs             & 144.1k (33.9\%) & 202.7k (47.7\%)     & 207.5k (48.8\%)     & 207.3k (48.7\%)     \\
    \enspace Logic   & 118.9k (28.0\%) & 154.5k (36.3\%)     & 155.1k (36.5\%)     & 154.9k (36.4\%)     \\
    \enspace Memory  & 25.2k (11.8\%)  & 48.2k (22.6\%)      & 52.4k (24.5\%)      & 52.4k (24.5\%)      \\
    FF               & 179.8k (21.1\%) & 267.4k (31.4\%)     & 271.0k (31.9\%)     & 270.9k (31.9\%)     \\
    CARRY8           & --              & \num{5803} (10.9\%) & \num{5827} (11.0\%) & \num{5814} (10.9\%) \\
    BRAM             & 300.0 (27.8\%)  & 500.5 (46.3\%)      & 491.0 (45.5\%)      & 491.0 (45.5\%)      \\
    URAM             & 36 (45.0\%)     & 36 (45.0\%)         & 36 (45.0\%)         & 36 (45.0\%)         \\
    DSP              & 184 (4.3\%)     & 705 (16.5\%)        & 710 (16.6\%)        & 710 (16.6\%)        \\
    GTY              & 0 (0\%)         & 1 (6.3\%)           & 1 (6.3\%)           & 2 (12.5\%)          \\
    MMCM             & 0 (0\%)         & 1 (12.5\%)          & 1 (12.5\%)          & 1 (12.5\%)          \\
    IOB              & 0 (0\%)         & 13 (3.7\%)          & 17 (4.2\%)          & 15 (4.3\%)          \\
    \bottomrule
  \end{tabular*}
\end{table}

\begin{figure*}[t]
  \centering
  \includegraphics[width=\textwidth]{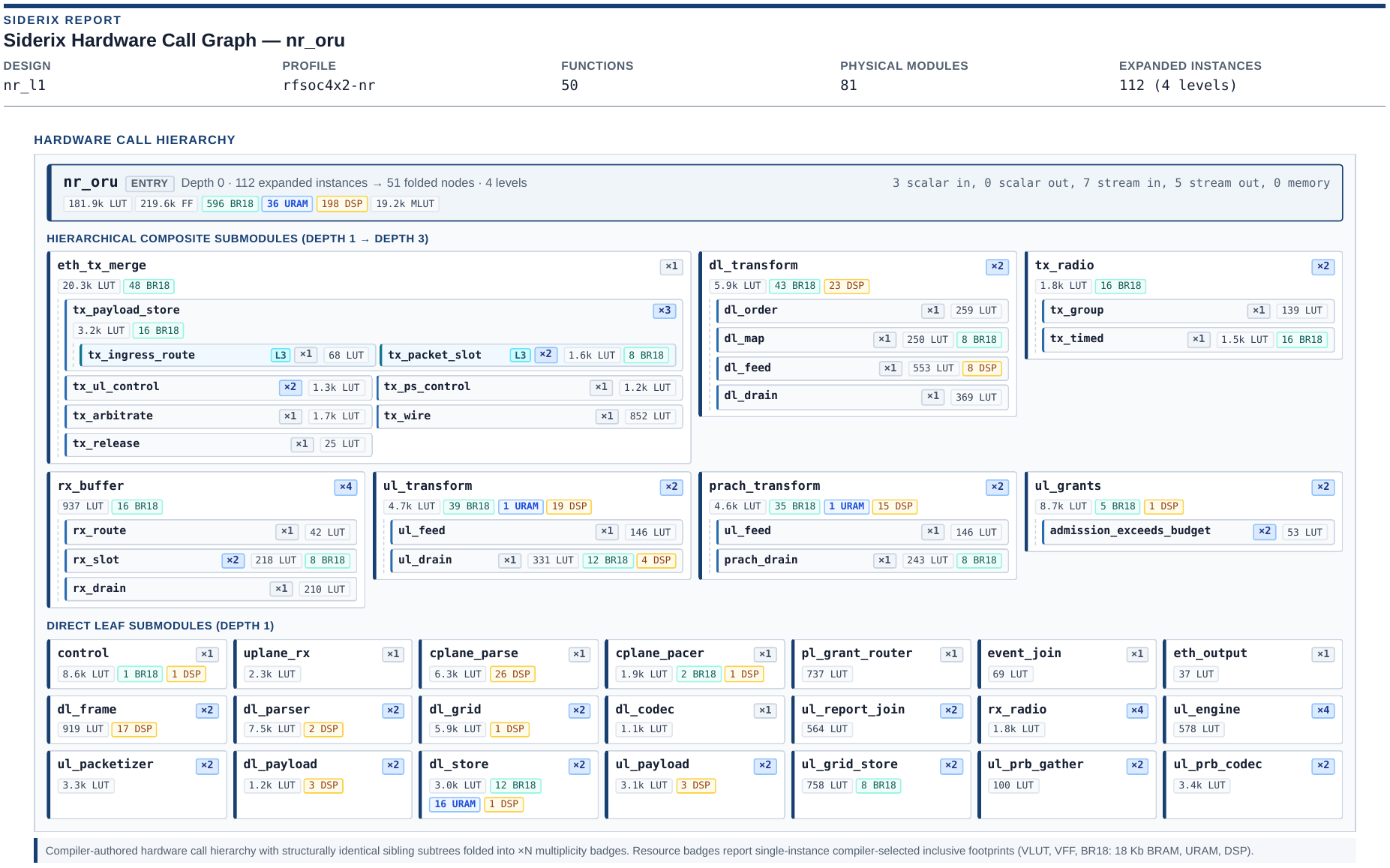}
  \caption{Native four-level hardware call graph of \texttt{nr\_oru} exported directly from \siderix{}'s HTML report, showing 50 compiled Rust functions expanded into 81 physical modules and 112 call instances (51 structurally folded nodes) with single-instance inclusive pre-synthesis resource footprints.}
  \label{fig:call-graph}
  \Description{Native Siderix HTML report exported to vector PDF showing the four-level hardware call graph of nr_oru (50 functions, 81 physical modules, 112 expanded instances folded into 51 unique structural nodes across depth 0 to 3). The top entry card for nr_oru reports 181.9k LUT, 219.6k FF, 596 BR18, 36 URAM, 198 DSP, and 19.2k MLUT. Underneath, seven hierarchical composite submodules expand recursively (eth_tx_merge reaching depth 3 via 3x tx_payload_store to tx_ingress_route and 2x tx_packet_slot; 2x dl_transform; 2x tx_radio; 4x rx_buffer; 2x ul_transform; 2x prach_transform; and 2x ul_grants calling 2x admission_exceeds_budget), followed by a 3x7 grid of 21 direct depth-1 leaf submodules with per-instance resource badges.}
\end{figure*}

\textbf{Hierarchical compilation and pre-synthesis model fidelity.}
\Cref{fig:call-graph} visualizes the four-level hardware call hierarchy emitted directly by \siderix{}'s compiler report for \texttt{nr\_oru}, illustrating how a single high-level Rust entry compiles into 50 functions, 81 physical modules, and 112 expanded instances across depth~0--3 without hand-written RTL structural plumbing.
The compiler preserves explicit hardware sharing and replication directly from the Rust process graph (such as a single shared \texttt{dl\_codec} and \texttt{eth\_tx\_merge}, two per-antenna downlink and shared UL/PRACH back-end pipelines, four UL/PRACH capture front-ends, and three depth-3 \texttt{tx\_payload\_store} banks inside \texttt{eth\_tx\_merge}) and attaches inclusive per-module resource accounting at every level.
\Cref{tab:siderix-fidelity} compares \siderix{}'s pre-synthesis resource predictions against Vivado~2025.2 post-route actuals on the compiled radio core: memory and DSP binding match tightly (\qty{0.0}{\percent} error on URAM, \qty{-0.7}{\percent} on Block RAM, and \qty{+7.6}{\percent} on DSP), while FF (\qty{+22.1}{\percent}) and LUT (\qty{+26.3}{\percent}) estimates serve as conservative pre-optimization upper bounds.
Across our compiler optimization waves (baseline to shared UL/PRACH back-end with narrow-width tracking and URAM packing), \siderix{}'s pre-synthesis estimate tracked the radio-core LUT reduction at \qty{-15.2}{\percent} (\num{214.5}k to \num{181.9}k VLUT), closely matching Vivado's post-route reduction (\qty{-15.5}{\percent}) and enabling rapid architectural exploration before committing to place-and-route.

\begin{table}[t]
  \centering
  \caption{\siderix{} pre-synthesis prediction vs.\ Vivado 2025.2 post-route actuals (O-RU core on \texttt{XCZU48DR}).}
  \label{tab:siderix-fidelity}
  \scriptsize
  \setlength{\tabcolsep}{0pt}
  \renewcommand{\arraystretch}{1.12}
  \begin{tabular*}{\columnwidth}{@{\extracolsep{\fill}}lrrr@{}}
    \toprule
    \textbf{Resource} & \textbf{\siderix{} Est.} & \textbf{Vivado Post-Route} & \textbf{Delta} \\
    \midrule
    LUTs             & 181.9k (42.8\%) & 144.1k (33.9\%) & +26.3\% (bound) \\
    FF               & 219.6k (25.8\%) & 179.8k (21.1\%) & +22.1\% (bound) \\
    BRAM (RAMB36)    & 298.0 (27.6\%)  & 300.0 (27.8\%)  & $-$0.7\% \\
    URAM             & 36 (45.0\%)     & 36 (45.0\%)     & 0.0\% (exact) \\
    DSP              & 198 (4.6\%)     & 184 (4.3\%)     & +7.6\% \\
    \bottomrule
  \end{tabular*}
\end{table}

\textbf{Cycle-accurate latency and burst verification.}
In full-core Vivado Xsim co-simulation, the \qty{20}{MHz} core matches the L3 schedule bit- and cycle-exact across \num{356528} cycles, and the integrated PL C-plane completes grant derivation in \qty{2.23}{\us} (Section Type~1 downlink), \qty{2.25}{\us} (Section Type~1 uplink), and \qty{2.67}{\us} (Section Type~3 PRACH), with \qty{1.06}{\us} lookahead release from the BRAM pacer.
Under single-period UL/PRACH contention (8 captured frames), full-IP Xsim confirms bit-exact replay with worst-case latencies of \qty{62.4}{\us} (UL) and \qty{53.2}{\us} (PRACH), preserving \qty{387.6}{\us} (\qty{86.1}{\percent}) $T_{a3}$ headroom.
Under simultaneous back-to-back two-period TDD bursts (132 frames), worst-case UL latency measures \qty{70.0}{\us} (\qty{84.4}{\percent} $T_{a3}$ headroom) with zero egress backpressure and \qty{155.1}{\us} (\qty{65.5}{\percent} headroom) under a \qty{100}{\us} egress stall, while PRACH stays tightly bounded at \qtyrange{54.1}{54.2}{\us}.

\subsection{Conformance Testing}

\subsubsection{Testing Setup}
\begin{figure}
  \includegraphics{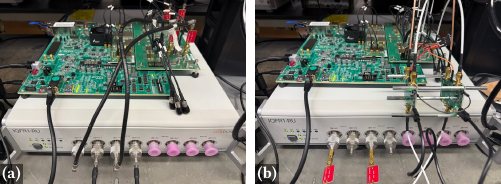}
  \caption{Conformance test setup with LitePoint: (a)~bare and (b)~RFE.}
  \label{fig:litepoint_test}
  \Description{Two photographs of the conducted O-RAN conformance test bench connecting an AMD ZCU208 RFSoC to a LitePoint IQFR1-RU tester over 25 GbE optical fronthaul: (a) direct coaxial RFDC connections through baluns and bandpass filters without the custom RF frontend, and (b) single-port TDD connections routed through the custom dual-chain sub-6 GHz RF frontend PCBs.}
\end{figure}

We evaluate O-RAN conformance~\cite{std:oran_wg4_conf} on the single-bitstream 2T2R PL C-plane image running on AMD ZCU208 (PYNQ~4.0~\cite{online:pynq}) using a LitePoint IQFR1-RU~\cite{device:litepoint} acting as both O-DU and ITU-T G.8275.1 LLS-C1 PTP server over \qty{25}{GbE} optical fronthaul at standard \qty{1500}{B} MTU (exercising hardware multi-fragment downlink reassembly and uplink PRB segmentation at \qty{40}{} and \qty{100}{MHz}).
As shown in \cref{fig:litepoint_test}, we qualify the identical bitstream in two conducted configurations: (a)~direct RFDC coaxial connections via external baluns and bandpass filters (\emph{bare}), and (b)~single-port TDD operation through our custom dual-chain sub-\qty{6}{GHz} RF frontend (\emph{RFE}, integrating PA, LNA, and SPDT T/R switch; \cref{sec:rf-frontend}).
Carriers switch at runtime across \qty{20}{}, \qty{40}{}, and \qty{100}{MHz} (\qty{30}{kHz} SCS, TDD) within the \qtyrange{3550}{3700}{MHz} band (n48/n78, nominal center \qty[group-digits=none]{3625.14}{MHz} and off-center \qty{3564}{}, \qty{3600}{}, and \qty{3645}{MHz}).
All applicable M-, UC-, and S-plane cases across the 39 non-FDD suite entries pass at all three bandwidths in both setups, with zero DMA or datapath errors across over \num{394}M receive and \num{62}M transmit packets.
\Cref{app:sec:comformance_results} provides the complete per-clause matrix and RF breakdown, and \cref{app:sec:ablation} presents an on-board PS-versus-PL C-plane ablation confirming \qtyrange{90.5}{90.8}{\percent} lower daemon CPU load, up to $225.6\times$ fewer DMA interrupts, and up to $294.5\times$ fewer Linux receive frames with identical RF fidelity.

\subsubsection{M-Plane}
All 28 management-plane conformance tests pass across \qty{20}{}, \qty{40}{}, and \qty{100}{MHz} in both bare and RFE configurations (84 runs each, zero failures).
Verified capabilities cover IPv4/SSH NETCONF Call Home, RFC~5277 event notifications, operational state retrieval, connection-supervision watchdogs, live sync-loss and datapath fault alarms, atomic A/B software updates over SFTP with SHA-256 verification and software reset, multi-operator role-based access control, dynamic U-plane endpoint reconfiguration, and diagnostic trace uploads.

\subsubsection{UC-Plane}
\begin{figure}[t]
  \centering
  \includegraphics{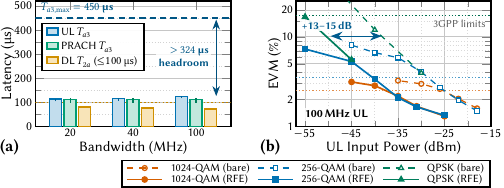}
  \caption{O-RAN conformance measurements: (a)~fronthaul timing margins and (b)~EVM sensitivity.}
  \label{fig:conformance-results}
  \Description{Two-panel plot summarizing O-RAN conformance timing and conducted RF performance. Panel (a) shows grouped bars across 20, 40, and 100 MHz for uplink T_a3 mean latency (112.9 to 123.8 microseconds), PRACH T_a3 mean latency (111.8 microseconds), and downlink T_2a,min,up verified pass lead (81.8, 75.8, and 73.5 microseconds), highlighting more than 324 microseconds of headroom below the 450 microsecond T_a3,max ceiling and comfortable margin below the 100 microsecond downlink specification. Panel (b) plots 100 MHz uplink active-slot EVM on a log scale versus input power from -55 to -18 dBm for 1024-QAM, 256-QAM, and QPSK comparing dashed Bare RFDC curves with solid custom RFE curves against dotted 3GPP EVM limits (2.5, 3.5, and 17.5 percent), illustrating a 13 to 15 dB receiver sensitivity gain from the RFE LNA.}
\end{figure}

All applicable user- and control-plane conformance tests pass across \qty{20}{}, \qty{40}{}, and \qty{100}{MHz} in both bare and single-port TDD RFE configurations, with the hardware TDD switch achieving over \qty{24}{dB} TX/RX isolation on the exact 7D1S2U (DDDDDDDSUU, \qty{5}{ms} period) slot boundary.
Passing coverage spans nominal and off-center carriers, extended and interleaved resource allocations, three-level (\qty{0}{}, \qty{-10}{}, and \qty{-20}{dB}) 256-QAM static IQ compression across UNC16, BFP14, and BFP9, positive and negative delay-window sweeps with M-plane performance counters on both chains, and Section Type~3 PRACH reception with \qty{100}{\percent} first-try preamble detection at both band edges (where the RFE LNA improves \qty{100}{MHz} mean PRACH EVM from \qtyrange{6.7}{7.1}{\percent} bare to \qtyrange{5.2}{6.4}{\percent}).
Hardware-timestamped uplink pipeline latencies ($T_{a3}$) remain well inside the \qtyrange{50}{450}{\us} O-RU window (\cref{fig:conformance-results}(a)), averaging \qty{112.9}{\us} at \qty{20}{MHz}, \qty{115.6}{\us} at \qty{40}{MHz}, \qty{123.8}{\us} at \qty{100}{MHz}, and \qty{111.8}{\us} for PRACH across all bandwidths, confirming zero latency penalty from sharing the UL/PRACH back-end.
On downlink, packet captures verify that \name{} satisfies its advertised $T_{2a,\min,\text{up}}=\qty{100}{\us}$ across all bandwidths and sustains error-free reception down to a \qty{73.5}{\us} last-fragment arrival floor at \qty{100}{MHz} (\qty{26.5}{\us} tighter than advertised).

\subsubsection{S-Plane}
All applicable ITU-T G.8275.1 functional and dynamic wander tests pass across \qty{20}{}, \qty{40}{}, and \qty{100}{MHz} in both bare and RFE configurations.
Functional testing verifies \qty{30}{s} hardware-guarded holdover and standard clock-class transitions ($6 \rightarrow 7 \rightarrow 248/255 \rightarrow 6$).
Dynamic 42-minute LLS-C1 wander sweeps at \qty{100}{MHz} pass both bare (\qty{+0.23}{ppb} frequency error, \qty{3.65}{\us} timing offset) and with the RFE (\qty{+0.13}{ppb}, \qty{3.61}{\us}), while steady-state PTP synchronization holds \qty{1.66}{ns} RMS offset (\qty{4}{ns} peak).

\subsubsection{Conducted RF Performance}
We characterize direct conducted RFDC and custom sub-\qty{6}{GHz} RFE performance from QPSK through 1024-QAM across \qty{20}{}, \qty{40}{}, and \qty{100}{MHz}.
Across both chains and all three bandwidths, the custom frontend provides approximately \qty{9}{dB} transmit gain and \qty{12}{dB} receive gain, inclusive of connector and SPDT T/R switch insertion losses.
On \qty{100}{MHz} downlink at nominal drive (\qty{-12.2}{dBFS}), 1024-QAM EVM measures \qty{1.00}{\percent} bare and \qtyrange{1.07}{1.13}{\percent} with the RFE (over $2\times$ margin below the \qty{2.5}{\percent} 3GPP limit), with 256-QAM EVM at \qtyrange{1.02}{1.04}{\percent} and unchanged ACLR (\qty{-43.8}{} to \qty{-47.0}{dBc} with RFE vs.\ \qty{-43.6}{} to \qty{-47.0}{dBc} bare).
Across a \qty{37}{dB} drive sweep (\qty{-38}{} to \qty{-1}{dBFS}), transmit gain remains flat up to \qty{+0.34}{dBm} RMS (\qty{\sim 12}{dBm} peak) with zero PA compression; at low drive (\qty{-38}{dBFS}), the PA improves 256-QAM EVM from \qty{2.76}{\percent} to \qty{1.50}{\percent}.
On \qty{100}{MHz} uplink (\cref{fig:conformance-results}(b)), the RFE LNA lowers 256-QAM EVM at \qty{-35}{dBm} input from \qty{5.86}{\percent} to \qty{2.10}{\percent}, extending 3GPP receiver sensitivity by \qty{+13}{dB} for 1024-QAM (\qty{-22}{} to \qty{-35}{dBm}), \qty{+14}{dB} for 256-QAM (\qty{-26}{} to \qty{-40}{dBm}), and \qty{+15}{dB} for QPSK (\qty{-40}{} to \qty{-55}{dBm}, locking down to \qty{-65}{dBm}).
Across conformance sweeps, nominal downlink EVM measures \qtyrange{1.05}{1.45}{\percent} bare and \qtyrange{1.22}{1.50}{\percent} with RFE, while the RFE lowers nominal uplink EVM from \qtyrange{1.86}{3.95}{\percent} bare to \qtyrange{1.63}{3.35}{\percent}, with \qty{0}{\percent} BER at \qty{0}{dB} across UNC16, BFP14, and BFP9 (\cref{app:sec:comformance_results}).

\subsection{Service to a Commercial 5G Phone}
\label{sec:phone-service}

\begin{figure}
  \includegraphics{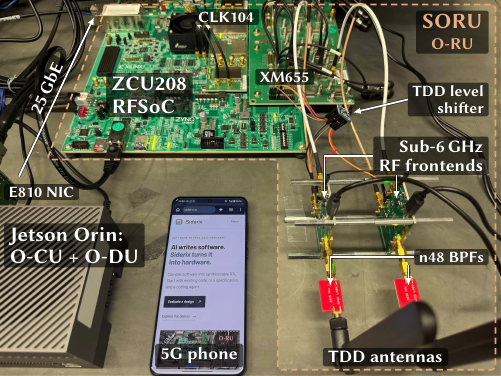}
  \caption{Over-the-air demonstration serving a commercial 5G smartphone.}
  \label{fig:demo}
  \Description{Annotated photograph of the laboratory over-the-air 5G setup. A dashed red outline highlights the SORU O-RU hardware: the AMD ZCU208 RFSoC board with its CLK104 clock card and XM655 RF breakout card, the TDD level shifter breakout board, two custom sub-6 GHz RF frontend PCBs mounted side by side, two red band n48 bandpass filters mounted directly at the antenna ports in front of two TDD blade antennas. Outside the outline are the Jetson AGX Orin running the OCUDU O-CU and O-DU connected via a 25 GbE fronthaul link, and a commercial 5G smartphone displaying the Siderix website over the live cellular link.}
\end{figure}

To validate end-to-end over-the-air operation, we connect a commercial 5G smartphone equipped with a programmable sysmocom test SIM~\cite{device:sysmocom_sim} to the standalone band~n48/n78 cell (\cref{fig:demo}).
The subscriber profile is provisioned in a local Open5GS~\cite{online:open5gs} 5G core running alongside the OCUDU O-CU and O-DU on an NVIDIA Jetson AGX Orin connected to the O-RU over \qty{25}{GbE}.

\textbf{4K video streaming.}
On a \qty{20}{MHz} 2T2R carrier paired with our custom sub-\qty{6}{GHz} RF frontends, the smartphone streamed 4K YouTube video ($3840\times2160$ at \qty{60}{fps}) over the live cellular link.
Across \num{16256} rendered frames, the phone experienced zero dropped frames and zero buffering pauses, sustaining an average downlink throughput of \qty{25.2}{Mb/s}.

\begin{figure}
  \includegraphics{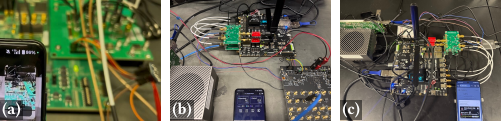}
  \caption{Alternative \name{} demonstration setups: (a)~ZCU216, (b)~RFSoC~4x2 synced with ClockMatrix, and (c)~RFSoC~4x2 synced with GPSDO.}
  \label{fig:demo-alt}
  \Description{Three side-by-side photographs of alternative SORU hardware demonstration setups: (a) AMD ZCU216 serving a commercial 5G smartphone in a live Zoom video call with active 5G signal bars and uplink/downlink traffic arrows, (b) RealDigital RFSoC 4x2 synchronized with an external Renesas ClockMatrix over PMOD1 showing a live Speedtest.net result of 96.1 Mbps download and 83.5 Mbps upload on the connected smartphone, and (c) RealDigital RFSoC 4x2 synchronized with a Leo Bodnar LBE-1421 GPSDO connected to an NVIDIA Jetson AGX Orin O-DU and custom sub-6 GHz RF frontends.}
\end{figure}

\textbf{Multi-board demos.}
Beyond ZCU208 (\cref{fig:demo}), \cref{fig:demo-alt} demonstrates live over-the-air operation on AMD ZCU216 and RealDigital RFSoC~4x2 under ClockMatrix and GPSDO synchronization (\cref{app:sec:multiboard}).
On ZCU216 (\cref{fig:demo-alt}(a)), the phone sustains a two-way Zoom video call with simultaneous uplink and downlink media.
On RFSoC~4x2 synchronized with an external ClockMatrix (\cref{fig:demo-alt}(b)), the phone completes a Speedtest.net run to the internet (\qty{96.1}{Mb/s} down, \qty{83.5}{Mb/s} up, \qty{25}{ms} ping, limited by the host's upstream backhaul); RFSoC~4x2 synchronized with the GPSDO (\cref{fig:demo-alt}(c)) likewise serves live web and video traffic.

\subsection{Network Performance}
\label{sec:net-perf}
We benchmark end-to-end over-the-air 5G SA throughput, latency, and jitter on ZCU208 using TCP and UDP \texttt{iperf3} (four TCP streams; \qty{4}{MB} UDP receive buffer) and ICMP probes from a commercial North American OnePlus~13 smartphone~\cite{device:oneplus13} to the local Open5GS core and external internet (\texttt{8.8.8.8}).
All six runtime modes (\qty{20}{}, \qty{40}{}, and \qty{100}{MHz} $\times$ 1T1R and 2T2R, \qty{30}{kHz} SCS, adaptive MCS up to 256-QAM, band~n48/n78 at \qty[group-digits=none]{3625.14}{MHz}) use the \qty{5}{ms} DDDDDDDSUU (7D1S2U) TDD pattern with a 6D:4G:4U special slot (\qty{5}{ms} scheduling-request period, $k_1 = k_2 = 4$ slots) and operate within nominal O-RAN fronthaul windows ($T_{1a,\max,\text{cp-dl}} = \qty{556}{\us}$, $T_{1a,\max,\text{cp-ul}} = \qty{535}{\us}$, $T_{1a,\max,\text{up}} = \qty{390}{\us}$, $T_{a4,\max} = \qty{500}{\us}$), with the core UPF isolated from real-time O-DU workers on the Orin.
Across every tested mode and propagation regime, ZCU208 sustains \qty{100}{\percent} downlink on-time arrival (zero dropped sections or datapath misses across over \num{19}M DL packets per sweep) with \qtyrange{1.0}{2.7}{ns} PTP RMS lock.

\begin{figure}[t]
  \centering
  \includegraphics{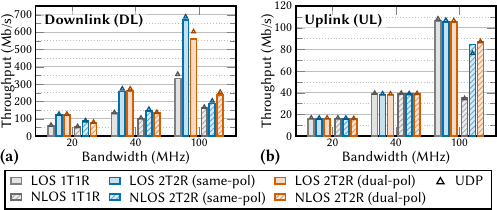}
  \caption{Over-the-air ZCU208 5G SA throughput (TCP bars, UDP triangles) across bandwidths, antenna modes, and LOS/NLOS: (a)~downlink and (b)~uplink.}
  \label{fig:e2e-throughput}
  \Description{Two side-by-side grouped bar plots showing end-to-end 5G SA over-the-air throughput on ZCU208 across 20, 40, and 100 MHz for 1T1R, 2T2R same-polarization, and 2T2R dual-polarization under LOS (solid bars) and NLOS (hatched bars), with hollow triangle markers for UDP throughput and a shared legend underneath. Panel (a) shows downlink scaling linearly to 670.7 Mb/s TCP and 687.3 Mb/s UDP for LOS 2T2R same-pol and 559.4 Mb/s TCP / 602.3 Mb/s UDP for LOS 2T2R dual-pol, while in 100 MHz NLOS 2T2R dual-pol reaches 236.9 Mb/s TCP / 254.2 Mb/s UDP. Panel (b) shows LOS uplink matching the 1-layer UE ceiling (106.2 Mb/s TCP / 108.2 Mb/s UDP at 100 MHz) and 2T2R MRC receive diversity lifting 100 MHz NLOS uplink by 2.5x from 35.2 Mb/s (1T1R) to 84.6 Mb/s (same-pol) and 87.1 Mb/s (dual-pol).}
\end{figure}

\textbf{Throughput and MIMO scaling.}
\Cref{fig:e2e-throughput} compares single-antenna 1T1R against two 2T2R antenna polarization setups, same-polarization (co-polarized) and \ang{90}-rotated dual-polarization (orthogonal), in close-range LOS (\qty{-92}{dBm} RSRP) and farther NLOS (\qty{-110}{dBm} RSRP, \qty{+8}{dB} SINR).
In LOS, downlink throughput (\cref{fig:e2e-throughput}(a)) scales linearly with bandwidth, and both 2T2R setups double 1T1R throughput at \qty{20}{} and \qty{40}{MHz} (\qty{61.6}{} to \qty{123.3}{Mb/s} and \qty{132.2}{} to \qty{258.1}{}--\qty{260.4}{Mb/s} TCP).
At \qty{100}{MHz} LOS, same-pol 2T2R (\qty{+24}{dB} SINR, \qty{99.98}{\percent} Rank-2) sustains $2.01\times$ scaling from \qty{333.1}{} to \qty{670.7}{Mb/s} TCP and \qty{687.3}{Mb/s} peak UDP (\qty{686.0}{Mb/s} with \qty{0}{\percent} loss, \qty{\sim 98}{\percent} of the \qty{\sim 700}{Mb/s} 3GPP net IP ceiling under 7D1S2U).
In the same LOS position, dual-pol 2T2R (\qty{+20}{dB} SINR, \qty{99.98}{\percent} Rank-2) achieves \qty{559.4}{Mb/s} TCP and \qty{602.3}{Mb/s} zero-loss UDP while boosting uplink PUSCH SNR by \qtyrange{+0.4}{+1.2}{dB} (\qty{31.6}{} to \qty{32.8}{dB} at \qty{100}{MHz}).
In multipath NLOS at a fixed handset location, polarization decorrelation reverses the \qty{100}{MHz} ranking: dual-pol 2T2R maintains \qty{91.4}{\percent} Rank-2 and reaches \qty{236.9}{Mb/s} TCP and \qty{254.2}{Mb/s} UDP downlink, outperforming same-pol 2T2R (\qty{188.8}{Mb/s} TCP, \qty{203.5}{Mb/s} UDP) by \qty{+25}{\percent} on downlink and \qty{+14}{\percent} on UDP uplink (\qty{87.3}{} vs.\ \qty{76.4}{Mb/s}).

On uplink (\cref{fig:e2e-throughput}(b)), because the North American OnePlus~13 handset advertises only single-layer PUSCH capability on bands~n48/n78, uplink spatial multiplexing is capped at one stream rather than scaling with 2T2R; consequently, LOS throughput saturates the 3GPP single-layer ceiling (\qty{16.4}{}, \qty{39.1}{}, and \qty{106.2}{Mb/s} TCP; \qty{108.2}{Mb/s} zero-loss UDP at \qty{100}{MHz}, \qty{\sim 99}{\percent} IP efficiency) identically across 1T1R and both 2T2R variants (as well as \qty{20}{} and \qty{40}{MHz} NLOS).
Even so, 2T2R maximum-ratio combining (MRC) receive diversity is essential in \qty{100}{MHz} NLOS, where spreading UE transmit power across 268~PRBs lowers single-antenna PUSCH SNR to \qty{12.1}{dB} (\qty{35.2}{Mb/s} TCP, \qty{34.7}{Mb/s} UDP).
Enabling 2T2R raises PUSCH SNR to \qtyrange{26.1}{26.7}{dB} and lifts uplink throughput by $2.5\times$ to \qty{84.6}{Mb/s} (same-pol) and \qty{87.1}{Mb/s} TCP / \qty{87.3}{Mb/s} zero-loss UDP (dual-pol).

\begin{table}[t]
  \centering
  \caption{Over-the-air ICMP RTT and UDP jitter (ms).}
  \label{tab:e2e-latency}
  \footnotesize
  \setlength{\tabcolsep}{2.4pt}
  \renewcommand{\arraystretch}{1.08}
  \begin{tabular}{@{}lccc@{}}
    \toprule
    \textbf{Mode} & \textbf{Core RTT} & \textbf{Inet.\ RTT} & \textbf{UDP Jitter} \\
                  & (min/avg/p95) & (min/avg/p95) & (DL / UL) \\
    \midrule
    \multicolumn{4}{@{}l}{\textit{Line-of-sight (LOS)}} \\
    \qty{20}{MHz} 1T1R             & 12.6 / 15.2 / 19.6 & --                 & 0.20 / 0.99 \\
    \qty{20}{MHz} 2T2R (same-pol)  & 12.0 / 15.6 / 20.4 & --                 & 0.07 / 1.03 \\
    \qty{40}{MHz} 1T1R             & 12.3 / 15.3 / 18.9 & --                 & 0.08 / 0.81 \\
    \qty{40}{MHz} 2T2R (same-pol)  & 12.7 / 16.2 / 20.4 & --                 & 0.04 / 0.38 \\
    \qty{100}{MHz} 1T1R            & 11.7 / 15.1 / 18.6 & --                 & 0.04 / 0.14 \\
    \qty{100}{MHz} 2T2R (same-pol) & 14.0 / 17.3 / 25.4 & 19.6 / 22.4 / 24.3 & 0.004 / 0.14 \\
    \qty{100}{MHz} 2T2R (dual-pol) & 13.7 / 16.7 / 20.3 & 20.0 / 23.2 / 28.2 & 0.031 / 0.10 \\
    \midrule
    \multicolumn{4}{@{}l}{\textit{Non-line-of-sight (NLOS)}} \\
    \qty{20}{MHz} 1T1R             & 12.4 / 20.3 / 27.9 & --                 & 0.37 / 1.11 \\
    \qty{20}{MHz} 2T2R (dual-pol)  & 12.6 / 18.6 / 27.3 & --                 & 0.18 / 0.91 \\
    \qty{40}{MHz} 1T1R             & 12.6 / 15.4 / 19.8 & --                 & 0.12 / 0.40 \\
    \qty{40}{MHz} 2T2R (dual-pol)  & 12.8 / 17.1 / 28.2 & --                 & 0.09 / 0.61 \\
    \qty{100}{MHz} 1T1R            & 14.5 / 19.0 / 25.2 & --                 & 0.06 / 0.48 \\
    \qty{100}{MHz} 2T2R (same-pol) & \hphantom{0}9.6 / 17.1 / 25.9  & 20.6 / 24.2 / 29.1 & 0.048 / 0.31 \\
    \qty{100}{MHz} 2T2R (dual-pol) & 14.1 / 18.5 / 26.0 & 19.2 / 22.7 / 24.7 & 0.043 / 0.12 \\
    \bottomrule
  \end{tabular}
\end{table}

\textbf{Latency and jitter.}
\Cref{tab:e2e-latency} reports steady-state ICMP RTT and UDP jitter on ZCU208 across bandwidth, antenna, and propagation regimes (with \qty{20}{} and \qty{40}{MHz} dual-pol LOS and same-pol NLOS falling in the same \qtyrange{14.8}{16.9}{ms} mean core RTT range).
Across all tested modes, mean RTT to the local 5G core stays bounded between \qty{14.8}{} and \qty{20.3}{ms} (\qtyrange{9.6}{14.5}{ms} min, \qtyrange{18.6}{29.7}{ms} p95, \qty{0}{\percent} core packet loss), dominated by the \qty{5}{ms} TDD frame and scheduling-request cycle rather than O-RU processing.
At \qty{100}{MHz} 2T2R, internet RTT to \texttt{8.8.8.8} averages \qtyrange{22.4}{24.2}{ms} (\qtyrange{24.3}{29.1}{ms} p95) across all four LOS and NLOS regimes.
End-to-end downlink UDP jitter stays sub-millisecond across all modes, decreasing from \qty{0.20}{ms} (\qty{20}{MHz} 1T1R) to \qty{0.004}{ms} (\qty{0.015}{ms} zero-loss) on \qty{100}{MHz} 2T2R downlink, with \qtyrange{0.10}{0.14}{ms} on LOS uplink.

%% file: sections/discussions.tex
\textbf{Category~B beamforming and optional WG4 features.}
\name{} currently implements O-RAN split~7.2x Category~A (Cat-A), leaving MIMO precoding at the O-DU while supporting Section Types~0, 1, and~3 with UNC16, BFP14, and BFP9 IQ formats.
Extending \name{} to Category~B (Cat-B) would incorporate on-fabric digital beamforming and precoding together with C-plane beam-index and beam-weight Section Extensions.
Other optional O-RAN WG4 capabilities left for future extensions include additional IQ compression methods (such as BFP12, block scaling, $\mu$-law, and modulation compression), mixed numerologies within a carrier, and multi-carrier or multi-RU fronthaul multiplexing.

\textbf{Interoperability with other O-DUs.}
Beyond OCUDU, we plan to validate \name{} over O-RAN split~7.2x with the Duranta (OpenAirInterface) O-DU~\cite{online:duranta_oai_ran} to verify cross-vendor interoperability.

\textbf{Integrated, higher-gain RF frontends.}
Our current sub-\qty{6}{GHz} frontend uses discrete single-chain PCBs paired with external bandpass filters and a separate level shifter for indoor over-the-air trials (\qty{\sim 9}{dB} transmit and \qty{\sim 12}{dB} receive gain).
Future revisions can integrate multi-channel RF chains, on-board bandpass filters, built-in TDD control logic, and higher-gain power amplifiers with digital pre-distortion onto a single compact carrier card for longer-range indoor and outdoor coverage.

\textbf{Additional frequency bands.}
Because the digital baseband is band-agnostic and the frontend PCB is modular, we plan to extend \name{} to additional sub-\qty{6}{GHz} bands as well as mmWave frequencies using appropriate RF frontends.

\textbf{Larger antenna arrays.}
Paired with a matching multi-channel RF frontend, scaling \name{} on AMD ZCU216~\cite{device:zcu216} (\cref{app:sec:artifact}) beyond 2T2R would enable a 16-antenna array using all 16 transmit and 16 receive converter channels.

\textbf{Testbeds for emerging 5G and 6G research.}
As an open, programmable hardware O-RU, \name{} can serve as an experimental testbed for next-generation wireless research, including reconfigurable and passive metasurfaces in 5G and 6G RAN deployments~\cite{zhao2026flowform,chen2026metavenom,salehi2026rethinking}, knowledge-driven semantic communications~\cite{chen2026from}, and physically grounded RF digital twins for integrated sensing and communication~\cite{chen2026physically,chen2026dirichlet}.

%% file: sections/related.tex
\Cref{tab:related-comparison} compares \name{} against widely used commercial split~7.2x radios and open-source academic O-RU prototypes.

\begin{table*}[t]
  \centering
  \caption{Comparison of \name{} with commercial split~7.2x O-RUs and open-source academic radio prototypes.}
  \label{tab:related-comparison}
  \scriptsize
  \setlength{\tabcolsep}{3.5pt}
  \renewcommand{\arraystretch}{1.18}
  \begin{tabularx}{\textwidth}{l >{\raggedright\arraybackslash}p{2.15cm} >{\raggedright\arraybackslash}p{1.35cm} >{\raggedright\arraybackslash}p{1.75cm} >{\raggedright\arraybackslash}p{1.35cm} >{\raggedright\arraybackslash}p{1.9cm} >{\raggedright\arraybackslash}p{1.75cm} c >{\raggedright\arraybackslash}X}
    \toprule
    \textbf{System} & \textbf{Split / Platform} & \textbf{Openness} & \textbf{BW / MIMO} & \textbf{IQ Format} & \textbf{DL Lead ($T_{1a}$/$T_{2a,\min,\text{up}}$)} & \textbf{UL Timing ($T_{a3}$/$T_{a4}$)} & \textbf{M-Pl.} & \textbf{WG4 Conformance} \\
    \midrule
    Benetel RAN550/650~\cite{online:ocudu_benetel} & 7.2x Cat-A (FPGA/SoC) & Closed & \qtyrange{20}{100}{MHz}, 4T4R & BFP9, UNC16 & \qty{294}{\us} ($T_{1a,\min,\text{up}}$) & \qty{200}{\us} ($T_{a4,\max}$) & Yes & Commercial \\
    Foxconn RPQN~\cite{online:ocudu_foxconn} & 7.2x Cat-A (FPGA/SoC) & Closed & \qtyrange{20}{100}{MHz}, 4T4R & BFP9, UNC16 & \qty{80}{\us} ($T_{1a,\min,\text{up}}$) & \qty{500}{\us} ($T_{a4,\max}$) & Yes & Commercial \\
    ProtO-RU~\cite{zhou2026proto} & 7.2 (CPU + USRP) & Open SW & \qty{40}{MHz}, 2T2R & BFP, UNC & \qty{2500}{\us} (5 slots) & Host SW & No & Not reported \\
    Duranta \texttt{nr-oru}~\cite{online:duranta_oai_ran,online:cosmos_oru_b210} & 7.2 (CPU + USRP B210) & Open SW & \qty{20}{MHz}, 1T1R & UNC16 & Host SW & SW map (queue drops) & No & Not reported \\
    \texttt{uhd-rfsoc}~\cite{cheng2026uhdrfsoc} & Split~8 (RFSoC, \qty{100}{GbE}) & Open HW/SW & \qty{100}{MHz} & Raw TD IQ & N/A (Split~8) & N/A (Split~8) & No & N/A \\
    \midrule
    \rowcolor{gray!10}
    \textbf{\name{} (Ours)} & \textbf{7.2x Cat-A (RFSoC, \qty{25}{GbE})} & \textbf{Open HW+SW (Rust$\rightarrow$RTL)} & \textbf{\qty{20}{}/\qty{40}{}/\qty{100}{MHz}, 2T2R\textsuperscript{a}} & \textbf{UNC16, BFP14, BFP9} & \textbf{\qty{100}{\us}} (\qty{73.5}{\us} floor; \qty{2.23}{\us} C-pl.) & \textbf{\qtyrange{112.9}{123.8}{\us}} $T_{a3}$ (0 drops) & \textbf{Yes} & \textbf{All non-FDD PASS (bare + RFE)} \\
    \bottomrule
    \addlinespace[2pt]
    \multicolumn{9}{@{}p{\textwidth}@{}}{\textsuperscript{a}\,Current 2T2R configuration is limited only by our two-chain RF frontend bench setup; the underlying ZCU208 (8T8R) / ZCU216 (16T16R) RFSoC hardware and \siderix{}-compiled radio core are readily extensible to wider antenna arrays.}
  \end{tabularx}
\end{table*}

\textbf{Commercial O-RUs.}
Commercial split~7.2x units are widely used in O-RAN testbeds, but their hardware and firmware remain closed.
OCUDU publishes integration guides for Benetel's indoor RAN550 and outdoor RAN650~\cite{online:ocudu_benetel} and Foxconn's RPQN family~\cite{online:ocudu_foxconn}, documenting firmware-specific fronthaul timing profiles across \qtyrange{20}{100}{MHz} in SISO, $2\times2$, and $4\times4$ MIMO.
Similarly, the eight-node X5G testbed~\cite{villa2025x5g} deploys Foxconn RPQN radios with OpenAirInterface and NVIDIA Aerial, while Samsung, Verizon, and Keysight evaluated Category~B 64T64R C-band beamforming against an O-DU emulator~\cite{online:samsung_verizon_keysight}.
None of these closed units let researchers inspect or modify internal low-PHY pipelines or synchronization logic.

\textbf{Custom O-RU implementations.}
Academic prototypes have explored custom O-RUs using SDRs and RFSoCs.
ProtO-RU~\cite{zhou2026proto} runs split~7.2 fronthaul and low-PHY processing on a host CPU driving a USRP; its \qty{40}{MHz} $2\times2$ prototype budgets five slots (\qty{2.5}{ms}) of downlink lead time at \qty{30}{kHz} subcarrier spacing and lacks remote M-plane configuration.
The Duranta (OpenAirInterface) soft O-RU (\texttt{nr-oru})~\cite{online:duranta_oai_ran} likewise executes OFDM and PRACH on a host; its \qty{20}{MHz} B210 deployment~\cite{online:cosmos_oru_b210} maps SDR timestamps to the O-DU clock in software and drops new uplink work when its host queue fills.
Cheng~\etal{}~\cite{cheng2026uhdrfsoc} use RFSoC fabric to timestamp and buffer IQ for a \qty{100}{MHz} phone trial, but adopt split~8, carrying time-domain samples over a \qty{100}{Gb/s} host link whose load scales with sample rate and antenna count.

In contrast, \name{} terminates split~7.2x Category~A directly on a single RFSoC (\cref{tab:related-comparison}): compared with software SDR O-RUs, \name{} reduces downlink lead time by $25\times$ relative to ProtO-RU (\qty{100}{\us} profile vs.\ \qty{2.5}{ms}), scales $2.5$--$5\times$ wider in bandwidth (\qty{100}{MHz} runtime-selectable) with deterministic \qtyrange{112.9}{123.8}{\us} hardware UL $T_{a3}$ and zero queue drops, avoids streaming uncompressed time-domain IQ to the host (unlike split~8 \texttt{uhd-rfsoc}, which is provisioned over \qty{100}{GbE} in its reference setup) by using frequency-domain BFP9 compression over \qty{25}{GbE}, and matches the microsecond-class timing regime of commercial O-RUs while remaining fully open-source and LitePoint WG4 conformance-tested.

%% file: sections/conclusion.tex
\name{} closes the long-standing hardware gap in open-source 5G O-RAN testbeds by showing that a full standards-compliant split~7.2x Category~A radio unit can be compiled directly from executable Rust onto commodity Gen-3 RFSoC boards without hand-written RTL.
By terminating real-time control-plane, user-plane, and low-PHY pipelines deterministically in programmable logic while delegating NETCONF/YANG management, carrier reconfiguration, and IEEE~1588 PTP/SyncE (or GPSDO) clock disciplining to Linux, a single timing-closed bitstream per board handles runtime-selectable \qty{20}{}, \qty{40}{}, and \qty{100}{MHz} carriers across AMD ZCU208, ZCU216, and RealDigital RFSoC~4x2 in under half of the FPGA's LUTs (with the compiled radio core itself occupying roughly one-third, 33.9\%).
Across conducted LitePoint WG4 testing (bare and with our modular sub-\qty{6}{GHz} RF frontend) and live over-the-air 5G SA operation with OCUDU and a commercial smartphone, \name{} passes all applicable non-FDD M-, UC-, and S-plane conformance checks while sustaining up to \qty{670.7}{Mb/s} TCP (\qty{687.3}{Mb/s} UDP) downlink, \qtyrange{14.8}{20.3}{ms} core RTT, and zero-drop 4K \qty{60}{fps} streaming.
Together with \siderix{}'s hierarchical compilation and verification flow (\url{https://siderix.io}), we hope the complete open-source hardware and software release at \url{https://github.com/siderix/soru} (\cref{app:sec:artifact}) provides a reproducible foundation for open cellular radio research and rapid next-generation wireless prototyping.

%% file: sections/acknowledgment.tex
We appreciate the helpful discussions with Dr.\ Ping Liang.
Claude Code and ChatGPT Codex, and Google Gemini are used in the agentic development flow.
This work was supported in part by NSF under Grant CNS-2346550.

%% file: sections/appendix.tex
\section{Preliminaries on \siderix{}}\label{app:sec:prelim_siderix}

\siderix{}~\cite{online:siderix} is a hardware compiler framework that synthesizes RTL from executable software specifications written in languages such as Rust, C/C++, TypeScript, Go, and Python.
Supporting designs ranging from standalone computational kernels to complete hardware systems, \siderix{} allows developers to specify target hardware along with latency, throughput, and resource constraints, and automatically selects an implementation that satisfies those goals.

For communication systems, developers can attach explicit timing constraints, such as interface deadlines and sample rates, directly to system boundaries; third-party and vendor IP blocks can be registered as characterized compiler operators (with explicit port timing, resource usage, and bit-accurate simulation models) so \siderix{} schedules them jointly with compiled software pipelines and integrates the resulting core with board peripherals.
In \name{}, this capability lets us express packet processing and low-PHY pipelines in Rust and connect the compiled radio core cleanly to the RFSoC's Ethernet, RF data converter, and processor interfaces.

Because the source specification is directly executable, it doubles as a golden reference throughout verification.
Developers can reuse standard software unit tests to check numerical fidelity and invoke automated co-simulation to validate both bit-exact outputs and clock-cycle timing of the generated RTL.

\clearpage
\section{Open-Source Artifact}\label{app:sec:artifact}

To enable reproducible evaluation, end-to-end deployment, and hardware extension, we release the complete deployable \name{} hardware and software stack at \url{https://github.com/siderix/soru}, while the custom sub-\qty{6}{GHz} RF frontend PCB design will be open-sourced at \url{https://github.com/Houdini-SDR}.
The repository distributes the synthesizable 108-module O-RAN split~7.2x Category~A RTL, standalone Vivado Xsim testbenches, relocatable Vivado 2025.2 build and timing-closure scripts, Linux AXI-DMA Ethernet and IEEE~1588v2 PHC kernel driver (GPL-2.0-only), C++20 \texttt{ru\_daemon}, O-RAN NETCONF/YANG M-plane stack (with BSD-3-Clause O-RAN and Simplified BSD IETF YANG models), multi-board ZCU208/ZCU216/RFSoC~4x2 bring-up and synchronization tools, Jetson AGX Orin OCUDU O-DU/O-CU and Open5GS 5G Core overlay and deployment scripts, and a top-level \texttt{AGENTS.md} guide for AI coding agents.
It excludes only the \siderix{} compiler frontend sources, non-open-source O-RAN specification PDFs, and external upstream source trees (OCUDU, CESNET \texttt{netopeer2}/\texttt{sysrepo}~\cite{online:netopeer2}, and Open5GS~\cite{online:open5gs}), for which pinned fetch and build recipes are provided.
Because the repository is actively maintained, the latest online release may have been updated or extended relative to the snapshot documented in this paper.
In addition, the currently released Verilog RTL snapshot does not yet exercise the full suite of \siderix{}'s human-readability RTL optimization passes; additional readability-oriented code-generation features are actively under development and will be incorporated into future online releases of the artifact.

\subsection{Artifact Organization and Workflow}
All supported boards instantiate the identical modular \name{} RTL core (\texttt{rtl/core/}), organized as 108 structurally compacted Verilog modules (\num{163640} lines total, \qty{59.6}{\percent} more compact than flat single-file emission while remaining bit-exact and cycle-exact) wired behind the 44-port top-level \texttt{siderix\_kernel} boundary (\texttt{107\_siderix\_kernel.v}, dependency manifest \texttt{oru\_core.f}).
The core comprises 16 storage and arithmetic primitives, 2 Xilinx \texttt{xfft:9.1} wrappers (forward UL/PRACH and inverse DL 4096-point transforms), 9 named regular regions, 3 function components, 77 U/C-plane, BFP, and telemetry operators, and the top interconnect.
\Cref{tab:app-artifact-map} summarizes the hardware and software directory structure alongside the corresponding paper sections.

\begingroup
\footnotesize
\setlength{\tabcolsep}{4.5pt}
\renewcommand{\arraystretch}{1.06}
\begin{xltabular}{\textwidth}{@{}l>{\raggedright\arraybackslash}Xl@{}}
  \caption{Directory layout of the open-source \name{} hardware and software artifact and corresponding paper sections.}
  \label{tab:app-artifact-map} \\
  \toprule
  \textbf{Directory} & \textbf{Contents and Role} & \textbf{Section} \\
  \midrule
  \endfirsthead
  \multicolumn{3}{@{}l}{\small\emph{\Cref{tab:app-artifact-map} (continued): Open-source artifact directory layout.}} \\
  \toprule
  \textbf{Directory} & \textbf{Contents and Role} & \textbf{Section} \\
  \midrule
  \endhead
  \bottomrule
  \endfoot
  \bottomrule
  \endlastfoot
  \texttt{rtl/core/} & Modular 108-file \name{} O-RU RTL core (\num{163640} lines, manifest \texttt{oru\_core.f}, 44-port \texttt{siderix\_kernel} top). & \cref{sec:lowphy-pipeline}, \cref{sec:fpga-util} \\
  \texttt{rtl/transport/} & Shared O-RAN RX metadata envelope, RFDC sample boundary (\texttt{oru\_boundary}), 3-set TX/RX FIR bank, deterministic TDD switch, timebase, and frequency monitor. & \cref{sec:lowphy-pipeline}, \cref{sec:rf-frontend} \\
  \quad\texttt{eth25g/} & Custom \qty{25}{GbE} MAC/PCS framing, eCPRI/PTP demux, and IEEE~1588v2 hardware PHC with external 1PPS timestamping. & \cref{sec:partitioning}, \cref{sec:synchronization} \\
  \texttt{rtl/boards/} & Top wrappers (\texttt{oru\_wrapper.v}), SyncE dividers/routers, and IRQ extenders across \texttt{common/}, \texttt{zcu208/}, \texttt{zcu216/}, and \texttt{rfsoc4x2/}. & \cref{sec:implementation}, \cref{app:sec:multiboard} \\
  \texttt{constraints/common/} & Shared PHY, MTS, scoped PTP CDC constraints (\texttt{ptp\_clock\_cdc.tcl}), and \qty{20}{}/\qty{40}{}/\qty{100}{MHz} FIR \texttt{.coe} files (\texttt{common/fir/}). & \cref{sec:synchronization}, \cref{sec:implementation} \\
  \texttt{constraints/\{zcu208,zcu216,rfsoc4x2\}/} & Per-board \qty{25}{GbE} GTY, RFDC/MTS, TDD GPIO, PMOD/ClockMatrix, and HDGC constraints. & \cref{app:sec:multiboard} \\
  \texttt{scripts/} & Relocatable Vivado 2025.2 Tcl flows (\texttt{run\_build.sh}, \texttt{build\_bitstream.tcl}, \texttt{package\_ips.tcl}, \texttt{impl\_flow.tcl}, \texttt{timing\_closure.tcl}). & \cref{sec:implementation}, \cref{sec:fpga-util} \\
  \quad\texttt{boards/\{zcu208,zcu216,rfsoc4x2\}/} & Per-board Vivado project and BD scripts (\texttt{create\_project.tcl}, \texttt{create\_bd.tcl}). & \cref{sec:implementation}, \cref{app:sec:multiboard} \\
  \texttt{sim/} & Six self-checking Vivado Xsim testbenches (\texttt{tb\_oru\_core.sv} plus five subsystem testbenches) and runners (\texttt{run\_xsim.sh}, \texttt{run\_xsim.tcl}). & \cref{sec:fpga-util} \\
  \texttt{sw/kernel/} & Linux AXI-DMA Ethernet and IEEE~1588v2 PHC driver (\texttt{siderix\_oru\_net.c}, GPL-2.0-only, Linux 5.15--6.12 / PYNQ~4.0) and \texttt{oran\_record.h} ABI. & \cref{sec:partitioning}, \cref{sec:synchronization} \\
  \texttt{sw/ru/} & Standalone C++20 \texttt{ru\_daemon}, \qty{20}{}/\qty{40}{}/\qty{100}{MHz} JSON carrier/deployment profiles, OCUDU patches, and 17 CTest unit suites. & \cref{sec:partitioning}, \cref{sec:implementation} \\
  \texttt{sw/mplane/} & O-RAN NETCONF/YANG M-plane server (\texttt{ru\_mplane.py}), \texttt{netopeer2}/\texttt{sysrepo} patches and build recipe, 37 BSD-licensed YANG models, and \texttt{fetch\_mplane\_yang.py}. & \cref{sec:partitioning}, \cref{app:sec:comformance_results} \\
  \texttt{sw/deploy/} & Unified ZCU208, ZCU216, and RFSoC~4x2 bring-up, RFDC/MTS, ClockMatrix/GPSDO sync, and TDD switch orchestration (\texttt{run\_first.py}, \texttt{stage\_a.py}). & \cref{sec:implementation}, \cref{app:sec:multiboard} \\
  \texttt{sw/du/} & Jetson AGX Orin OCUDU O-DU/O-CU and Open5GS 5GC bring-up (\texttt{run\_orin.py}, \texttt{oran\_config.py --e2e-out}, pinned OCUDU build, \texttt{ptp4l} server configs). & \cref{sec:implementation}, \cref{sec:phone-service} \\
  \texttt{deploy/\{clocks,profiles,du\}/} & Board LMK04828/LMX2594 register profiles (\texttt{clocks/<board>/}), \qty{20}{}/\qty{40}{}/\qty{100}{MHz} O-DU/O-RU delay profiles (\texttt{profiles/}), and Orin DU configs (\texttt{du/}). & \cref{sec:synchronization}, \cref{app:sec:comformance_results} \\
  \texttt{docs/} & Architecture, simulation, Vivado build/timing-closure, multi-board, and end-to-end Orin/5GC guides (\texttt{e2e-orin-5gc.md}). & \cref{app:sec:artifact} \\
  \texttt{AGENTS.md} & Top-level repository map, 44-port/AXI-Lite/FIFO ABI reference, and build/test guide for AI coding agents. & \cref{sec:implementation}, \cref{app:sec:artifact} \\
\end{xltabular}
\endgroup

\textbf{Standalone Xsim simulation.}
Researchers can verify the released RTL directly in Vivado Xsim 2025.2 without external vector archives or Rust toolchains via \texttt{./sim/run\_xsim.sh} (\texttt{unit}, \texttt{core}, or \texttt{all}, with optional \texttt{--wave} waveform logging and \texttt{core\_fft} deep 4096-point DSP air-time mode).
The suite runs six self-checking SystemVerilog testbenches: \texttt{tb\_oru\_core.sv} (verifying the 108-file core with real Xilinx \texttt{xfft:9.1} IP across power-on URAM zeroing, \qty{100}{MHz} n48 configuration, bit-exact IEEE~1588v2 PTP passthrough, ST0/ST1/ST3 C-plane and BFP9 downlink ingestion, zero-reset \qty{100}{}$\rightarrow$\qty{40}{}$\rightarrow$\qty{20}{MHz} runtime switching, and 22-counter snapshots) plus five subsystem testbenches (\texttt{tb\_oru\_boundary.sv}, \texttt{tb\_mac25.sv}, \texttt{tb\_phc.sv}, \texttt{tb\_timing\_monitor.sv}, and \texttt{tb\_synce\_clock\_route.sv}).

\textbf{Vivado 2025.2 bitstream generation and timing closure.}
Relocatable block-design validation and full bitstream generation run through a single entry point:
\texttt{./scripts/run\_build.sh <board> <out\_dir> <stage> <profile> [ip\_cache]},
where \texttt{<board>} selects \texttt{zcu208}, \texttt{zcu216}, or \texttt{rfsoc4x2}, \texttt{<stage>} selects \texttt{validate}, \texttt{synth}, \texttt{route}, or \texttt{bitstream}, and \texttt{<profile>} selects the \texttt{default}, \texttt{aggressive}, or \texttt{congestion} implementation directive set (with an optional persistent Vivado IP cache).
To close timing at \qty{245.76}{MHz} (radio core) and \qty{390.625}{MHz} (25GbE), the flow preserves core module boundaries during OOC synthesis (\texttt{FLATTEN\_HIERARCHY none}), enforces scoped PTP CDC constraints (\texttt{ptp\_clock\_cdc.tcl}) rather than blanket asynchronous clock groups, applies \texttt{ANY\_CMT\_COLUMN} HDGC clock routing on ZCU208 and ZCU216, and gates bitstream emission on WNS $\ge 0$, WHS $\ge 0$, zero unsafe clock interactions, and zero routing errors; \texttt{scripts/timing\_closure.tcl} also supports standalone iterative post-route closure on existing checkpoints.

\textbf{Host software, Orin O-DU/5GC deployment, and agentic navigation.}
On the RFSoC Linux processing system (Linux 5.15--6.12 / PYNQ~4.0), researchers compile the out-of-tree AXI-DMA/PHC kernel driver (\texttt{sw/kernel/}), the standalone C++20 \texttt{ru\_daemon} with its 17 CTest suites (\texttt{sw/ru/}), and the patched \texttt{netopeer2}/\texttt{sysrepo} M-plane stack via \texttt{sw/mplane/\allowbreak build\_stack.sh}, then orchestrate board clocks, RFDC/MTS alignment, and TDD switching via \texttt{sw/deploy/run\_first.py}.
For end-to-end 5G standalone operation on a companion Jetson AGX Orin, \texttt{sw/du/oran\_config.py --e2e-out} generates matched OCUDU O-DU/O-CU and Open5GS 5GC configuration overlays following \texttt{docs/e2e-orin-5gc.md} and launches the \texttt{ptp4l} server and RAN stack via \texttt{sw/du/run\_orin.py}.
Finally, the top-level \texttt{AGENTS.md} provides a structured repository map, 44-port and AXI-Lite/FIFO ABI reference, and self-checking build and verification entry points so AI coding agents can inspect, simulate, and extend the complete stack directly.

\subsection{Multi-Board Support: ZCU208, ZCU216, and RFSoC 4x2}\label{app:sec:multiboard}
All three supported Gen-3 RFSoC boards share the identical programmable-logic fabric die (\texttt{XCZU48DR} on ZCU208 and RFSoC~4x2, \texttt{XCZU49DR} on ZCU216: \num{425280} LUTs, \num{850560} FFs, \num{1080} BRAMs, 80 URAMs, \num{4272} DSPs, \texttt{-2-e} speed grade) and run the exact same \qty{245.76}{MHz} radio clock, runtime-selectable \qty{20}{}/\qty{40}{}/\qty{100}{MHz} 2T2R baseband grid, O-RAN timing windows ($T_{2a,\min,\text{up}}=\qty{100}{\us}$), and 44-port \texttt{siderix\_kernel} boundary.
All board-specific hardware differences (RFDC converter topology and Nyquist zone, 25GBASE-R GTY lane placement, clock synchronization, and TDD switch GPIOs) are isolated inside \texttt{rtl/boards/}, \texttt{constraints/}, \texttt{scripts/}, and \texttt{deploy/}.
\Cref{tab:app-multiboard} summarizes the per-board hardware mapping and synchronization modes.

\begingroup
\footnotesize
\setlength{\tabcolsep}{4pt}
\renewcommand{\arraystretch}{1.14}
\begin{xltabular}{\textwidth}{@{}l>{\raggedright\arraybackslash}X>{\raggedright\arraybackslash}X>{\raggedright\arraybackslash}X@{}}
  \caption{Multi-board hardware mapping and synchronization modes across AMD ZCU208, AMD ZCU216, and RealDigital RFSoC~4x2 (all sharing the identical 108-module, 44-port \texttt{rtl/core/}).}
  \label{tab:app-multiboard} \\
  \toprule
  \textbf{Attribute} & \textbf{AMD ZCU208} & \textbf{AMD ZCU216} & \textbf{RealDigital RFSoC 4x2} \\
  \midrule
  \endfirsthead
  \multicolumn{4}{@{}l}{\small\emph{\Cref{tab:app-multiboard} (continued): Multi-board hardware mapping and synchronization modes.}} \\
  \toprule
  \textbf{Attribute} & \textbf{AMD ZCU208} & \textbf{AMD ZCU216} & \textbf{RealDigital RFSoC 4x2} \\
  \midrule
  \endhead
  \bottomrule
  \endlastfoot
  \textbf{FPGA Part} & \texttt{xczu48dr-fsvg1517-2-e} & \texttt{xczu49dr-ffvf1760-2-e} & \texttt{xczu48dr-ffvg1517-2-e} \\
  \textbf{RFDC 2T/2R} & Dual-ADC \qty[group-digits=none]{3932.16}{MS/s} ($16\times$ dec/interp, Nyquist Zone~2); XM655 JHC3/JHC7 & Quad-ADC \qty[group-digits=none]{1966.08}{MS/s} ($8\times$ dec, Nyquist Zone~4, 32-bit packed \texttt{\{Q,I\}}); DAC \qty[group-digits=none]{3932.16}{MS/s} Zone~2 & Dual-ADC \qty[group-digits=none]{3932.16}{MS/s} ($16\times$ dec/interp, Nyquist Zone~2); DAC\_A/B, ADC\_A/B \\
  \textbf{25GbE GTY} & SFP0, Quad~128 \texttt{X0Y4} & SFP0, Quad~128 \texttt{X0Y4} & Split-Quad QSFP28 Lane~1 (\texttt{TX1 X0Y4}, \texttt{RX1 X0Y7}) \\
  \textbf{Sync \& Clocking} & Onboard Renesas 8A34001 ClockMatrix + CLK104; G.8275.1 PTP client & Onboard Renesas 8A34001 ClockMatrix + CLK104; G.8275.1 PTP client & Dual single-bitstream modes: (1)~default \textbf{GPSDO PTP server} (Leo Bodnar LBE-1421: \qty{10}{MHz} J14 + 1PPS J7$\rightarrow$\texttt{AJ13}$\rightarrow$\texttt{eth\_phc/pps\_in}); (2)~optional external 8A34001-EVK client via PMOD1 AXI IIC (\texttt{AW13}/\texttt{AR13}, \qty{3.3}{V}) + SyncE \qty[group-digits=none]{24.4140625}{MHz} (\texttt{PMOD1\_2} \texttt{AU13}) \\
  \textbf{TDD Switch GPIO} & XM655 J44 \texttt{DACIO\_00/01} (\qty{1.8}{V}, \qty{12}{mA} HDIO; external push-pull shifter) & Simultaneous XM655 J44 \texttt{DACIO\_00/01} (\qty{1.8}{V}, \qty{12}{mA}) + \qty{3.3}{V} PMOD0 J46 (TI TXS0108E, high-$Z$ load $\ge\qty{50}{\kilo\ohm}$ or push-pull buffer) vertical pairs: \texttt{PMOD0\_0/4} (Ch0), \texttt{PMOD0\_1/5} (Ch1) & \qty{3.3}{V} PMOD0 (NVT2008, \qty{1.15}{\kilo\ohm} pull-ups) vertical complementary pairs: \texttt{PMOD0\_0/4} (\texttt{AF16}/\texttt{AF15}, Ch0), \texttt{PMOD0\_1/5} (\texttt{AG17}/\texttt{AF17}, Ch1) \\
\end{xltabular}
\endgroup

\textbf{Multi-board summary.}
Because RealDigital RFSoC~4x2 omits an onboard ClockMatrix, its single bitstream supports both a default \emph{GPSDO-locked PTP server} mode (Leo Bodnar LBE-1421~\cite{device:lbe-1421}) and an optional \emph{external ClockMatrix client} mode (Renesas 8A34001-EVK) (\cref{fig:sync-modes,fig:demo-alt}).
On AMD ZCU216, the bitstream is pin-for-pin compatible with ZCU208's XM655 cabling (ZCU208 occupies the even channels on J55/J49, while ZCU216's extra odd channels route separately) and adds mirrored PMOD0 TDD outputs.
\Cref{app:sec:wiring} details the physical cabling and jumper settings for deploying all three demo bitstreams.

\section{Demo Bitstream Hardware Wiring}\label{app:sec:wiring}

All three demo bitstreams connect to the same two band~n48 RF chains (bandpass filters, custom sub-\qty{6}{GHz} RFE PCBs of \cref{sec:rf-frontend}, and antennas) and a \qty{25}{GbE} optical link (25GBASE-R, FEC off) to the Jetson AGX Orin O-DU.
Band~n48 bandpass filters can be placed inline on each transmit and receive path, or, when using the TDD RF frontend with transmit power kept within the filter's rated power limit, a single filter per chain can be placed directly at the RFE antenna port.
Below we summarize the physical cabling needed to bring up each board.

\subsection{AMD ZCU208 and ZCU216}
ZCU208 and ZCU216 share identical CLK104, XM655, and optical cabling; only the optional PMOD0 TDD header is specific to ZCU216:
\begin{itemize}
  \item \textbf{Reference clocks:} Mount CLK104 and XM655, and connect CLK104 J20/J21 (\qty{491.52}{MHz}) to XM655 J99/J100 with matched SMA coax; the FPGA routes the onboard ClockMatrix 8A34001 \qty{10}{MHz} output (Q3) internally to CLK104.
  \item \textbf{RF paths (2T2R, band~n48):} Connect XM655 JHC3 (\texttt{DAC230\_T2} Ch0/Ch2) to the Ch0/Ch1 RFE transmit inputs and JHC7 (\texttt{ADC226\_T2} Ch0/Ch2) to the Ch0/Ch1 RFE receive outputs, with band~n48 bandpass filters inline on TX/RX or on each RFE antenna port (within the filter's power limit). On ZCU216, receive-path band~n48 filtering is mandatory because its \texttt{XCZU49DR} ADC samples band~n48 in Nyquist Zone~4.
  \item \textbf{Fronthaul and sync:} Connect SFP0 to the Orin E810 NIC. Both boards lock their onboard ClockMatrix 8A34001~\cite{device:8a34001} as a G.8275.1 PTP client over this link.
  \item \textbf{TDD switch control:} Connect XM655 J44 pins~1 and~3 (\texttt{DACIO\_00/01}, \qty{1.8}{V}) plus GND through an active push-pull level shifter (e.g., SN74AXC2T45) to the Ch0/Ch1 RFE select inputs (\qtyrange{2.5}{5}{V}); J43 (ADCIO) is unused.
  \emph{ZCU216 only:} the bitstream also mirrors complementary TDD pairs onto onboard \qty{3.3}{V} PMOD0 (J46: \texttt{PMOD0\_0/4} for Ch0, \texttt{PMOD0\_1/5} for Ch1), but because J46 routes through a TI TXS0108E translator whose \qty{10}{\kilo\ohm} pull-ups droop below \qty{2.5}{V} against the RFE's fail-safe pull-down, an external push-pull logic buffer is still needed when driving the RFE from PMOD0.
\end{itemize}

\subsection{RealDigital RFSoC 4x2}
RFSoC~4x2 exposes SMA RF ports and \qty{3.3}{V} PMOD headers directly on the carrier board:
\begin{itemize}
  \item \textbf{RF paths (2T2R, band~n48):} Connect DAC\_A/DAC\_B (DACA/DACB) to the Ch0/Ch1 RFE transmit inputs and ADC\_A/ADC\_B (ADCA/ADCB) to the Ch0/Ch1 RFE receive outputs, with band~n48 bandpass filters inline on TX/RX or on each RFE antenna port (within the filter's power limit).
  \item \textbf{Fronthaul:} Connect QSFP28 Lane~1 (via a \qty{100}{GbE}-to-$4\times\qty{25}{GbE}$ breakout cable) to the Orin E810 NIC.
  \item \textbf{TDD switch control:} Wire PMOD0 (\qty{3.3}{V} via NVT2008 with \qty{1.15}{\kilo\ohm} pull-ups) directly to the Ch0/Ch1 RFE select pins using vertical complementary pairs \texttt{PMOD0\_0/4} (Ch0) and \texttt{PMOD0\_1/5} (Ch1) plus GND; no external shifter is required.
  \item \textbf{Sync mode 1 (default GPSDO PTP server):} Connect a Leo Bodnar LBE-1421~\cite{device:lbe-1421} \qty{10}{MHz} output to SMA J14 (\texttt{CLK\_IN}) and 1PPS output to SMA J7 (\texttt{PPS\_IN}). \name{} disciplines the onboard LMK04828/LMX2594 and serves PTP over \qty{25}{GbE} to the Orin.
  \item \textbf{Sync mode 2 (external 8A34001-EVK~\cite{device:8a34001_evk} PTP client):} Requires three jumper wires, one \qty{50}{\ohm} SMA coax, and \qty{5}{V} DC bench power on J2 (leave EVK USB J17 unplugged), as listed in \cref{tab:app-cm-wiring}. PMOD1 Pin~3 (\texttt{AU13}, recovered clock) is unused in PTP DCO mode, and software drives \texttt{Q3\_P} in \qty{3.3}{V} LVCMOS mode so the AC-coupled J14 input locks cleanly.
\end{itemize}

\begingroup
\footnotesize
\setlength{\tabcolsep}{4.5pt}
\renewcommand{\arraystretch}{1.1}
\begin{xltabular}{\textwidth}{@{}lll>{\raggedright\arraybackslash}X@{}}
  \caption{Verified physical wiring and jumper settings for RealDigital RFSoC~4x2 (PMOD1/PMODB) with an external Renesas ClockMatrix 8A34001-EVK (144-BGA, PTP client mode).}
  \label{tab:app-cm-wiring} \\
  \toprule
  \textbf{Signal / Setting} & \textbf{RFSoC 4x2} & \textbf{8A34001-EVK} & \textbf{Notes} \\
  \midrule
  \endfirsthead
  \multicolumn{4}{@{}l}{\small\emph{\Cref{tab:app-cm-wiring} (continued): RFSoC~4x2 and 8A34001-EVK wiring.}} \\
  \toprule
  \textbf{Signal / Setting} & \textbf{RFSoC 4x2} & \textbf{8A34001-EVK} & \textbf{Notes} \\
  \midrule
  \endhead
  \bottomrule
  \endfoot
  \bottomrule
  \endlastfoot
  I\textsuperscript{2}C Clock (\texttt{SCL}) & PMOD1 Pin~1 (\texttt{AW13}) & JP12 Pin~1 (left) & Remove JP12 shunt; bypasses EVK U403 (TXB0104) translator. \\
  I\textsuperscript{2}C Data (\texttt{SDA}) & PMOD1 Pin~2 (\texttt{AR13}) & JP13 Pin~1 (left) & Remove JP13 shunt; bypasses EVK U403 (TXB0104) translator. \\
  Common Ground & PMOD1 Pin~5 or~11 & J4 Pin~2 (GND) & Shared reference with J2 black GND jack. \\
  \qty{10}{MHz} Clock & J14 (\texttt{CLK\_IN} SMA) & J37 (\texttt{Q3\_P} SMA) & \qty{50}{\ohm} coax; software sets \texttt{Q3\_P} to \qty{3.3}{V} LVCMOS (\texttt{Q3\_N} Hi-Z). \\
  Power \& LDO Rails & -- & J2 (\qty{5}{V} DC), JP2/JP4 & Power via J2 only (unplug USB J17); set JP2 and JP4 to Pos.~1 (\qty{3.3}{V}). \\
  I\textsuperscript{2}C Bootstrap & -- & U406 \texttt{GPIO8}/\texttt{GPIO9}, SW1 & Set DIP Center/Right (\texttt{GPIO9} LED \textbf{off} = I\textsuperscript{2}C at \texttt{0x5b}); tap SW1 reset. \\
\end{xltabular}
\endgroup

\section{Conformance Test Results}\label{app:sec:comformance_results}

This appendix records the full O-RAN.WG4.CONF.0-R004-v11.00 (October 2024) non-FDD conformance campaign and RF front-end characterization for the timing-closed single-bitstream 2T2R PL C-plane \name{} image on the AMD ZCU208 (\texttt{xczu48dr-fsvg1517-2-e}, Linux~6.12 / PYNQ~4.0), supporting runtime-selectable \qty{20}{}, \qty{40}{}, and \qty{100}{MHz} carriers at \qty{30}{kHz} subcarrier spacing (51, 106, and 273 PRBs; nominal center \qty[group-digits=none]{3625.14}{MHz}, off-center \qty{3564}{}, \qty{3600}{}, and \qty{3645}{MHz}).
All measurements were collected against a LitePoint IQFR1-RU (v1.11.0) over \qty{25}{GbE} (25GBASE-R, FEC off, VLAN~5, MTU~1500, ITU-T G.8275.1 LLS-C1) using the deployed O-RU delay profile ($T_{2a,\min,\text{up}}=\qty{100}{\us}$, $T_{2a,\max,\text{up}}=\qty{390}{\us}$, $T_{2a,\min,\text{cp,dl}}=\qty{266}{\us}$, $T_{2a,\max,\text{cp,dl}}=\qty{556}{\us}$, $T_{2a,\min,\text{cp,ul}}=\qty{252}{\us}$, $T_{2a,\max,\text{cp,ul}}=\qty{522}{\us}$, $T_{a3,\min}=\qty{50}{\us}$, $T_{a3,\max}=\qty{450}{\us}$).

\textbf{Testbed scope (direct conducted RFDC vs.\ custom sub-\qty{6}{GHz} RFE).}
Tables~\ref{tab:app-uc-rf}--\ref{tab:app-ul-sens} report side-by-side results on the identical \name{} bitstream in two configurations: (1)~\textbf{Bare} (direct coaxial RFDC connections through XM655 baluns and band~n48 bandpass filters, with no external PA, LNA, or T/R switch), and (2)~\textbf{RFE} (single-port TDD operation on LitePoint RF1A/RF1B through our custom dual-chain sub-\qty{6}{GHz} RF frontend PCB of \cref{sec:rf-frontend}, integrating the PA, LNA, and SPDT T/R switch with a hard \qty{-25}{dBm} VSG software interlock protecting the LNA).
Across both campaigns, the ZCU208 ran with zero DMA errors across over \num{394}M RX and \num{62}M TX packets, zero GUI-versus-SCPI report mismatches, and zero status-bar errors across every audited capture (\num{245}/\num{245} bare and \num{328}/\num{328} with RFE).

\subsection{Complete 39-ID Non-FDD Conformance Matrix}
\Cref{tab:app-conformance} lists all 39 non-FDD O-RAN.WG4.CONF.0-R004-v11.00 test IDs evaluated across \qty{20}{}, \qty{40}{}, and \qty{100}{MHz} in both Bare and RFE configurations, recording each test outcome (\texttt{PASS}, tester-limited \texttt{PASS\textsuperscript{*}} confirmed with controlled evidence, or tester-unsupported \texttt{SKIPPED}) together with cross-references to the quantitative performance tables.

\begingroup
\footnotesize
\setlength{\tabcolsep}{4pt}
\renewcommand{\arraystretch}{1.12}
\begin{xltabular}{\textwidth}{@{}llXcccl@{}}
  \caption{Complete O-RAN.WG4.CONF.0-R004-v11.00 non-FDD conformance matrix across runtime-selectable \qty{20}{}, \qty{40}{}, and \qty{100}{MHz} on the ZCU208 bitstream (identical pass outcomes in both Bare RFDC + Filters and Custom Sub-\qty{6}{GHz} RFE setups).}
  \label{tab:app-conformance} \\
  \toprule
  \textbf{Plane} & \textbf{Test ID} & \textbf{O-RAN WG4 Test Case Title} & \textbf{20\,MHz} & \textbf{40\,MHz} & \textbf{100\,MHz} & \textbf{Details} \\
  \midrule
  \endfirsthead
  \multicolumn{7}{@{}l}{\small\emph{\Cref{tab:app-conformance} (continued): Complete O-RAN.WG4.CONF.0-R004-v11.00 non-FDD conformance matrix.}} \\
  \toprule
  \textbf{Plane} & \textbf{Test ID} & \textbf{O-RAN WG4 Test Case Title} & \textbf{20\,MHz} & \textbf{40\,MHz} & \textbf{100\,MHz} & \textbf{Details} \\
  \midrule
  \endhead
  \midrule
  \multicolumn{7}{r@{}}{\footnotesize\emph{Continued on next page}} \\
  \endfoot
  \bottomrule
  \endlastfoot
  \multicolumn{7}{@{}l}{\textbf{M-Plane (28 Test IDs)}} \\
  M & \texttt{3.1.1.1} & Transport and Handshake in IPv4/SSH Environment (positive case) & PASS & PASS & PASS & Protocol \\
  M & \texttt{3.1.1.2} & Transport and Handshake in IPv4/SSH Environment (negative case) & PASS & PASS & PASS & Protocol \\
  M & \texttt{3.1.2.1} & Subscription to Notifications (RFC~5277) & PASS & PASS & PASS & Protocol \\
  M & \texttt{3.1.3.1} & M-Plane Connection Supervision (positive case; 30-cycle watchdog) & PASS & PASS & PASS & Protocol \\
  M & \texttt{3.1.3.2} & M-Plane Connection Supervision (negative case; guard-timer disconnect) & PASS & PASS & PASS & Protocol \\
  M & \texttt{3.1.4.1} & Retrieval without Filter Applied (full \texttt{<get>}) & PASS & PASS & PASS & Protocol \\
  M & \texttt{3.1.4.2} & Retrieval with Filter Applied (subtree-filtered \texttt{<get>}) & PASS & PASS & PASS & Protocol \\
  M & \texttt{3.1.5.1S} & O-RU Alarm Notification Generation with S-Plane (sync-loss alarm~17) & PASS & PASS & PASS & Protocol \\
  M & \texttt{3.1.5.1NS} & O-RU Alarm Notification Generation without S-Plane (datapath alarm~1000) & PASS & PASS & PASS & Protocol \\
  M & \texttt{3.1.5.2} & Retrieval of Active Alarm List & PASS & PASS & PASS & Protocol \\
  M & \texttt{3.1.6.1} & O-RU Software Update and Install (positive case; host-key-verified SFTP, SHA-256) & PASS & PASS & PASS & Protocol \\
  M & \texttt{3.1.6.2} & O-RU Software Update (negative case) & PASS & PASS & PASS & Protocol \\
  M & \texttt{3.1.7.1} & Software Activation without Reset (atomic A/B \texttt{SLOT0}/\texttt{SLOT1}) & PASS & PASS & PASS & Protocol \\
  M & \texttt{3.1.7.2} & Supplemental Reset after Software Activation (zero-reboot \texttt{<reset>}) & PASS & PASS & PASS & Protocol \\
  M & \texttt{3.1.8.1} & Sudo on Hybrid M-Plane Architecture (positive case) & PASS & PASS & PASS & Protocol \\
  M & \texttt{3.1.8.2} & Access Control: Sudo (negative case) & PASS & PASS & PASS & Protocol \\
  M & \texttt{3.1.8.3} & Access Control: NMS (negative case) & PASS & PASS & PASS & Protocol \\
  M & \texttt{3.1.8.4} & Access Control: FM-PM (negative case) & PASS & PASS & PASS & Protocol \\
  M & \texttt{3.1.8.5} & Access Control: SWM (negative case) & PASS & PASS & PASS & Protocol \\
  M & \texttt{3.1.8.6} & Sudo on Hierarchical M-Plane Architecture (positive case) & PASS & PASS & PASS & Protocol \\
  M & \texttt{3.1.8.7} & Access Control: SMO (negative case) & PASS & PASS & PASS & Protocol \\
  M & \texttt{3.1.8.8} & Access Control: Hybrid-ODU (negative case) & PASS & PASS & PASS & Protocol \\
  M & \texttt{3.1.8.9} & Access Control: Carrier (\texttt{SHARED-ORU-MULTI-OPERATOR}, negative case) & PASS & PASS & PASS & Protocol \\
  M & \texttt{3.1.8.10} & Access Control: Change Own Password (\texttt{<change-password>}) & PASS & PASS & PASS & Protocol \\
  M & \texttt{3.1.10.1} & O-RU Configurability Test (positive case; dynamic eAxC/endpoint edit) & PASS & PASS & PASS & Protocol \\
  M & \texttt{3.1.10.2} & O-RU Configurability Test (negative case; invalid config rejection) & PASS & PASS & PASS & Protocol \\
  M & \texttt{3.1.12.1} & O-RU Log Management: Troubleshooting Test (host-key-verified SFTP upload) & PASS & PASS & PASS & Protocol \\
  M & \texttt{3.1.12.2} & O-RU Log Management: Trace Test (host-key-verified SFTP upload) & PASS & PASS & PASS & Protocol \\
  \midrule
  \multicolumn{7}{@{}l}{\textbf{UC-Plane (9 Test IDs)}} \\
  UC & \texttt{3.2.5.1.1} & Scenario Class Base 3GPP DL/UL (nominal \& off-center) & PASS & PASS & PASS & \cref{tab:app-uc-rf,tab:app-latency-ta3} \\
  UC & \texttt{3.2.5.1.2} & Scenario Class Extended 3GPP DL/UL: Resource Allocation & PASS & PASS & PASS & \cref{tab:app-uc-rf} \\
  UC & \texttt{3.2.5.1.3} & Scenario Class Extended Using RB Parameter (\texttt{rb=1}) 3GPP DL/UL & PASS & PASS & PASS & \cref{tab:app-uc-rf} \\
  UC & \texttt{3.2.5.3.3} & Scenario Class Compression Static Format BFP (UNC16/BFP14/BFP9) & SKIPPED\textsuperscript{\dag} & PASS & PASS & \cref{tab:app-compression} \\
  UC & \texttt{3.2.5.4.1} & Scenario Class DLM Test~\#1: Downlink Positive Testing & PASS & PASS & PASS\textsuperscript{*1} & \cref{tab:app-uc-rf,tab:app-latency-dl} \\
  UC & \texttt{3.2.5.4.2} & Scenario Class DLM Test~\#2: Uplink Positive Testing & PASS\textsuperscript{*2} & PASS & PASS & \cref{tab:app-uc-rf,tab:app-latency-ta3} \\
  UC & \texttt{3.2.5.4.3} & Scenario Class DLM Test~\#3: Downlink Negative Testing & PASS & PASS & PASS & PM counters \\
  UC & \texttt{3.2.5.4.4} & Scenario Class DLM Test~\#4: Uplink Negative Testing & PASS & PASS & PASS & PM counters \\
  UC & \texttt{3.2.5.8.1} & Scenario Class ST3 Test~\#1: NR PRACH (low \& high band edges) & PASS & PASS & PASS & \cref{tab:app-uc-rf,tab:app-latency-ta3} \\
  \midrule
  \multicolumn{7}{@{}l}{\textbf{S-Plane (2 Test IDs)}} \\
  S & \texttt{3.3.2} & Functional Test Using ITU-T G.8275.1 Profile (LLS-C1/C2/C3) & PASS & PASS & PASS & \cref{tab:app-splane} \\
  S & \texttt{3.3.3} & Performance Test Using ITU-T G.8275.1 Profile (LLS-C1 dynamic wander) & PASS & PASS\textsuperscript{*3} & PASS & \cref{tab:app-splane} \\
\end{xltabular}
\endgroup

\noindent\textbf{Notes on tester-limited \texttt{PASS\textsuperscript{*}}, \texttt{SKIPPED}, and TDD PRACH entries (LitePoint IQFR1-RU v1.11.0):}
\begin{itemize}
  \item[\textsuperscript{*1}] \textbf{\qty{100}{MHz} \texttt{3.2.5.4.1}:} Native \textit{DL Early-Early} passes (\qty{1.15}{\percent}/\qty{1.08}{\percent} bare; \qty{1.28}{\percent}/\qty{1.19}{\percent} RFE), while wire captures confirm LitePoint aligns fragment~1 to $-T_{2a,\min,\text{up}}$ and paces the remaining 273-RB fragments across \qty{31.5}{\us} (arriving late at \qty{68.5}{\us} when the knob is \qty{100}{\us}). Setting the tester knob to \qty{132}{\us} delivers the final fragment at \qty{100.5}{\us} (honoring $T_{2a,\min,\text{up}}=\qty{100}{\us}$ for every fragment) and passes both chains cleanly (\qtyrange{1.07}{1.17}{\percent} bare; \qtyrange{1.13}{1.26}{\percent} RFE). Sweeping the knob tighter confirms clean passes down to \qty{105}{\us} (\qty{73.5}{\us} true last-fragment arrival, \qtyrange{1.08}{1.23}{\percent} bare; \qty{110}{\us} \qtyrange{1.10}{1.22}{\percent} RFE), hitting the hardware preparation floor (\qty{68}{\us} DSP plus \qtyrange{2.5}{3}{\us} MAC/wire) only at \qty{70.5}{\us} (\qty{102}{\us} knob).
  \item[\textsuperscript{*2}] \textbf{\qty{20}{MHz} \texttt{3.2.5.4.2}:} A tester-side (LitePoint IQFR1-RU) internal VSG playback-lead artifact rather than an O-RU timing or RF limitation: at the tester's default \qtyrange{140}{142}{\us} lead, the instrument drops RF stimulus energy (median $\text{RMS}=1.61$ bare, $1.78$ RFE). Shifting only the tester's VSG playback lead to \qty{190}{\us} with the O-RU unchanged restores clean uplink demodulation (\qty{2.02}{\percent} EVM, correlation $0.9998$, $\text{RMS}=147.21$ bare; \qty{1.41}{\percent} EVM, correlation $0.9999$, $\text{RMS}=611.64$ RFE).
  \item[\textsuperscript{*3}] \textbf{\qty{40}{MHz} \texttt{3.3.3}:} LitePoint IQFR1-RU v1.11.0 deterministically aborts pre-RF in \qtyrange{6.2}{6.7}{ms} (\texttt{failed scpi exec / MFC had errors}) before transmitting any packet; \qty{100}{MHz} \texttt{3.3.3} passes full 42-minute LLS-C1 sweeps in both bare and RFE configurations.
  \item[\textsuperscript{\dag}] \textbf{\qty{20}{MHz} \texttt{3.2.5.3.3}:} Rejected pre-RF by LitePoint (\emph{``Frequency BW must be equal to 40MHz or 100MHz''}). Supplemental \qty{20}{MHz} codec testing via \texttt{3.2.5.1.1} passes on both chains across UNC16 and BFP9 in both bare and RFE setups (\Cref{tab:app-compression}).
  \item[\textsuperscript{\ddag}] \textbf{RFE PRACH (\texttt{3.2.5.8.1}):} LitePoint transmits PRACH across all subframes ($\text{sf}=0\text{--}8$) without obeying 7D1S2U TDD. On the single-port TDD RFE, the hardware switch cleanly blocks RX during DL slots (\qty{>24}{dB} measured isolation). Deactivating \texttt{tx-array} to \texttt{INACTIVE} via standard O-RAN M-plane \texttt{<edit-config>} places the switch in RX-only mode for \texttt{3.2.5.8.1} (achieving \qty{100}{\percent} first-try detection across all 8 runs with lower EVM than bare), then immediately restores \texttt{ACTIVE} for normal TDD operation.
\end{itemize}

\subsection{UC-Plane RF, Delay-Management, and PRACH Performance}
\Cref{tab:app-uc-rf} compares UC-plane measurements on the ZCU208 bitstream between \textbf{Bare} (direct conducted RFDC + filters) and \textbf{RFE} (custom sub-\qty{6}{GHz} PA/LNA/switch, shaded rows) across all three bandwidths and both RF chains (3GPP NR FR1 EVM limits: \qty{17.5}{\percent} QPSK, \qty{3.5}{\percent} 256-QAM; static BFP14 compression unless noted).
Hardware-timestamped uplink/PRACH wire arrival latencies ($T_{a3}$) and downlink $T_{2a,\min,\text{up}}$ floor sweeps are tabulated separately in \cref{app:sec:latency}.

\begingroup
\footnotesize
\setlength{\tabcolsep}{3.5pt}
\renewcommand{\arraystretch}{1.10}
\begin{xltabular}{\textwidth}{lll>{\raggedright\arraybackslash}X>{\raggedright\arraybackslash}X>{\raggedright\arraybackslash}X}
  \caption{UC-plane RF, delay-management, and PRACH ST3 measurements (Ch0 / Ch1) on the ZCU208 bitstream: Direct Conducted RFDC + Filters (\textbf{Bare}) vs.\ Custom Sub-\qty{6}{GHz} RF Frontend (\textbf{RFE}, shaded).}
  \label{tab:app-uc-rf} \\
  \toprule
  \textbf{Test ID \& Scenario} & \textbf{Metric} & \textbf{Cfg} & \textbf{20\,MHz (Ch0/1)} & \textbf{40\,MHz (Ch0/1)} & \textbf{100\,MHz (Ch0/1)} \\
  \midrule
  \endfirsthead
  \multicolumn{6}{@{}l}{\small\emph{\Cref{tab:app-uc-rf} (continued): UC-plane RF, delay-management, and PRACH ST3 measurements (Bare vs.\ RFE).}} \\
  \toprule
  \textbf{Test ID \& Scenario} & \textbf{Metric} & \textbf{Cfg} & \textbf{20\,MHz (Ch0/1)} & \textbf{40\,MHz (Ch0/1)} & \textbf{100\,MHz (Ch0/1)} \\
  \midrule
  \endhead
  \midrule
  \multicolumn{6}{r@{}}{\footnotesize\emph{Continued on next page}} \\
  \endfoot
  \bottomrule
  \endlastfoot
  \texttt{3.2.5.1.1} Base Nominal (\qty[group-digits=none]{3625.14}{MHz}) & DL EVM (\%) & Bare & 1.45 / 1.33 & 1.43 / 1.38 & 1.05 / 1.18 \\*
  \rowcolor{gray!10} & & RFE & 1.43 / 1.49 & 1.46 / 1.50 & 1.22 / 1.30 \\
  \texttt{3.2.5.1.1} Base Nominal (\qty[group-digits=none]{3625.14}{MHz}) & UL EVM (\%) & Bare & 1.95 / 1.86 & 2.66 / 2.55 & 3.95 / 3.83 \\*
  \rowcolor{gray!10} & & RFE & 1.76 / 1.63 & 2.21 / 2.13 & 3.35 / 3.08 \\
  \texttt{3.2.5.1.1} Off-Center (3564/3600/3645\,MHz) & DL EVM (\%) & Bare & 1.29 / 1.41 & 1.36 / 1.38 & 1.16 / 1.21 \\*
  \rowcolor{gray!10} & & RFE & 1.53 / 1.47 & 1.59 / 1.54 & 1.28 / 1.25 \\
  \texttt{3.2.5.1.1} Off-Center (3564/3600/3645\,MHz) & UL EVM (\%) & Bare & 1.98 / 1.88 & 2.51 / 2.41 & 4.09 / 3.92 \\*
  \rowcolor{gray!10} & & RFE & 1.68 / 1.64 & 2.13 / 1.96 & 3.46 / 3.09 \\
  \texttt{3.2.5.1.2} Extended Allocation & DL EVM (\%) & Bare & 1.44 / 1.35 & 1.43 / 1.36 & 1.15 / 1.10 \\*
  \rowcolor{gray!10} & & RFE & 1.43 / 1.52 & 1.45 / 1.58 & 1.09 / 1.32 \\
  \texttt{3.2.5.1.2} Extended Allocation & UL EVM (\%) & Bare & 1.88 / 1.82 & 2.48 / 2.39 & 3.64 / 3.55 \\*
  \rowcolor{gray!10} & & RFE & 1.75 / 1.57 & 2.14 / 2.02 & 3.14 / 2.83 \\
  \texttt{3.2.5.1.3} Interleaved (\texttt{rb=1}) & DL EVM (\%) & Bare & 1.33 / 1.43 & 1.28 / 1.37 & 0.99 / 1.06 \\*
  \rowcolor{gray!10} & & RFE & 1.38 / 1.50 & 1.39 / 1.43 & 1.16 / 1.16 \\
  \texttt{3.2.5.1.3} Interleaved (\texttt{rb=1}) & UL EVM (\%) & Bare & 1.94 / 1.91 & 2.44 / 2.35 & 3.69 / 3.57 \\*
  \rowcolor{gray!10} & & RFE & 1.73 / 1.54 & 2.10 / 2.00 & 3.11 / 2.91 \\
  \midrule
  \texttt{3.2.5.4.1} DL Pos.\ DLM & EE/EL/LE (\%) & Bare & Ch0: 1.41/1.42/1.38 \newline Ch1: 1.46/1.33/1.37 & Ch0: 1.36/1.40/1.42 \newline Ch1: 1.39/1.49/1.39 & Ch0\textsuperscript{*1}: 1.17/1.12/1.07 \newline Ch1\textsuperscript{*1}: 1.17/1.16/1.09 \\*
  \rowcolor{gray!10} & & RFE & Ch0: 1.42/1.61/1.47 \newline Ch1: 1.45/1.62/1.53 & Ch0: 1.42/1.56/1.51 \newline Ch1: 1.53/1.55/1.61 & Ch0\textsuperscript{*1}: 1.20/1.19/1.13 \newline Ch1\textsuperscript{*1}: 1.24/1.26/1.26 \\
  \texttt{3.2.5.4.2} UL Pos.\ DLM & Early/Late (\%) & Bare & Lead \qty{190}{\us}\textsuperscript{*2}: 2.02 \newline ($\text{corr}=0.9998$) & Ch0: 2.65 / 2.60 \newline Ch1: 2.56 / 2.54 & Ch0: 3.96 / 3.92 \newline Ch1: 3.81 / 3.82 \\*
  \rowcolor{gray!10} & & RFE & Lead \qty{190}{\us}\textsuperscript{*2}: 1.41 \newline ($\text{corr}=0.9999$) & Ch0: 2.24 / 2.20 \newline Ch1: 2.11 / 2.04 & Ch0: 3.30 / 3.18 \newline Ch1: 3.04 / 2.94 \\
  \texttt{3.2.5.4.3} DL Neg.\ DLM & PM counters & Bare & Ch0 / Ch1: PASS & Ch0 / Ch1: PASS & Ch0 / Ch1: PASS \\*
  \rowcolor{gray!10} & & RFE & Ch0 / Ch1: PASS & Ch0 / Ch1: PASS & Ch0 / Ch1: PASS \\
  \texttt{3.2.5.4.4} UL Neg.\ DLM & PM counters & Bare & Ch0 / Ch1: PASS & Ch0 / Ch1: PASS & Ch0 / Ch1: PASS \\*
  \rowcolor{gray!10} & & RFE & Ch0 / Ch1: PASS & Ch0 / Ch1: PASS & Ch0 / Ch1: PASS \\
  \midrule
  \texttt{3.2.5.8.1} PRACH (Low PRB~0) & EVM [range]\%, Det. & Bare & Ch0: 3.20 [2.73--3.53], 100\% \newline Ch1: 3.04 [2.63--3.37], 100\% & Ch0: 4.56 [4.24--4.92], 100\% \newline Ch1: 4.35 [3.93--4.82], 100\% & Ch0: 7.09 [6.35--7.72], 100\% \newline Ch1: 6.99 [5.96--10.01], 100\% \\*
  \rowcolor{gray!10} & & RFE\textsuperscript{\ddag} & Ch0: 2.37 [2.22--2.66], 100\% \newline Ch1: 2.36 [2.11--2.74], 100\% & Ch0: 3.53 [3.38--3.79], 100\% \newline Ch1: 3.20 [2.85--3.47], 100\% & Ch0: 5.60 [5.26--6.24], 100\% \newline Ch1: 5.24 [4.90--5.75], 100\% \\
  \texttt{3.2.5.8.1} PRACH (High PRB~39/94/261) & EVM [range]\%, Det. & Bare & Ch0: 9.91 [8.86--11.00], 100\% \newline Ch1: 2.99 [2.65--3.13], 100\% & Ch0: 4.44 [4.19--4.77], 100\% \newline Ch1: 4.31 [4.13--4.50], 100\% & Ch0: 6.81 [6.12--9.15], 100\% \newline Ch1: 6.71 [6.01--7.00], 100\% \\*
  \rowcolor{gray!10} & & RFE\textsuperscript{\ddag} & Ch0: 2.56 [2.43--2.71], 100\% \newline Ch1: 2.96 [2.24--8.54], 100\% & Ch0: 3.67 [3.42--3.88], 100\% \newline Ch1: 3.54 [3.20--3.85], 100\% & Ch0: 6.42 [5.70--7.21], 100\% \newline Ch1: 6.02 [5.77--6.24], 100\% \\
\end{xltabular}
\endgroup

\subsection{Hardware-Timestamped Fronthaul Latency ($T_{a3}$ and $T_{2a,\min,\text{up}}$ Floor)}\label{app:sec:latency}
To quantify deterministic on-wire fronthaul timing independent of host software, we capture hardware-timestamped Ethernet packets (LPHeader PCAP timestamps on the LitePoint \qty{25}{GbE} port) across all three bandwidths and both RF chains.
\Cref{tab:app-latency-ta3} reports uplink and PRACH wire arrival latencies ($T_{a3}$) relative to the deployed \qtyrange{50}{450}{\us} O-RU window, leaving \qtyrange{324.50}{335.50}{\us} of headroom across all 12 measured cases.
\Cref{tab:app-latency-dl} details the downlink $T_{2a,\min,\text{up}}$ wire-level pacing sweep on Ch0 across both Bare and RFE setups, separating tester-side Ethernet fragment pacing lag from \name{}'s true physical preparation floor (\qty{73.50}{\us} clean pass, hitting the \qty{68}{\us} DSP plus \qtyrange{2.5}{3}{\us} MAC/wire limit only at \qty{70.50}{\us}).

\begingroup
\footnotesize
\setlength{\tabcolsep}{5pt}
\renewcommand{\arraystretch}{1.12}
\begin{xltabular}{\textwidth}{@{}l>{\raggedright\arraybackslash}Xcrrrr@{}}
  \caption{Hardware-timestamped uplink and PRACH $T_{a3}$ wire arrival latency (LPHeader PCAP timestamps on \qty{25}{GbE}, deployed O-RU window \qtyrange{50}{450}{\us}) across all 12 bandwidth, channel, and chain combinations on ZCU208.}
  \label{tab:app-latency-ta3} \\
  \toprule
  \textbf{BW} & \textbf{Channel / Test Case} & \textbf{Chain} & \textbf{Mean (\si{\us})} & \textbf{Min (\si{\us})} & \textbf{Max (\si{\us})} & \textbf{Headroom to \qty{450}{\us} (\si{\us})} \\
  \midrule
  \endfirsthead
  \multicolumn{7}{@{}l}{\small\emph{\Cref{tab:app-latency-ta3} (continued): Hardware-timestamped uplink and PRACH $T_{a3}$ wire arrival latency.}} \\
  \toprule
  \textbf{BW} & \textbf{Channel / Test Case} & \textbf{Chain} & \textbf{Mean (\si{\us})} & \textbf{Min (\si{\us})} & \textbf{Max (\si{\us})} & \textbf{Headroom to \qty{450}{\us} (\si{\us})} \\
  \midrule
  \endhead
  \midrule
  \multicolumn{7}{r@{}}{\footnotesize\emph{Continued on next page}} \\
  \endfoot
  \bottomrule
  \endlastfoot
  20\,MHz  & UL Nominal (\texttt{3.2.5.1.1}) & Ch0 & 112.91 & 104.25 & 114.50 & 335.50 \\
  20\,MHz  & UL Nominal (\texttt{3.2.5.1.1}) & Ch1 & 112.91 & 104.00 & 114.50 & 335.50 \\
  20\,MHz  & PRACH ST3 (\texttt{3.2.5.8.1})  & Ch0 & 111.84 &  98.75 & 119.50 & 330.50 \\
  20\,MHz  & PRACH ST3 (\texttt{3.2.5.8.1})  & Ch1 & 111.83 &  98.50 & 119.25 & 330.75 \\
  \midrule
  40\,MHz  & UL Nominal (\texttt{3.2.5.1.1}) & Ch0 & 115.59 & 106.75 & 117.25 & 332.75 \\
  40\,MHz  & UL Nominal (\texttt{3.2.5.1.1}) & Ch1 & 115.61 & 106.75 & 117.00 & 333.00 \\
  40\,MHz  & PRACH ST3 (\texttt{3.2.5.8.1})  & Ch0 & 111.85 &  98.50 & 119.25 & 330.75 \\
  40\,MHz  & PRACH ST3 (\texttt{3.2.5.8.1})  & Ch1 & 111.84 &  98.50 & 119.25 & 330.75 \\
  \midrule
  100\,MHz & UL Nominal (\texttt{3.2.5.1.1}) & Ch0 & 123.84 & 117.50 & 125.50 & 324.50 \\
  100\,MHz & UL Nominal (\texttt{3.2.5.1.1}) & Ch1 & 123.82 & 117.75 & 125.25 & 324.75 \\
  100\,MHz & PRACH ST3 (\texttt{3.2.5.8.1})  & Ch0 & 111.84 &  98.75 & 119.50 & 330.50 \\
  100\,MHz & PRACH ST3 (\texttt{3.2.5.8.1})  & Ch1 & 111.83 &  98.50 & 119.25 & 330.75 \\
\end{xltabular}
\endgroup

\begingroup
\footnotesize
\setlength{\tabcolsep}{4pt}
\renewcommand{\arraystretch}{1.12}
\begin{xltabular}{\textwidth}{@{}lrrr>{\raggedright\arraybackslash}X>{\columncolor{gray!10}[\tabcolsep][0pt]\raggedright\arraybackslash}X@{}}
  \caption{Downlink $T_{2a,\min,\text{up}}$ wire-level pacing and physical hardware floor sweep (\texttt{3.2.5.4.1}, Ch0) on ZCU208: Bare RFDC + Filters vs.\ Custom Sub-\qty{6}{GHz} RFE (shaded).}
  \label{tab:app-latency-dl} \\
  \toprule
  \textbf{BW} & \textbf{Tester Knob (\si{\us})} & \textbf{Pacing Lag (\si{\us})} & \textbf{Last-Frag Lead (\si{\us})} & \textbf{Bare Verdict \& EVM (EE/EL/LE)} & \textbf{RFE Verdict \& EVM (EE/EL/LE)} \\
  \midrule
  \endfirsthead
  \multicolumn{6}{@{}l}{\small\emph{\Cref{tab:app-latency-dl} (continued): Downlink $T_{2a,\min,\text{up}}$ wire-level pacing and hardware floor sweep.}} \\
  \toprule
  \textbf{BW} & \textbf{Tester Knob (\si{\us})} & \textbf{Pacing Lag (\si{\us})} & \textbf{Last-Frag Lead (\si{\us})} & \textbf{Bare Verdict \& EVM (EE/EL/LE)} & \textbf{RFE Verdict \& EVM (EE/EL/LE)} \\
  \midrule
  \endhead
  \midrule
  \multicolumn{6}{r@{}}{\footnotesize\emph{Continued on next page}} \\
  \endfoot
  \bottomrule
  \addlinespace[2pt]
  \multicolumn{6}{@{}p{\textwidth}@{}}{\scriptsize\textsuperscript{a}Strictly honors $T_{2a,\min,\text{up}}=\qty{100}{\us}$ for every Ethernet fragment.\quad \textsuperscript{b}Physical \qty{100}{MHz} pass floor (\qty{26.5}{\us} tighter than advertised \qty{100}{\us}); hits \qty{68}{\us} DSP + \qtyrange{2.5}{3}{\us} MAC/wire limit at \qty{70.50}{\us}.\quad \textsuperscript{c}Digital floor steps (\qty{105}{}/\qty{102}{\us}) share the identical PL datapath and were swept once on bare hardware.} \\
  \endlastfoot
  20\,MHz  & 100 & 18.25 &  81.75 & PASS (1.41 / 1.42 / 1.38\%) & PASS (1.42 / 1.61 / 1.47\%) \\
  40\,MHz  & 100 & 24.25 &  75.75 & PASS (1.36 / 1.40 / 1.42\%) & PASS (1.42 / 1.56 / 1.51\%) \\
  \midrule
  100\,MHz & 132 & 31.50 & 100.50\textsuperscript{a} & PASS (1.21 / 1.15 / 1.11\%) & PASS (1.15 / 1.14 / 1.27\%) \\
  100\,MHz & 125 & 31.50 &  93.50 & PASS (1.17 / 1.22 / 1.09\%) & PASS (1.17 / 1.10 / 1.14\%) \\
  100\,MHz & 118 & 31.50 &  86.50 & PASS (1.19 / 1.05 / 1.19\%) & PASS (1.24 / 1.15 / 1.18\%) \\
  100\,MHz & 110 & 31.50 &  78.50 & PASS (1.25 / 1.12 / 1.17\%) & PASS (1.10 / 1.18 / 1.22\%) \\
  100\,MHz & 105 & 31.50 & \textbf{73.50}\textsuperscript{b} & PASS (1.23 / 1.15 / 1.08\%) & --\textsuperscript{c} \\
  100\,MHz & 102 & 31.50 &  70.50\textsuperscript{b} & FAIL (1.03 / 25.15\%) & --\textsuperscript{c} \\
  100\,MHz & 100 & 31.50 &  68.50 & FAIL (1.13 / 26.16\%) & FAIL (1.28 / 24.84\%) \\
\end{xltabular}
\endgroup

\subsection{IQ Compression Sweep (\texttt{3.2.5.3.3}) and Supplemental \qty{20}{MHz} Verification}
\Cref{tab:app-compression} reports the three-level (\qty{0}{}/\qty{-10}{}/\qty{-20}{dB}) 256-QAM dynamic-range sweep across UNC16, BFP14, and BFP9 at \qty{40}{} and \qty{100}{MHz} for both Bare (VSA reference \qty{-5}{dBm}, VSG \qty{-20}{dBm}) and RFE (shaded rows; VSA reference \qty{+5}{dBm}, VSG \qty{-30}{dBm} Ch0 / \qty{-33}{dBm} Ch1), together with supplemental \qty{20}{MHz} UNC16 and BFP9 verification via \texttt{3.2.5.1.1}.

\begingroup
\footnotesize
\setlength{\tabcolsep}{3pt}
\renewcommand{\arraystretch}{1.10}
\begin{xltabular}{\textwidth}{llll>{\raggedright\arraybackslash}X>{\raggedright\arraybackslash}X>{\raggedright\arraybackslash}X>{\raggedright\arraybackslash}X}
  \caption{Static BFP IQ compression sweep (\texttt{3.2.5.3.3}, \qty{0}{}/\qty{-10}{}/\qty{-20}{dB} 256-QAM) and supplemental \qty{20}{MHz} UNC16/BFP9 results on the ZCU208 bitstream (Bare vs.\ RFE, shaded).}
  \label{tab:app-compression} \\
  \toprule
  \textbf{BW} & \textbf{Ch} & \textbf{Fmt} & \textbf{Cfg} & \textbf{DL Pow (dBm)} & \textbf{DL EVM / BER (\%)} & \textbf{UL Pow (dBm)} & \textbf{UL EVM / BER (\%)} \\
  \midrule
  \endfirsthead
  \multicolumn{8}{@{}l}{\small\emph{\Cref{tab:app-compression} (continued): Static BFP IQ compression sweep and supplemental \qty{20}{MHz} results (Bare vs.\ RFE).}} \\
  \toprule
  \textbf{BW} & \textbf{Ch} & \textbf{Fmt} & \textbf{Cfg} & \textbf{DL Pow (dBm)} & \textbf{DL EVM / BER (\%)} & \textbf{UL Pow (dBm)} & \textbf{UL EVM / BER (\%)} \\
  \midrule
  \endhead
  \midrule
  \multicolumn{8}{r@{}}{\footnotesize\emph{Continued on next page}} \\
  \endfoot
  \bottomrule
  \endlastfoot
  40\,MHz & Ch0 & UNC16 & Bare & $-24.0/{-}34.1/{-}44.2$ & 1.00/1.49/3.69;\; 0/0/0.20 & $-35.9/{-}45.9/{-}56.1$ & 1.21/2.33/5.83;\; 0/0.01/3.35 \\*
  \rowcolor{gray!10} & & & RFE  & $-14.6/{-}24.5/{-}34.6$ & 1.02/1.53/3.78;\; 0/0/0.22 & $-33.4/{-}43.5/{-}53.6$ & 1.71/2.37/5.06;\; 0/0.01/1.37 \\
  40\,MHz & Ch0 & BFP14 & Bare & $-24.0/{-}34.1/{-}44.2$ & 1.11/1.57/3.70;\; 0/0/0.13 & $-35.9/{-}45.9/{-}56.0$ & 1.21/2.35/5.80;\; 0/0/2.89 \\*
  \rowcolor{gray!10} & & & RFE  & $-14.6/{-}24.5/{-}34.6$ & 1.11/1.59/3.79;\; 0/0/0.20 & $-33.4/{-}43.4/{-}53.5$ & 1.21/2.02/5.04;\; 0/0/1.30 \\
  40\,MHz & Ch0 & BFP9  & Bare & $-24.0/{-}34.1/{-}44.2$ & 1.19/1.58/3.69;\; 0/0/0.12 & $-35.9/{-}45.9/{-}56.1$ & 1.84/2.64/5.87;\; 0/0.01/3.12 \\*
  \rowcolor{gray!10} & & & RFE  & $-14.6/{-}24.5/{-}34.6$ & 1.20/1.61/3.80;\; 0/0/0.18 & $-33.4/{-}43.4/{-}53.5$ & 1.39/1.99/4.98;\; 0/0/1.14 \\
  40\,MHz & Ch1 & UNC16 & Bare & $-23.8/{-}33.8/{-}43.9$ & 0.97/1.44/3.56;\; 0/0/0.13 & $-36.2/{-}46.2/{-}56.2$ & 1.54/2.40/5.71;\; 0/0/2.84 \\*
  \rowcolor{gray!10} & & & RFE  & $-14.6/{-}24.6/{-}34.6$ & 1.18/1.65/3.83;\; 0/0/0.24 & $-36.3/{-}46.3/{-}56.5$ & 1.30/2.53/5.75;\; 0/0/3.21 \\
  40\,MHz & Ch1 & BFP14 & Bare & $-23.8/{-}33.8/{-}43.9$ & 0.94/1.45/3.58;\; 0/0/0.15 & $-36.2/{-}46.2/{-}56.2$ & 1.63/2.52/5.70;\; 0/0/2.66 \\*
  \rowcolor{gray!10} & & & RFE  & $-14.6/{-}24.6/{-}34.6$ & 1.15/1.62/3.89;\; 0/0/0.20 & $-36.3/{-}46.3/{-}56.5$ & 1.23/2.42/5.87;\; 0/0/3.21 \\
  40\,MHz & Ch1 & BFP9  & Bare & $-23.8/{-}33.8/{-}43.9$ & 1.19/1.55/3.62;\; 0/0/0.08 & $-36.2/{-}46.2/{-}56.2$ & 1.77/2.59/5.82;\; 0/0/2.92 \\*
  \rowcolor{gray!10} & & & RFE  & $-14.6/{-}24.6/{-}34.6$ & 1.27/1.74/3.89;\; 0/0/0.24 & $-36.2/{-}46.3/{-}56.4$ & 1.51/2.54/5.83;\; 0/0.01/3.37 \\
  \midrule
  100\,MHz & Ch0 & UNC16 & Bare & $-24.0/{-}34.1/{-}44.5$ & 1.02/1.43/3.85;\; 0/0/0.22 & $-39.8/{-}49.8/{-}60.0$ & 1.41/3.50/6.51;\; 0/0.09/7.77 \\*
  \rowcolor{gray!10} & & & RFE  & $-14.6/{-}24.6/{-}35.0$ & 1.00/1.46/4.07;\; 0/0/0.36 & $-37.1/{-}47.1/{-}57.2$ & 1.72/3.08/6.22;\; 0/0.06/4.76 \\
  100\,MHz & Ch0 & BFP14 & Bare & $-24.0/{-}34.1/{-}44.5$ & 1.00/1.44/3.86;\; 0/0/0.26 & $-39.8/{-}49.8/{-}59.9$ & 1.85/3.66/6.51;\; 0/0.09/7.39 \\*
  \rowcolor{gray!10} & & & RFE  & $-14.6/{-}24.6/{-}35.0$ & 1.00/1.46/4.01;\; 0/0/0.31 & $-37.1/{-}47.1/{-}57.2$ & 1.70/2.97/6.21;\; 0/0.01/4.79 \\
  100\,MHz & Ch0 & BFP9  & Bare & $-24.0/{-}34.1/{-}44.5$ & 1.18/1.52/3.90;\; 0/0/0.22 & $-39.8/{-}49.8/{-}59.9$ & 1.88/3.52/6.54;\; 0/0.09/7.43 \\*
  \rowcolor{gray!10} & & & RFE  & $-14.5/{-}24.6/{-}35.0$ & 1.27/1.63/4.05;\; 0/0/0.33 & $-37.1/{-}47.1/{-}57.2$ & 1.94/2.96/6.19;\; 0/0.04/4.67 \\
  100\,MHz & Ch1 & UNC16 & Bare & $-23.8/{-}33.8/{-}44.3$ & 0.93/1.36/3.74;\; 0/0/0.17 & $-40.1/{-}50.1/{-}60.2$ & 1.84/3.42/6.43;\; 0/0.09/7.01 \\*
  \rowcolor{gray!10} & & & RFE  & $-14.7/{-}24.6/{-}34.9$ & 1.11/1.59/4.05;\; 0/0/0.39 & $-40.1/{-}50.1/{-}60.2$ & 1.46/3.50/6.61;\; 0/0.09/7.96 \\
  100\,MHz & Ch1 & BFP14 & Bare & $-23.8/{-}33.8/{-}44.3$ & 0.94/1.38/3.75;\; 0/0/0.18 & $-40.0/{-}50.1/{-}60.2$ & 1.49/3.42/6.51;\; 0/0.10/7.32 \\*
  \rowcolor{gray!10} & & & RFE  & $-14.7/{-}24.6/{-}34.9$ & 1.14/1.58/4.03;\; 0/0/0.32 & $-40.1/{-}50.1/{-}60.2$ & 1.79/3.66/6.47;\; 0/0.16/7.69 \\
  100\,MHz & Ch1 & BFP9  & Bare & $-23.8/{-}33.8/{-}44.3$ & 1.24/1.57/3.83;\; 0/0/0.19 & $-40.0/{-}50.1/{-}60.1$ & 1.54/3.32/6.36;\; 0/0.06/6.90 \\*
  \rowcolor{gray!10} & & & RFE  & $-14.7/{-}24.6/{-}34.9$ & 1.15/1.55/4.00;\; 0/0/0.31 & $-40.1/{-}50.1/{-}60.3$ & 1.62/3.59/6.60;\; 0/0.16/7.82 \\
  \midrule
  \multicolumn{8}{@{}l}{\textbf{Supplemental \qty{20}{MHz} Codec Verification via \texttt{3.2.5.1.1} (LitePoint skips \texttt{3.2.5.3.3} at \qty{20}{MHz})}} \\*
  20\,MHz & Ch0/1 & UNC16 & Bare & Nominal & DL: 1.36 / 1.32\% (PASS) & Nominal & UL: 1.96 / 1.87\% (PASS) \\*
  \rowcolor{gray!10} & & & RFE  & Nominal & DL: 1.40 / 1.53\% (PASS) & Nominal & UL: 1.73 / 1.64\% (PASS) \\
  20\,MHz & Ch0/1 & BFP9  & Bare & Nominal & DL: 1.36 / 1.39\% (PASS) & Nominal & UL: 1.99 / 1.92\% (PASS) \\*
  \rowcolor{gray!10} & & & RFE  & Nominal & DL: 1.47 / 1.53\% (PASS) & Nominal & UL: 1.83 / 1.82\% (PASS) \\
\end{xltabular}
\endgroup

\subsection{S-Plane Synchronization Conformance and Performance (\texttt{3.3.2} \& \texttt{3.3.3})}
\Cref{tab:app-splane} details the ITU-T G.8275.1 functional state-machine and LLS-C1 dynamic wander sweeps across both Bare and RFE setups.

\begingroup
\footnotesize
\setlength{\tabcolsep}{4.5pt}
\renewcommand{\arraystretch}{1.14}
\begin{xltabular}{\textwidth}{@{}lll>{\raggedright\arraybackslash}X>{\columncolor{gray!10}[\tabcolsep][0pt]\raggedright\arraybackslash}X@{}}
  \caption{S-plane ITU-T G.8275.1 functional (\texttt{3.3.2}) and LLS-C1 dynamic wander (\texttt{3.3.3}) results on the ZCU208 bitstream (Bare vs.\ RFE, shaded).}
  \label{tab:app-splane} \\
  \toprule
  \textbf{Test ID} & \textbf{BW} & \textbf{Verdict} & \textbf{Bare (Direct Conducted RFDC + Filters)} & \textbf{With Custom Sub-\qty{6}{GHz} RFE} \\
  \midrule
  \endfirsthead
  \multicolumn{5}{@{}l}{\small\emph{\Cref{tab:app-splane} (continued): S-plane ITU-T G.8275.1 functional and performance results (Bare vs.\ RFE).}} \\
  \toprule
  \textbf{Test ID} & \textbf{BW} & \textbf{Verdict} & \textbf{Bare (Direct Conducted RFDC + Filters)} & \textbf{With Custom Sub-\qty{6}{GHz} RFE} \\
  \midrule
  \endhead
  \midrule
  \multicolumn{5}{r@{}}{\footnotesize\emph{Continued on next page}} \\
  \endfoot
  \bottomrule
  \endlastfoot
  \texttt{3.3.2} & 20\,MHz & PASS & Hardware-guarded \qty{30}{s} holdover; clean \texttt{LOCKED} $\rightarrow$ \texttt{HOLDOVER} $\rightarrow$ \texttt{FREERUN} $\rightarrow$ \texttt{LOCKED} and clock-class ($6 \rightarrow 7 \rightarrow 248/255 \rightarrow 6$) transitions & PASS; identical \qty{30}{s} holdover and clock-class state-machine transitions \\
  \texttt{3.3.2} & 40\,MHz & PASS & Clean lock, holdover, freerun, and recovery transitions & PASS; clean lock, holdover, freerun, and recovery transitions \\
  \texttt{3.3.2} & 100\,MHz & PASS & Clean lock, holdover, freerun, and recovery transitions & PASS; clean lock, holdover, freerun, and recovery transitions \\
  \midrule
  \texttt{3.3.3} & 20\,MHz & PASS & Full 650-capture sweep (\qty{2363.6}{s}, freq.\ err.\ \qty{+0.922}{Hz} / \qty{+0.25}{ppb}, timing offset \qty{3.686}{\us}) on identical S-plane clock path & Identical S-plane ClockMatrix/PHC loop verified at \qty{100}{MHz} below \\
  \texttt{3.3.3} & 40\,MHz & PASS\textsuperscript{*3} & LitePoint pre-RF SCPI abort in \qtyrange{6.2}{6.7}{ms}; no packets sent & LitePoint pre-RF SCPI abort in \qtyrange{6.2}{6.7}{ms}; no packets sent \\
  \texttt{3.3.3} & 100\,MHz & PASS & Full 650-capture LLS-C1 sweep across $\pm 0.003362$, $\pm 0.010$, $\pm 0.100$\,Hz; initial freq.\ err.\ \qty{+0.848}{Hz} (\qty{+0.23}{ppb}), timing offset \qty{3.652}{\us} & PASS; full 650-capture sweep (\qty{2489.9}{s} across $\pm 0.003362$, $\pm 0.010$, $\pm 0.100$\,Hz), initial freq.\ err.\ \qty{+0.468}{Hz} (\qty{+0.13}{ppb}), timing offset \qty{3.612}{\us} \\
\end{xltabular}
\endgroup

\subsection{RF Front-End Characterization: Direct RFDC vs.\ Custom Sub-\qty{6}{GHz} RFE}\label{app:sec:rffe-char}
\Cref{tab:app-rffe-char,tab:app-ul-sens} summarize our dedicated RF analyzer characterization comparing Bare XM655 against the custom dual-chain TDD RF frontend PCB across modulation orders up to 1024-QAM, multi-bandwidth carriers, a \qty{37}{dB} downlink linearity sweep (\qty{-38}{} to \qty{-1}{dBFS}), and uplink LNA sensitivity sweeps (\qty{-18}{} to \qty{-55}{dBm}).
Measured end-to-end frontend gains are approximately \qty{9}{dB} on transmit and \qty{12}{dB} on receive across both chains and all three bandwidths, inclusive of SMA connector and SPDT T/R switch insertion losses.
Across the \qty{37}{dB} downlink sweep, transmit gain stays completely flat up to \qty{+0.34}{dBm} RMS (\qty{\sim 12}{dBm} peak) with zero PA compression (the \qty{-5}{} to \qty{-1}{dBFS} knee matches bare digital DAC clipping identically), while lifting low-drive (\qty{-38}{dBFS}) output above the analyzer noise floor cuts EVM from \qty{2.76}{\percent} to \qty{1.50}{\percent}.
On \qty{100}{MHz} uplink (\cref{tab:app-ul-sens}), the RFE LNA improves 3GPP sensitivity by \qty{+13}{dB} (1024-QAM), \qty{+14}{dB} (256-QAM), and \qty{+15}{dB} (QPSK).

\begingroup
\footnotesize
\setlength{\tabcolsep}{4pt}
\renewcommand{\arraystretch}{1.12}
\begin{xltabular}{\textwidth}{@{}>{\raggedright\arraybackslash}Xr>{\columncolor{gray!10}}rr>{\columncolor{gray!10}}r>{\columncolor{gray!10}[\tabcolsep][0pt]}r@{}}
  \caption{RF front-end downlink modulation, \qty{37}{dB} linearity, and multi-bandwidth characterization on the ZCU208 bitstream: Bare RFDC + Filters vs.\ Custom Sub-\qty{6}{GHz} RFE (shaded; end-to-end gains \qty{\sim 9}{dB} TX / \qty{\sim 12}{dB} RX, inclusive of SMA connector and SPDT T/R switch insertion losses).}
  \label{tab:app-rffe-char} \\
  \toprule
  \textbf{Experiment / Operating Point} & \textbf{Bare Pow (dBm)} & \textbf{RFE Pow (dBm)} & \textbf{Bare EVM (\%)} & \textbf{RFE EVM (\%)} & \textbf{RFE ACLR L1/U1 (dBc)} \\
  \midrule
  \endfirsthead
  \multicolumn{6}{@{}l}{\small\emph{\Cref{tab:app-rffe-char} (continued): RF front-end characterization (Bare vs.\ RFE).}} \\
  \toprule
  \textbf{Experiment / Operating Point} & \textbf{Bare Pow (dBm)} & \textbf{RFE Pow (dBm)} & \textbf{Bare EVM (\%)} & \textbf{RFE EVM (\%)} & \textbf{RFE ACLR L1/U1 (dBc)} \\
  \midrule
  \endhead
  \midrule
  \multicolumn{6}{r@{}}{\footnotesize\emph{Continued on next page}} \\
  \endfoot
  \bottomrule
  \addlinespace[2pt]
  \multicolumn{6}{@{}l}{\scriptsize\textsuperscript{a}Digital UL power at \qty{-18}{dBm} antenna input (Bare).\quad \textsuperscript{b}Digital UL power at \qty{-31}{dBm} antenna input (RFE).} \\
  \endlastfoot
  \multicolumn{6}{@{}l}{\textbf{Downlink \qty{100}{MHz} Modulation Sweep (\qty{-12.2}{dBFS} Nominal Drive, \qty[group-digits=none]{3625.14}{MHz}; TX Gain \qty{\sim 9}{dB})}} \\
  Ch0 QPSK       & $-19.38$ & $-9.88$ & 0.96 & 1.04 & $-44.2$ / $-47.6$ \\
  Ch0 16-QAM     & $-19.37$ & $-9.87$ & 0.95 & 1.02 & $-47.2$ / $-48.2$ \\
  Ch0 64-QAM     & $-19.37$ & $-9.88$ & 0.97 & 1.03 & $-44.6$ / $-46.9$ \\
  Ch0 256-QAM    & $-19.35$ & $-9.85$ & 1.02 & 1.02 & $-43.8$ / $-46.4$ \\
  Ch0 1024-QAM   & $-19.36$ & $-9.87$ & 1.00 & 1.13 & $-45.8$ / $-47.0$ \\
  Ch1 256-QAM    & $-19.15$ & $-9.91$ & 1.03 & 1.04 & $-43.8$ / $-46.2$ \\
  Ch1 1024-QAM   & $-19.17$ & $-9.94$ & 1.00 & 1.07 & $-45.8$ / $-46.9$ \\
  \midrule
  \multicolumn{6}{@{}l}{\textbf{Downlink \qty{100}{MHz} \qty{37}{dB} Linearity Sweep Highlights (Ch0 256-QAM, \qty{-38}{} to \qty{-1}{dBFS}; Flat Gain, Zero PA Compression)}} \\
  Low drive (\qty{-38}{dBFS})       & $-45.05$ & $-35.56$ & 2.76 & 1.50 & $-43.2$ / $-45.4$ \\
  Backoff (\qty{-26}{dBFS})         & $-33.08$ & $-23.64$ & 1.14 & 1.04 & $-43.8$ / $-46.3$ \\
  Nominal (\qty{-12.2}{dBFS})       & $-19.34$ & $-9.86$  & 0.99 & 1.03 & $-43.8$ / $-46.4$ \\
  Peak linear (\qty{-6}{dBFS})      & $-13.16$ & $-3.68$  & 1.78 & 1.80 & $-42.8$ / $-45.1$ \\
  Digital DAC knee (\qty{-3}{dBFS}) & $-10.49$ & $-1.01$  & 5.97 & 5.96 & $-35.4$ / $-36.7$ \\
  Digital DAC clip (\qty{-1}{dBFS}) & $-9.14$  & $+0.34$  & 6.40 & 6.40 & $-30.7$ / $-32.0$ \\
  \midrule
  \multicolumn{6}{@{}l}{\textbf{Multi-Bandwidth \qty{40}{MHz} \& \qty{20}{MHz} (Ch0; TX Gain \qty{\sim 9}{dB}, RX Gain \qty{\sim 12}{dB})}} \\
  DL \qty{40}{MHz} 256-QAM / 1024-QAM & $-23.30$ / $-23.33$ & $-13.81$ / $-13.84$ & 0.98 / 0.97 & 1.05 / 1.00 & $-48.8/{-}49.4$;\; $-49.4/{-}49.5$ \\
  UL \qty{40}{MHz} 256-QAM / 1024-QAM & $-38.27$ / $-38.21$\textsuperscript{a} & $-38.95$ / $-38.89$\textsuperscript{b} & 1.28 / 1.36 & 1.32 / 1.44 & N/A \\
  DL \qty{20}{MHz} 256-QAM / 1024-QAM & $-26.49$ / $-26.45$ & $-16.98$ / $-16.94$ & 0.97 / 1.04 & 1.00 / 1.06 & $-46.0/{-}46.3$;\; $-45.4/{-}46.1$ \\
  UL \qty{20}{MHz} 256-QAM / 1024-QAM & $-35.17$ / $-35.08$\textsuperscript{a} & $-35.81$ / $-35.70$\textsuperscript{b} & 1.16 / 1.25 & 1.25 / 1.31 & N/A \\
\end{xltabular}
\endgroup

\begingroup
\footnotesize
\setlength{\tabcolsep}{3.5pt}
\renewcommand{\arraystretch}{1.12}
\begin{xltabular}{\textwidth}{@{}>{\raggedright\arraybackslash}Xr>{\columncolor{gray!10}}rr>{\columncolor{gray!10}}rr>{\columncolor{gray!10}[\tabcolsep][0pt]}r@{}}
  \caption{Uplink \qty{100}{MHz} LNA dynamic-range and 3GPP sensitivity sweep (Ch0 active-slot EVM, \qty{-18}{} to \qty{-55}{dBm}): Bare RFDC + Filters vs.\ Custom Sub-\qty{6}{GHz} RFE (shaded; RX gain \qty{\sim 12}{dB}).}
  \label{tab:app-ul-sens} \\
  \toprule
  \textbf{Input $P_{\text{in}}$ (dBm)} & \textbf{Bare 256-QAM} & \textbf{RFE 256-QAM} & \textbf{Bare 1024-QAM} & \textbf{RFE 1024-QAM} & \textbf{Bare QPSK} & \textbf{RFE QPSK} \\
  \midrule
  \endfirsthead
  \multicolumn{7}{@{}l}{\small\emph{\Cref{tab:app-ul-sens} (continued): Uplink \qty{100}{MHz} LNA sensitivity sweep (Bare vs.\ RFE).}} \\
  \toprule
  \textbf{Input $P_{\text{in}}$ (dBm)} & \textbf{Bare 256-QAM} & \textbf{RFE 256-QAM} & \textbf{Bare 1024-QAM} & \textbf{RFE 1024-QAM} & \textbf{Bare QPSK} & \textbf{RFE QPSK} \\
  \midrule
  \endhead
  \midrule
  \multicolumn{7}{r@{}}{\footnotesize\emph{Continued on next page}} \\
  \endfoot
  \bottomrule
  \addlinespace[2pt]
  \multicolumn{7}{@{}p{\textwidth}@{}}{\scriptsize 3GPP NR FR1 EVM limits: \qty{3.5}{\percent} (256-QAM), \qty{2.5}{\percent} (1024-QAM), \qty{17.5}{\percent} (QPSK).\quad \textsuperscript{a}Protected by hard \qty{-25}{dBm} VSG LNA interlock.\quad \textsuperscript{b}Bare measured at \qty{-30}{dBm}; RFE at \qty{-31}{dBm}.\quad \textsuperscript{c}RFE QPSK maintains lock down to \qty{-65}{dBm} (\qty{49.31}{\percent} EVM), whereas bare loses lock by \qty{-60}{dBm}.} \\
  \endlastfoot
  $-18$                    & 1.49\% (PASS)           & guarded\textsuperscript{a} & 1.59\% (PASS)           & guarded\textsuperscript{a} & --                      & -- \\
  $-22$                    & 1.96\% (PASS)           & guarded\textsuperscript{a} & \textbf{2.04\% (floor)} & guarded\textsuperscript{a} & --                      & -- \\
  $-25$                    & --                      & 1.33\% (PASS)              & --                      & 1.30\% (PASS)              & --                      & -- \\
  $-26$                    & \textbf{2.72\% (floor)} & --                         & 2.62\% (FAIL)           & --                         & --                      & -- \\
  $-30/{-}31$\textsuperscript{b} & 4.07\% (FAIL)       & 1.65\% (PASS)              & 2.99\% (FAIL)           & 1.68\% (PASS)              & 3.96\% (PASS)           & -- \\
  $-35$                    & 5.86\% (FAIL)           & 2.10\% (PASS)              & 3.25\% (FAIL)           & \textbf{2.18\% (floor)}    & --                      & -- \\
  $-40$                    & 6.67\% (FAIL)           & \textbf{3.37\% (floor)}    & --                      & 2.85\% (FAIL)              & \textbf{11.99\% (floor)}& -- \\
  $-45$                    & 8.09\% (FAIL)           & 5.31\% (FAIL)              & --                      & 3.14\% (FAIL)              & --                      & 5.56\% (PASS) \\
  $-55$                    & --                      & 7.32\% (FAIL)              & --                      & --                         & 83.63\% (FAIL)          & \textbf{16.75\% (floor)}\textsuperscript{c} \\
  \midrule
  \textbf{3GPP Floor / Gain} & $-26$\,dBm & \textbf{$-$40\,dBm (+14\,dB)} & $-22$\,dBm & \textbf{$-$35\,dBm (+13\,dB)} & $-40$\,dBm & \textbf{$-$55\,dBm (+15\,dB)} \\
\end{xltabular}
\endgroup

\begin{figure}[htbp]
  \centering
  \includegraphics{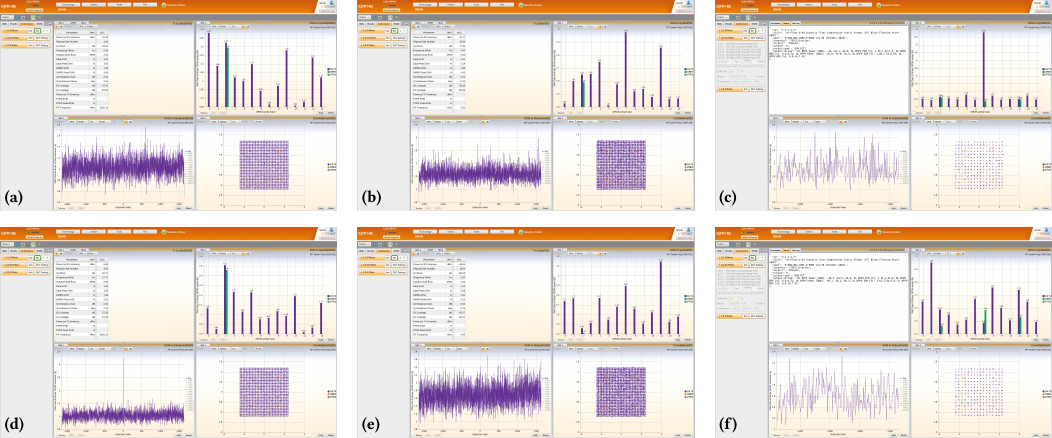}
  \caption{Representative native LitePoint IQFR1-RU captures on \qty{100}{MHz} (\qty{3625.14}{MHz}) bare (top row) and with custom sub-\qty{6}{GHz} RFE (bottom row): (a,d)~1024-QAM downlink RF analyzer at \qty{-12.2}{dBFS} (\qty{1.04}{\percent} EVM / \qty{-19.36}{dBm} bare vs.\ \qty{1.06}{\percent} / \qty{-9.89}{dBm} RFE), (b,e)~1024-QAM uplink RF analyzer (\qty{1.61}{\percent} EVM at \qty{-18}{dBm} bare vs.\ \qty{1.70}{\percent} at \qty{-31}{dBm} RFE), and (c,f)~BFP9 static compression conformance (\texttt{3.2.5.3.3}, 256-QAM, PASS).}
  \label{fig:litepoint-screenshots}
  \Description{Six-panel (2x3) grid of native LitePoint IQFR1-RU GUI screenshots for 100 MHz operation comparing without RFE (top row, a-c) and with the custom sub-6 GHz RF frontend (bottom row, d-f): (a,d) 1024-QAM downlink RF analyzer showing 1.04 percent EVM bare and 1.06 percent with RFE, (b,e) 1024-QAM uplink RF analyzer showing 1.61 percent EVM at -18 dBm bare and 1.70 percent at -31 dBm with RFE, and (c,f) O-RAN WG4 3.2.5.3.3 BFP9 static compression conformance passing with 256-QAM constellations. The top-left LED STATUS indicators show green/red split-port routing in (a-c) and orange bidirectional single-port TDD routing in (d-f), with green Session Active indicating zero faults.}
\end{figure}

\Cref{fig:litepoint-screenshots} shows representative native LitePoint IQFR1-RU captures comparing \qty{100}{MHz} operation without (top row) and with (bottom row) the custom sub-\qty{6}{GHz} RF frontend across 1024-QAM RF analysis and O-RAN WG4 BFP9 conformance.
In the top-left header of each capture, the eight \texttt{LED STATUS} dots indicate the routing state of the IQFR1-RU's eight front-panel RF ports (\texttt{ROUT11}--\texttt{ROUT14}, RF1/RF2 each) rather than instrument faults: green denotes a VSA analyzer input, red a VSG generator output, orange a bidirectional single-port TDD (combined VSA+VSG) port, and gray an unused port.
Accordingly, the four-cable split-coax bare setup (a--c, \cref{fig:litepoint_test}(a)) lights \texttt{ROUT11}/\texttt{ROUT12} RF1/RF2 as green/red/green/red, whereas the two-cable single-port TDD RFE setup (d--f, \cref{fig:litepoint_test}(b)) lights \texttt{ROUT11}/\texttt{ROUT12} RF1 as orange/gray/orange/gray; the large green \texttt{Session Active} indicator confirms zero tester errors, and \texttt{ORAN DL State On} confirms active eCPRI downlink streaming.

\subsection{PS vs.\ PL C-Plane On-Board Ablation}\label{app:sec:ablation}
To isolate the system-level impact of moving real-time O-RAN C-plane termination from ARM Linux into FPGA fabric, we perform an apples-to-apples on-board ablation on the identical AMD ZCU208 and LitePoint IQFR1-RU (v1.11.0) direct conducted RFDC + filters testbed with zero OS reboots between configurations.
Under the \textbf{PS C-plane} baseline, real-time eCPRI \texttt{msg\_type 0x02} frames traverse AXI DMA, the Linux \texttt{ofh-ru} network device (IRQ bound to Cortex-A53 CPU~2), an \texttt{AF\_PACKET} socket, and a \texttt{SCHED\_FIFO} (priority~40) polling loop in \texttt{ru\_daemon} bound to CPU~3 before writing grants to the fabric.
Under the \textbf{PL C-plane} architecture, \texttt{msg\_type 0x02} frames terminate entirely in PL (\texttt{uplane\_rx} $\rightarrow$ \texttt{cplane\_parse} $\rightarrow$ \texttt{cplane\_pacer} $\rightarrow$ \texttt{pl\_grant\_router}); zero eCPRI C-plane frames cross AXI DMA or Linux, leaving only PTP (\qtyrange{56}{58}{pps}) and slow-path M-plane traffic on the processor.
(FPGA resource utilization is reported separately in \Cref{tab:fpga-util}; this ablation focuses on ARM PS compute, interrupt and DMA offload, Linux packet load, and RF performance. On the RFE build, live offload remains identically flat: \qtyrange{10.6}{10.8}{\percent} \texttt{ru\_daemon} CPU, \qtyrange{0.00}{0.03}{\percent} \texttt{ksoftirqd/2}, \qtyrange{72}{75}{Hz} DMA IRQs, and \qtyrange{56}{58}{pps} PS RX even under \num{114103}--\num{121813}\,pps live \qty{100}{MHz} traffic.)

\textbf{Live ARM PS compute, IRQ, and DMA offload.}
\Cref{tab:app-abl-runtime} summarizes live \texttt{/proc/stat}, \texttt{/proc/interrupts}, and \texttt{ethtool -S} measurements across six identical LitePoint workloads.
Under PS C-plane, \texttt{ru\_daemon}'s real-time polling loop consumes \qtyrange{96.6}{96.9}{\percent} of CPU~3 across every state (even when idle with RF off), and high-rate \qty{100}{MHz} interleaved \texttt{rb=1} traffic (\num{16580}\,pps) drives CPU~2 to \qty{32.4}{\percent} busy (\qty{26.1}{\percent} softirq) and \num{16314} AXI DMA IRQs/s.
Terminating C-plane in PL drops \texttt{ru\_daemon} CPU by \qtyrange{90.5}{90.8}{\percent} (to a flat \qtyrange{8.9}{9.1}{\percent} for M-plane and counter housekeeping), reduces total 4-core system busy from \qtyrange{31.7}{39.3}{\percent} to \qtyrange{9.2}{10.7}{\percent}, eliminates CPU~2 softirq (\qty{26.1}{\percent} $\rightarrow$ \qty{0.0}{\percent}), cuts AXI DMA interrupts by up to \qty{99.6}{\percent} ($225.6\times$), and cuts Linux receive frames by up to \qty{99.7}{\percent} ($294.5\times$).

\begingroup
\footnotesize
\setlength{\tabcolsep}{3.5pt}
\renewcommand{\arraystretch}{1.13}
\begin{xltabular}{\textwidth}{@{}>{\raggedright\arraybackslash}Xrrrrrl@{}}
  \caption{Live on-board ARM PS offload ablation (PS C-plane $\rightarrow$ PL C-plane) on ZCU208 under identical LitePoint IQFR1-RU stimuli.}
  \label{tab:app-abl-runtime} \\
  \toprule
  \textbf{Workload} & \textbf{Daemon CPU\%} & \textbf{Sys Busy\%} & \textbf{CPU2 (si)\%} & \textbf{DMA IRQ/s} & \textbf{PS RX/s} & \textbf{PL Offload vs.\ PS} \\
  \midrule
  \endfirsthead
  \multicolumn{7}{@{}l}{\small\emph{\Cref{tab:app-abl-runtime} (continued): Live on-board ARM PS offload ablation.}} \\
  \toprule
  \textbf{Workload} & \textbf{Daemon CPU\%} & \textbf{Sys Busy\%} & \textbf{CPU2 (si)\%} & \textbf{DMA IRQ/s} & \textbf{PS RX/s} & \textbf{PL Offload vs.\ PS} \\
  \midrule
  \endhead
  \midrule
  \multicolumn{7}{r@{}}{\footnotesize\emph{Continued on next page}} \\
  \endfoot
  \bottomrule
  \endlastfoot
  Idle 100\,MHz (PTP, RF off) & 96.6 $\rightarrow$ 9.1 & 33.2 $\rightarrow$ 10.7 & 10.5 (0.1) $\rightarrow$ 9.3 (0.1) & 74 $\rightarrow$ 73 & 57 $\rightarrow$ 57 & $-90.5\%$ CPU; $1.0\times$ IRQ/RX \\
  100\,MHz Nom.\ UL (3.2.5.1.1) & 96.9 $\rightarrow$ 9.1 & 31.7 $\rightarrow$ 10.0 & 9.4 (0.0) $\rightarrow$ 9.5 (0.0) & 1262 $\rightarrow$ 73 & 1259 $\rightarrow$ 57 & $-90.6\%$ CPU; $17.3\times$ IRQ; $22.2\times$ RX \\
  100\,MHz Intl.\ UL (3.2.5.1.3) & 96.8 $\rightarrow$ 8.9 & 39.3 $\rightarrow$ 9.8 & 32.4 (26.1) $\rightarrow$ 9.7 (0.0) & 16314 $\rightarrow$ 72 & 16580 $\rightarrow$ 56 & $-90.8\%$ CPU; $225.6\times$ IRQ; $294.5\times$ RX \\
  100\,MHz PRACH (3.2.5.8.1) & 96.8 $\rightarrow$ 9.0 & 32.3 $\rightarrow$ 9.2 & 11.4 (0.1) $\rightarrow$ 9.5 (0.0) & 607 $\rightarrow$ 73 & 597 $\rightarrow$ 57 & $-90.7\%$ CPU; $8.3\times$ IRQ; $10.5\times$ RX \\
  40\,MHz Nom.\ DL (3.2.5.1.1) & 96.9 $\rightarrow$ 9.1 & 32.1 $\rightarrow$ 9.9 & 10.2 (0.1) $\rightarrow$ 10.2 (0.0) & 1282 $\rightarrow$ 74 & 1283 $\rightarrow$ 57 & $-90.6\%$ CPU; $17.3\times$ IRQ; $22.5\times$ RX \\
  20\,MHz Nom.\ DL (3.2.5.1.1) & 96.7 $\rightarrow$ 9.1 & 32.9 $\rightarrow$ 10.4 & 9.6 (0.0) $\rightarrow$ 7.9 (0.0) & 1299 $\rightarrow$ 72 & 1294 $\rightarrow$ 56 & $-90.6\%$ CPU; $18.0\times$ IRQ; $22.9\times$ RX \\
\end{xltabular}
\endgroup

\textbf{Full-run native Linux frame offload.}
\Cref{tab:app-abl-ethtool} reports cumulative \texttt{ethtool -S ofh-ru} counters across full \qty{30}{s} native LitePoint conformance runs.
Across all seven runs, PL C-plane keeps Linux ingress flat at the PTP baseline (\qtyrange{56}{57}{pps}), cutting total frames delivered to Linux by \qtyrange{88.32}{99.56}{\percent} ($8.6\times$ on PRACH, $17.0\times$--$17.8\times$ on nominal traffic, and $226.7\times$ on high-rate \qty{100}{MHz} interleaved UL).

\begingroup
\footnotesize
\setlength{\tabcolsep}{4.5pt}
\renewcommand{\arraystretch}{1.12}
\begin{xltabular}{\textwidth}{@{}>{\raggedright\arraybackslash}Xrrrr@{}}
  \caption{Full-run (\qty{\sim 30}{s}) native Linux PS receive-frame offload measured via \texttt{ethtool -S ofh-ru}.}
  \label{tab:app-abl-ethtool} \\
  \toprule
  \textbf{Native LitePoint Run (\qty{\sim 30}{s})} & \textbf{Fabric RX Frames} & \textbf{PS C-Plane RX (rate)} & \textbf{PL C-Plane RX (PTP only)} & \textbf{PS RX Reduction} \\
  \midrule
  \endfirsthead
  \multicolumn{5}{@{}l}{\small\emph{\Cref{tab:app-abl-ethtool} (continued): Full-run native Linux PS receive-frame offload.}} \\
  \toprule
  \textbf{Native LitePoint Run (\qty{\sim 30}{s})} & \textbf{Fabric RX Frames} & \textbf{PS C-Plane RX (rate)} & \textbf{PL C-Plane RX (PTP only)} & \textbf{PS RX Reduction} \\
  \midrule
  \endhead
  \midrule
  \multicolumn{5}{r@{}}{\footnotesize\emph{Continued on next page}} \\
  \endfoot
  \bottomrule
  \endlastfoot
  100\,MHz Nominal UL (3.2.5.1.1) & \num{2255747} & \num{30007} (\num{1004}/s) & \num{1720} (57/s) & $-94.32\%$ ($17.6\times$ fewer) \\
  100\,MHz Interleaved UL (3.2.5.1.3) & \num{665509} & \num{382067} (\num{12851}/s) & \num{1676} (57/s) & $-99.56\%$ ($226.7\times$ fewer) \\
  100\,MHz PRACH ST3 (3.2.5.8.1) & \num{16202} & \num{16082} (484/s) & \num{1855} (57/s) & $-88.32\%$ ($8.6\times$ fewer) \\
  40\,MHz Nominal DL (3.2.5.1.1) & \num{865615} & \num{30615} (971/s) & \num{1789} (57/s) & $-94.16\%$ ($17.1\times$ fewer) \\
  40\,MHz Nominal UL (3.2.5.1.1) & \num{843519} & \num{28497} (987/s) & \num{1684} (56/s) & $-94.33\%$ ($17.7\times$ fewer) \\
  20\,MHz Nominal DL (3.2.5.1.1) & \num{592297} & \num{30760} (962/s) & \num{1801} (56/s) & $-94.13\%$ ($17.0\times$ fewer) \\
  20\,MHz Nominal UL (3.2.5.1.1) & \num{587184} & \num{28961} (992/s) & \num{1679} (56/s) & $-94.37\%$ ($17.8\times$ fewer) \\
\end{xltabular}
\endgroup

\textbf{RF EVM parity and functional resolution.}
\Cref{tab:app-abl-rf} compares conducted RF outcomes between PS C-plane and PL C-plane across representative \qty{20}{}, \qty{40}{}, and \qty{100}{MHz} tests.
On cases passing under both architectures, RF EVMs match within measurement noise (\qty{\le 0.25}{\percent} delta on DL/UL OFDM), confirming zero RF degradation from hardware C-plane offload.
Simultaneously, migrating C-plane termination and downlink partial-UP zero-fill into PL resolves every remaining downlink mute failure (\qty{100}{MHz} \texttt{3.2.5.1.1}, \texttt{3.2.5.1.2}, \texttt{3.2.5.4.1}, and \qty{40}{MHz} \texttt{3.2.5.3.3}) and eliminates intermittent PRACH timing slips on \qty{100}{MHz} Ch1 high-edge PRB~261 (\qtyrange{36.0}{38.1}{\percent} EVM and \qty{0}{\percent} detection under PS C-plane $\rightarrow$ \qtyrange{5.76}{7.04}{\percent} EVM and \qty{100}{\percent} detection under PL C-plane).

\begingroup
\footnotesize
\setlength{\tabcolsep}{4pt}
\renewcommand{\arraystretch}{1.13}
\begin{xltabular}{\textwidth}{@{}l>{\raggedright\arraybackslash}X>{\raggedright\arraybackslash}X>{\raggedright\arraybackslash}p{0.22\textwidth}@{}}
  \caption{RF EVM and conformance comparison between PS C-plane and PL C-plane under Direct Conducted RFDC + Filters.}
  \label{tab:app-abl-rf} \\
  \toprule
  \textbf{Test Case} & \textbf{PS C-Plane} & \textbf{PL C-Plane} & \textbf{Comparison} \\
  \midrule
  \endfirsthead
  \multicolumn{4}{@{}l}{\small\emph{\Cref{tab:app-abl-rf} (continued): RF EVM and conformance comparison (PS vs.\ PL C-plane).}} \\
  \toprule
  \textbf{Test Case} & \textbf{PS C-Plane} & \textbf{PL C-Plane} & \textbf{Comparison} \\
  \midrule
  \endhead
  \midrule
  \multicolumn{4}{r@{}}{\footnotesize\emph{Continued on next page}} \\
  \endfoot
  \bottomrule
  \endlastfoot
  100\,MHz Nom.\ DL0/1 (\texttt{3.2.5.1.1}) & FAIL (muted on PRB 0--3 mismatch) & PASS (DL EVM 1.12 / 1.07\%) & Resolved (PL C-plane + zero-fill) \\
  100\,MHz Nom.\ UL0/1 (\texttt{3.2.5.1.1}) & PASS (UL EVM 3.97 / 3.86\%) & PASS (UL EVM 4.11 / 3.62\%) & RF parity \\
  100\,MHz Ext.\ DL0/UL0 (\texttt{3.2.5.1.2}) & DL FAIL (muted); UL PASS (3.76\%) & DL PASS (1.07\%); UL PASS (3.81\%) & DL resolved; UL parity \\
  100\,MHz Intl.\ DL0/UL0 (\texttt{3.2.5.1.3}) & PASS (DL 1.14\%, UL 3.74\%) & PASS (DL 1.05\%, UL 3.74\%) & RF parity \\
  100\,MHz BFP9 Ch0 (\texttt{3.2.5.3.3}) & PASS (DL BER 0.25\%, UL BER 7.56\%) & PASS (DL BER 0.49\%, UL BER 7.52\%) & RF parity \\
  100\,MHz DL Pos.\ DLM (\texttt{3.2.5.4.1}) & FAIL (DL muted on both phases) & PASS\textsuperscript{*1} (EE 1.05/1.14\%; paced 1.02--1.17\%) & Resolved (\qty{100}{\us} RU window) \\
  100\,MHz UL Pos.\ Ch0 (\texttt{3.2.5.4.2}) & PASS (Early 4.04\%, Late 4.02\%) & PASS (Early 4.07\%, Late 4.10\%) & RF parity \\
  100\,MHz PRACH Ch0 (\texttt{3.2.5.8.1}) & PASS (PRB 0: 6.66--8.09\%; PRB 261: 11.08--13.12\%, 100\% det.) & PASS (PRB 0: 6.30--7.53\%; PRB 261: 6.53--7.64\%, 100\% det.) & Lower high-edge EVM \\
  100\,MHz PRACH Ch1 (\texttt{3.2.5.8.1}) & FAIL (PRB 261: 35.97--38.10\%, 0\% det.) & PASS (PRB 261: 5.76--7.04\%, 100\% det.) & Deterministic PL ST3 timing \\
  \midrule
  40\,MHz Nom.\ DL0/UL0 (\texttt{3.2.5.1.1}) & PASS (DL 1.38\%, UL 2.66\%) & PASS (DL 1.36\%, UL 2.73\%) & RF parity \\
  40\,MHz Ext.\ DL0/UL0 (\texttt{3.2.5.1.2}) & PASS (DL 1.39\%, UL 2.53\%) & PASS (DL 1.38\%, UL 2.51\%) & RF parity \\
  40\,MHz BFP9 Ch0 (\texttt{3.2.5.3.3}) & FAIL (DL muted on PRB 0--3) & PASS (DL BER 0.16\%, UL BER 3.14\%) & Resolved \\
  40\,MHz DL/UL Pos.\ Ch0 (\texttt{3.2.5.4.1/2}) & PASS (DL 1.38--1.49\%, UL 2.68--2.71\%) & PASS (DL 1.32--1.40\%, UL 2.69--2.71\%) & RF parity \\
  \midrule
  20\,MHz Nom.\ DL0/UL0 (\texttt{3.2.5.1.1}) & PASS (DL 1.46\%, UL 1.98\%) & PASS (DL 1.33\%, UL 1.93\%) & RF parity \\
  20\,MHz Ext./Intl.\ (\texttt{3.2.5.1.2/3}) & PASS (DL 1.39\%, UL 1.96\%) & PASS (DL 1.33--1.34\%, UL 1.95--1.99\%) & RF parity \\
  20\,MHz DL Pos.\ Ch0 (\texttt{3.2.5.4.1}) & PASS (1.43--1.46\%) & PASS (1.29--1.40\%) & RF parity \\
  20\,MHz PRACH Ch0 (\texttt{3.2.5.8.1}) & PASS (PRB 0: 3.00--8.96\%; PRB 39: 2.99--3.41\%, 100\% det.) & PASS (PRB 0: 3.05--3.59\%; PRB 39: 2.89--3.44\%, 100\% det.) & Tighter PRB~0 EVM \\
\end{xltabular}
\endgroup